\documentclass[preprints,article,accept,pdftex,moreauthors]{mdpi} 
\firstpage{1} 
\pubvolume{1}
\issuenum{1}
\articlenumber{0}
\pubyear{2026}
\copyrightyear{2026}
\datereceived{ } 
\daterevised{ } 
\dateaccepted{ } 
\datepublished{ } 

\Title{Design of a Compact 10\,MeV, 1\,MW Accelerator for Irradiation Purposes Based on Conduction-Cooled SRF Technology}

\Author{John Vennekate$^{1}$\orcidA{}*, Joshua Armstrong$^{1}$, Paul Beharrell$^{4}$, Alejandro Castilla$^{1,2}$, Guangfeng Cheng$^{1}$, Gianluigi Ciovati$^{1,2}$\orcidB{}, Fay Hannon$^{3}$, Keith Harding$^{1}$, James Henry$^{1}$, Drew Packard$^{4}$, Alan Palmer$^{4}$, Robert Rimmer$^{1}$, John W. Rathke$^{5}$, Devin Vollmer$^{4}$ and Thomas J. Schultheiss$^{6}$}

\AuthorNames{Firstname Lastname, Firstname Lastname and Firstname Lastname}

\address{%
$^{1}$ \quad Thomas Jefferson National Accelerator Facility, Newport News, VA, USA\\
$^{2}$ \quad Old Dominion University, Norfolk, VA, USA\\
$^{3}$ \quad Phase Space Tech, Lund, Sweden\\ 
$^{4}$ \quad General Atomics, San Diego, CA, USA\\
$^{5}$ \quad JW Rathke Engineering Services, Centerport, NY, USA\\
$^{6}$ \quad TJS Technologies LLC, Commack, NY, USA}

\corres{Correspondence: vennekate@jlab.org}

\abstract{This contribution describes the conceptual design for an accelerator that can provide up to 10\,MeV electrons with an average output power of up to 1\,MW. The design includes a beam delivery system (BDS) that can serve as an interface for diverse irradiation applications. The underlying accelerator technology, enabling the increased beam power, is based on conduction-cooled superconducting radio-frequency (SRF) technology utilizing Nb$_3$Sn as the superconducting material, with cooling provided by commercially available cryocoolers. Operating in a two-stage configuration, these cryocoolers maintain the superconducting core of the machine at temperatures below 9\,K without the use of liquid cryogens or a complex cryoplant.}

\keyword{Industrial Accelerators, Superconducting Radio-Frequency, Conduction-Cooling, Cryocooler, Industrial Irradiation, Compact Systems, PFAS, Electron Beam Treatment, Nb$_3$Sn} 

\begin{document}

\section{Introduction}
There is a growing global demand for industrial accelerators capable of delivering output powers in the hundreds‑of‑kilowatts regime. This trend is driven in part by the increasing use of accelerator‑based irradiation systems as replacements for radioactive sources in medical device sterilization, food and packaging treatment, and polymer curing and cross‑linking. Beyond this replacement role, irradiation is becoming an increasingly preferred modality in these sectors worldwide \cite{NASStudy,Irradiation,FoodIrradiation}. While established applications require higher throughput, emerging use cases, such as the treatment of contaminated waste streams and the mitigation of persistent pollutants including Per- and polyfluoroalkyl substances (PFAS), necessitate substantially higher beam powers to achieve the large doses required for effective processing \cite{PFAS1,PFAS2}.\par 
Conventional industrial accelerators, based on DC technology at low energies and RF technology at energies up to 10\,MeV, typically provide only several tens of kilowatts of average beam power. A notable exception is the Rhodotron system offered by IBA, which can exceed 100\,kW \cite{Rhodotron}. In contrast, large research accelerators employing superconducting radio‑frequency (SRF) technology routinely deliver average beam powers in the megawatt range for scientific applications \cite{SNS,CEBAF}. Translating SRF technology into industrial irradiation facilities would therefore enable efficient delivery of beam powers from several hundred kilowatts up to the megawatt scale. The principal barrier to such deployment lies in the cryogenic environment required for SRF cavity operation. In research settings, cryomodules are supported by extensive cryogenic plants that significantly increase system footprint and require specialized personnel, thereby elevating overall cost.\par 
A promising approach to overcoming this limitation is the combination of thin‑film superconducting coatings on conventional SRF resonators with commercially available cryocoolers. Renewed interest in Nb$_3$Sn within the SRF community \cite{PosenNb3Sn} has demonstrated its potential to reduce cryogenic loads and support higher operating fields in existing SRF systems \cite{GengEnid}. Nb$_3$Sn‑coated cavities can achieve performance at 4\,K comparable to that of bulk Nb cavities at 2\,K. In addition to reducing operating costs for research accelerators, this capability enables conduction‑cooled SRF systems using cryocoolers, thereby eliminating the need for large cryoplants.\par
Industrial and medical irradiation applications generally require beam energies between 1 and 10\,MeV \cite{iia-Acc}. For SRF technology, this energy range can be achieved with a single resonator, allowing a compact accelerator architecture in which one cryomodule, equipped with a small number of cryocoolers, provides the necessary energy gain. When combined with the associated compressors, RF and DC power systems, and an injector, such a compact SRF accelerator can deliver average beam powers of several hundred kilowatts suitable for industrial or medical deployment.\par 
Under the DOE Accelerator Stewardship program, Jefferson Lab has pursued this technology‑transfer pathway for several years. An initial design study of a 1\,MeV, 1\,MW conduction‑cooled SRF system was published in 2018 \cite{Ciovati2018}. This conceptual work was followed by a hardware demonstration in collaboration with General Atomics, in which a single‑cell SRF cavity was successfully operated in a conduction‑cooled cryostat \cite{Ciovati2023}. The demonstrated energy gain corresponds to the requirements of a 1\,MeV industrial system. To address the broader industrial energy range up to 10\,MeV, the collaboration subsequently shifted its focus to the development of a multi‑cell resonator capable of providing the increased acceleration. The results of the associated hardware demonstration are reported elsewhere \cite{3cell2026}. The present work summarizes the corresponding design study, outlines the remaining challenges associated with transferring this technology to industrial environments, and discusses the potential impact and future research directions.\par 

\section{Accelerator Layout Overview}\label{sec:Layout}
\begin{figure}[H]
\centering
\includegraphics[width=\linewidth]{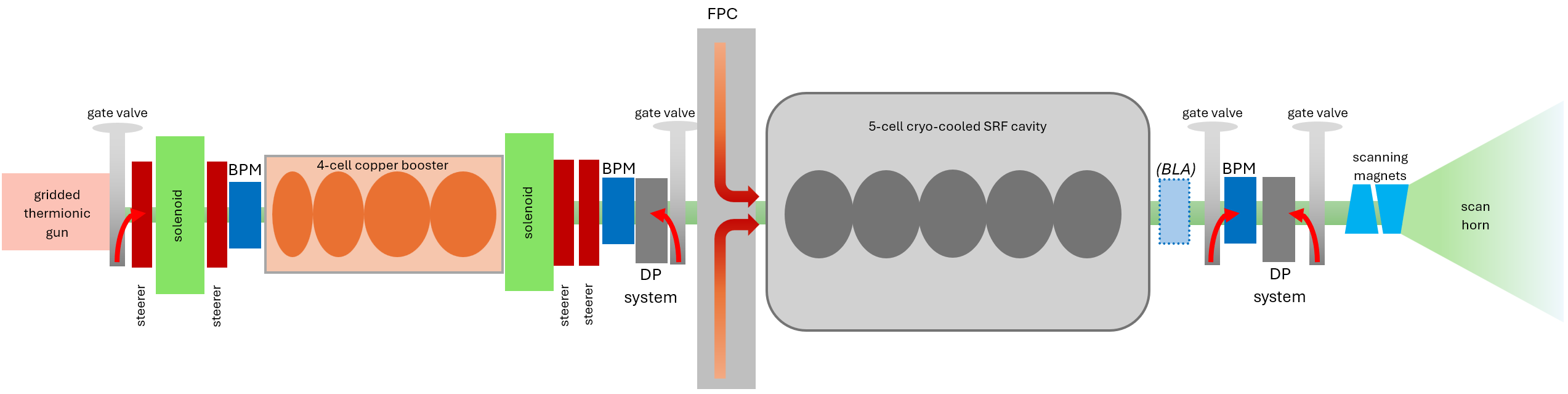}
\caption{Schematic overview of the accelerator beamline layout from left to right: The electron beam is generated by a gridded thermionic gun and focused by a solenoid into a four-cell normal-conducting copper booster cavity. A second solenoid focuses the beam into the SRF cryomodule. The beam is subsequently directed to the target by the beam delivery system, consisting of scanning magnets and a scan horn with a beam exit window.}
\label{fig:LayoutOverview}
\end{figure}

Figure~\ref{fig:LayoutOverview} gives a functional overview of the beamline layout, illustrating the sequence of components from the electron source to the beam delivery system. The injector consists of a gridded thermionic gun, which provides the initial electron beam. A first solenoid focuses the beam into a normal-conducting booster cavity, which employs a varying cell length to match the evolving electron velocity along the structure. A second solenoid, positioned immediately downstream of the booster, refocuses the beam into the superconducting radio-frequency cryomodule (CM). Throughout the injector section, steerer coils allow transverse correction of the beam position, while beam position monitors (BPMs) provide the corresponding diagnostic feedback.\par
Vacuum integrity along the beamline is maintained by a differential pumping (DP) system installed upstream of the CM, which isolates the cryomodule vacuum from the warm sections of the injector. At the entrance of the CM, RF power is fed into the SRF cavity through a fundamental power coupler (FPC) based on a beamline coaxial design. This geometry minimizes the longitudinal footprint along the beamline and reduces the thermal load on the cryogenic system. Inside the cryomodule, a five-cell SRF cavity provides the main beam energy gain.\par
Immediately downstream of the CM, an optional beamline absorber (BLA) can be installed to mitigate the excitation of higher-order modes (HOMs). The need for such an element is discussed in the corresponding section below. A second DP system at the CM exit again protects the cryomodule vacuum from the downstream warm beamline. Gate valves positioned at regular intervals along the beamline further subdivide the vacuum system into individual sections, each equipped with a dedicated pump port to allow independent evacuation.\par 
The accelerated beam then enters the beam delivery system (BDS), where scanning magnets create a deflection across the target. Finally, the beam exit interface consists of a scan horn and a beam exit window, which couple the beam from the accelerator vacuum to the irradiation target.\par 

\section{Beam Dynamics Study}\label{sec:BeamDynamics}
\begin{figure}[H]
\centering
\includegraphics[width=0.9\linewidth]{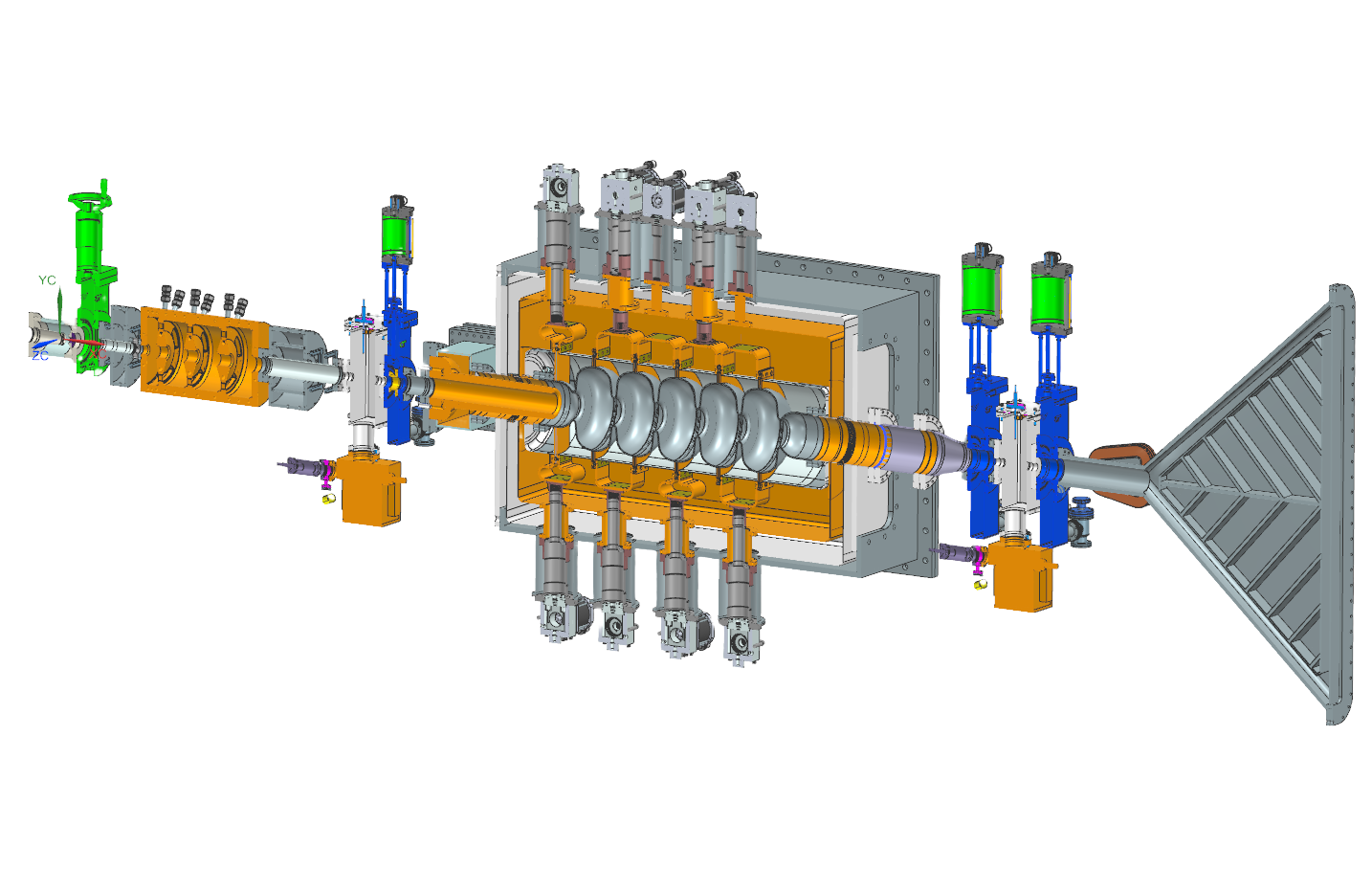}
\caption{Three-dimensional engineering model of the accelerator beamline: The assembly spans from the gridded thermionic gun on the left, through the four-cell normal-conducting copper booster cavity, to the superconducting cryomodule housing the five-cell SRF cavity at the center, and terminates at the scan horn of the beam delivery system on the right.}
\label{fig:3dModelCrossSection}
\end{figure}

A full start-to-end beam dynamics simulation was performed using the General Particle Tracer (GPT) code \cite{GPT}, with the tracking starting at the cathode of the gridded thermionic gun. The beamline geometry was derived directly from the three-dimensional engineering models of all components, see Figure~\ref{fig:3dModelCrossSection}, ensuring that the physical dimensions used in the simulation accurately reflect the as-designed layout. This is of particular importance for the FPC and CM, whose longitudinal extents are governed by thermal transition requirements and heat load constraints rather than purely beam-optical considerations. The electromagnetic field maps for the normal-conducting booster cavity and the five-cell SRF cavity were obtained from dedicated RF simulations carried out with SuperFish \cite{SuperFish} and CST Microwave Studio \cite{CST}, respectively.\par 

The transverse aperture constraints imposed by the beampipe inner diameter vary along the beamline: 35\,mm from the gun to the booster entrance, 60\,mm from the booster exit to the cryomodule, 150\,mm from the cryomodule exit to a taper behind the HOM section, and 100\,mm from the HOM section to the scan horn, corresponding to ConFlat ultra-high vacuum flanges of 2-3/4, 4-1/2, 8, and 6 inch, respectively. These constraints were respected throughout the optimization, which sought to simultaneously achieve 100\% particle transmission and a final average beam energy of 10\,MeV, whilst minimizing energy spread.\par
\begin{figure}[H]
\centering
\includegraphics[width=.7\linewidth]{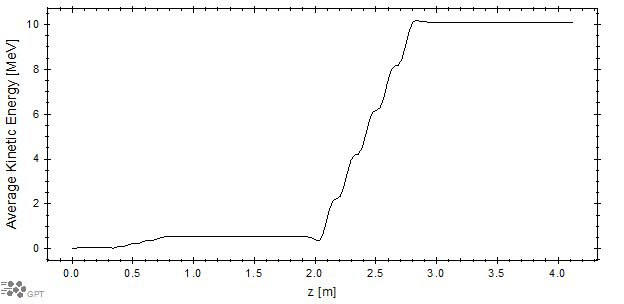}
\caption{Average kinetic energy of the electron beam as a function of longitudinal position z along the beamline, obtained from the GPT start-to-end simulation. The beam energy remains below 0.6\,MeV through the gun and booster section (z$\geq$2.0\,m), before increasing through the five-cell SRF cavity and plateauing at 10\,MeV at the cryomodule exit, in agreement with the design target.}
\label{fig:KinEnergy}
\end{figure}

 
The evolution of the average kinetic energy along the beamline is shown in Figure~\ref{fig:KinEnergy}. The beam energy remains below 0.6\,MeV until reaching the SRF cavity, reflecting the moderate accelerating gradient of the four-cell copper booster, which brings the beam from the gun extraction energy of 35\,keV to an average of approximately 550\,keV at the CM entrance. The beam energy then rises steeply through the five-cell SRF cavity, reaching 10\,MeV at the cryomodule exit.\par

\begin{figure}[H]
\centering
\includegraphics[width=.7\linewidth]{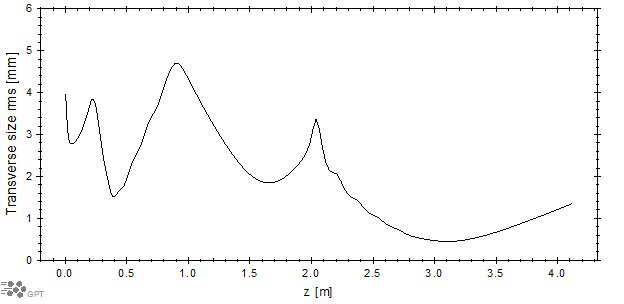}
\caption{RMS transverse beam size as a function of position along the beamline, as simulated with GPT: The solenoid focusing elements maintain the beam within the beampipe aperture constraints throughout, with the beam size falling below 1\,mm inside the cryomodule.}
\label{fig:TransverseSize}
\end{figure}

The evolution of the RMS transverse beam size is shown in Figure~\ref{fig:TransverseSize}. The beam size oscillates between approximately 1.5\,mm and 4.7\,mm through the injector section as the solenoid focusing elements alternately converge and allow the beam to expand between optical elements. Upon entering the CM, the beam is progressively compressed by the increasing relativistic stiffness to below 1\,mm, before growing slightly as it propagates toward the beam delivery system. The impact of the scanning magnets is not reflected here. Throughout the beamline the beam size remains well within the aperture constraints imposed by the beampipe inner diameters.\par

\begin{figure}[H]
\centering
\includegraphics[width=.7\linewidth]{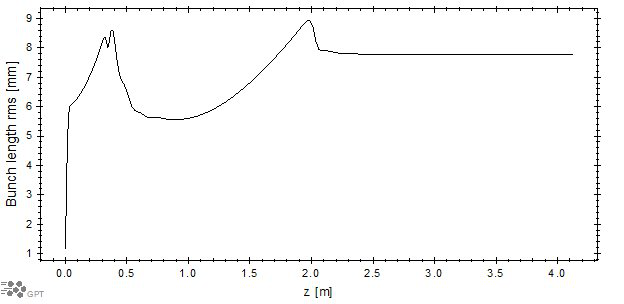}
\caption{RMS bunch length as a function of position along the beamline, as simulated with GPT. The bunch length increases in the injector section, reaching about 8–9\,mm at the booster. After acceleration in the CM, the length is fixed at about 7.7\,mm RMS.}
\label{fig:BunchLength}
\end{figure}

The evolution of the RMS bunch length is shown in Figure~\ref{fig:BunchLength}. The bunch length grows rapidly from the cathode, reaching approximately 8–9\,mm RMS in the booster region before partially compressing as the beam is accelerated. After capture into the SRF cavity the bunch length stabilizes at approximately 7.7\,mm RMS, remaining constant through the remainder of the beamline. This behavior is consistent with the phase acceptance window of approximately 45° ($\approx$~40\,mm) of the five-cell cavity at the design injection energy, which comfortably accommodates the incoming bunch length.\par

\section{Injector}
The electron source for the compact accelerator design is a gridded thermionic gun which is based on previously proposed and characterized high average current RF linac injectors \cite{Gun1,Gun2,Gun3}. In this configuration, a dispenser cathode with an active diameter of 8\,mm is paired with a grid positioned 140\,µm from the cathode surface. A positive DC bias applied between the cathode and the anode establishes an extraction field across a cathode-to-anode gap of approximately 4\,cm, yielding an extraction energy of 35\,keV. Emission is gated by RF modulation of the cathode-grid voltage at the fundamental linac frequency of 915\,MHz, ensuring that every RF bucket of the accelerating structure is filled with an electron bunch.\par 
The grid modulation scheme follows the approach proposed by Sprangle et al. \cite{Gun3}, in which a negative DC bias on the grid suppresses emission in the absence of RF drive, while the applied RF voltage periodically drives the grid positive relative to the cathode, extracting electron bunches during the appropriate phase of the linac field. For the present conceptual design, the emission window is assumed to correspond to an emission time of 240 ps, which is consistent with values reported for comparable gridded thermionic guns operating under single-frequency fundamental modulation \cite{Gun1,Gun2}. The resulting bunch charge at the gun exit is 109.3 pC, yielding a beam current of 100\,mA for a 1\,MW beam power design of the 10\,MeV linac. The gun parameters used here serve as the starting conditions for the beam dynamics simulation described in Section~\ref{sec:BeamDynamics} and are consistent with the typical operating range reported for this class of injector \cite{Gun3}.\par

\section{Booster}
The purpose of the booster is to accelerate electrons from the injector energy of 35\,keV to approximately 550\,keV, enabling zero-loss transport into the SRF cavity. A key design motivation is to keep the SRF cavity as simple as possible by employing only $\beta$\,=\,1 cells, which significantly eases manufacturing, Nb$_3$Sn coating, copper plating, and the addition of equator rings for conduction cooling. For a beam current of 100\,mA, the corresponding beam power of 55\,kW is within the feasible range for a compact normal conducting structure. At this energy, the relativistic $\beta$ of the electrons is approximately 0.87. Since the bunch exiting the booster will exhibit some energy spread, the phase acceptance of the downstream SRF cavity was evaluated at 500\,keV, i.e. approximately 10\,\% below the target output energy of 550\,keV. This yields a phase acceptance of about 45\,$^{\circ}$, corresponding to a bunch length of roughly 40\,mm.\par
The normal conducting booster structure is based on a beta-graded cell design at 915\,MHz, with individual cell dimensions increasing gradually along the beam axis to match the rising beam energy. The initial beam dynamics study used a two-cell cavity as its basis. For the detailed engineering design, JLab partnered with RI Research Instruments GmbH, an industrial vendor with expertise in both normal and superconducting accelerator components.\par 
A principal engineering challenge is managing the thermal load deposited in the normal conducting structure. Using SuperFish \cite{SuperFish} simulations, the dissipated power was estimated for cavities with different cell counts, as summarized in Table \ref{tab:ThermalLoads}. A three-cell configuration was found to be realistic but thermally challenging, while a four-cell design offers greater thermal margin and was therefore selected as more robust for this application.\par 

\begin{table}[H] 
\caption{Dissipated power estimates from 2D SuperFish simulations of the booster cavity for configurations with two, three, and four cells. Total dissipated power, $P_{diss}$, and the average dissipated power per cell are shown for each case.}
\label{tab:ThermalLoads}
\begin{tabularx}{\textwidth}{CCCC}
\toprule
& \textbf{two cells}	& \textbf{three cells} & \textbf{four cells}\\
\midrule
$P_{diss}$ & 128.5\,kW	& 38.0\,kW & 29.3\,kW\\
$P_{diss}$/cell & 64.2\,kW & 12.7\,kW & 7.3\,kW\\
\bottomrule
\end{tabularx}
\end{table}

\begin{figure}[H]
\centering
\includegraphics[width=.8\linewidth]{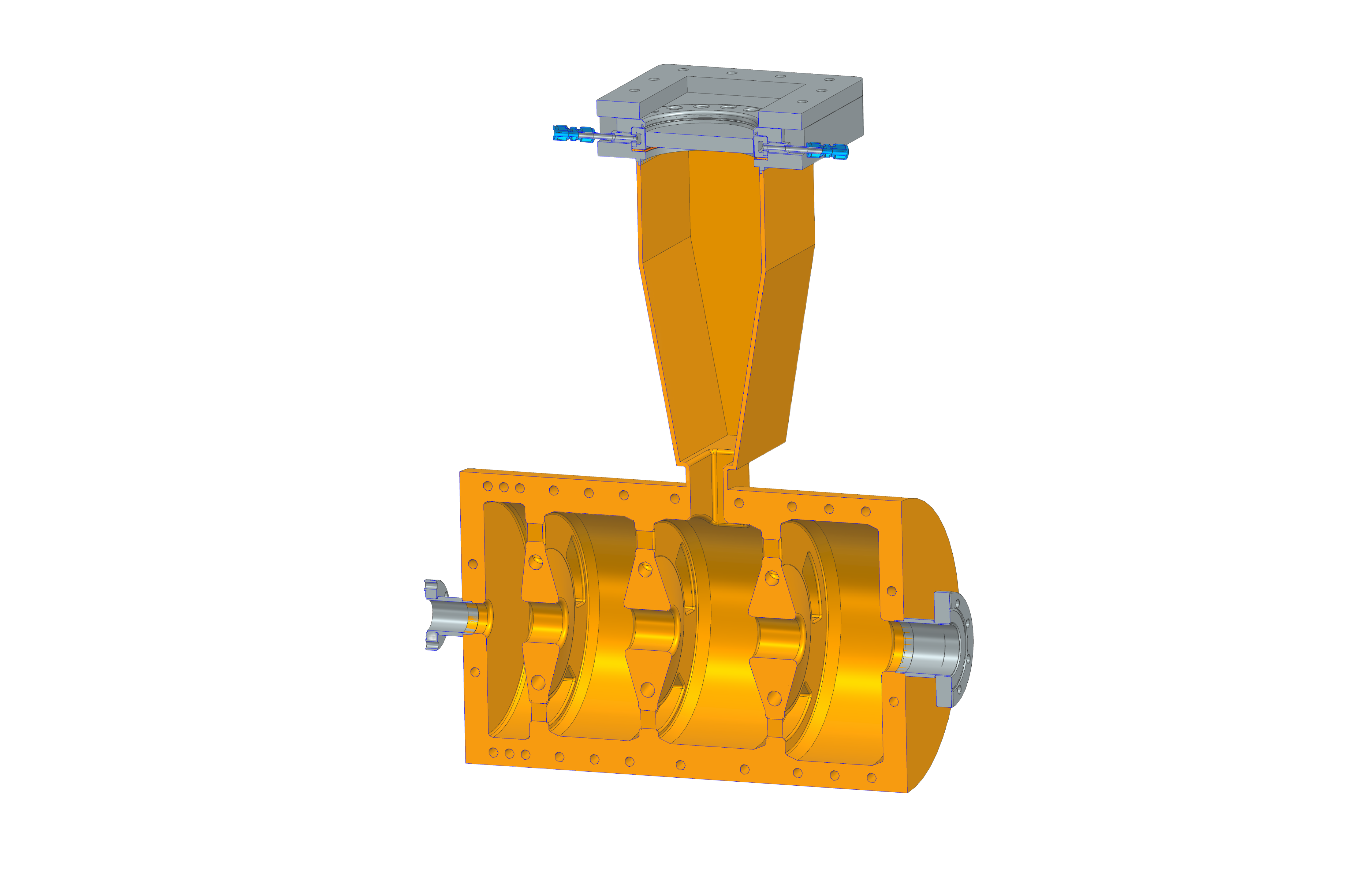}
\caption{CAD model of the four-cell normal conducting booster cavity. The waveguide coupler with circular RF window is attached to the third cell. The beam pipe transitions from a diameter of 3\,cm at the entrance (left) to 5\,cm at the exit (right). The total flange-to-flange length is about 548.8\,mm.}
\label{fig:BoosterImage}
\end{figure}

In the subsequent design step, the individual cell dimensions were refined to optimize field flatness and energy gain. The 915\,MHz standing wave is coupled between adjacent cells through four symmetrically arranged coupling slots. The slots are oriented to allow the magnetic field to fringe between cells, providing inductive coupling in the TM$_{010}$-like $\pi$-mode of the multi-cell structure. A waveguide-based RF coupler with a circular RF window was added to the third cell. The full assembly is shown in Figure~\ref{fig:BoosterImage}. The beam pipe diameter transitions from 3\,cm at the booster entrance to 5\,cm at its exit, providing a 1\,cm clearance to the inner dimension of the chosen flanges, see Section~\ref{sec:BeamDynamics}. The total flange-to-flange length of the structure is approximately 548.8\,mm. With the coupler included in the RF model, a field flatness of about 97.9\,\% was achieved.\par

\begin{figure}[H]
\centering
\includegraphics[width=.5\linewidth]{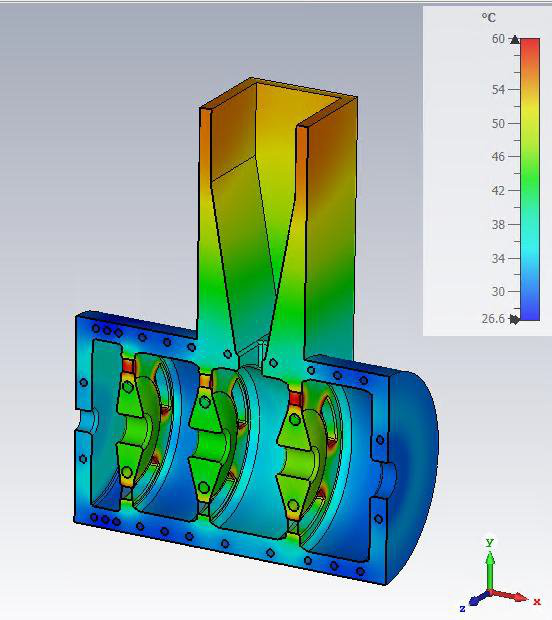}
\caption{CST thermal simulation of the four-cell booster cavity assuming water cooling at 20\,$^\circ$C. The simulation corresponds to an energy gain of 565\,keV and a total thermal dissipation of 33.5\,kW. The maximum temperature of 66\,$^{\circ}$C is reached at the edges of the cell-to-cell coupling holes.}
\label{fig:BoosterThermnalSim}
\end{figure}

Following particle tracking simulations, CST \cite{CST} was used to perform a thermal analysis of the structure, shown in Figure~\ref{fig:BoosterThermnalSim}. The simulation targeted an energy gain of 565\,keV, corresponding to an exit energy of 600\,keV — a safety margin of approximately 9\% above the 550\,keV design goal — and yielded a total thermal dissipation of 33.5\,kW. The cooling scheme evaluated assumes simple water cooling with coolant at 20\,$^{\circ}$C and a heat transfer coefficient of 6000\,W/(m$^2$\,K), under which a maximum structure temperature of 66\,$^{\circ}$C is predicted. RI also provided a budgetary cost estimate of approximately \$485k for a first prototype booster cavity, with subsequent units estimated at around \$390k, reflecting a reduction of approximately \$100k due to recurring production savings.\par 

\section{SRF Cryomodule}
The cryomodule serves as the central component of the accelerator, housing the SRF cavity responsible for the main beam energy gain, as illustrated in Figure~\ref{fig:KinEnergy}. A key function of the cryomodule is to facilitate the transition from the warm --- and, in the case of the booster, ``high-heat-load'' --- beamline sections to the cryogenic SRF environment; accordingly, warm-to-cold transitions are incorporated at both ends of the module. The beampipe inner diameter is 60\,mm at the cryomodule entrance and expands to 150\,mm at the exit, with the transition located at the position of the optional HOM beamline absorber (BLA). The principal functional elements of the cryomodule are the fundamental power coupler (FPC), the five-cell SRF cavity, the cryocoolers with their associated thermal links, and the thermal and magnetic shielding. Each of these is described in detail in the subsections that follow, including a description of the assembly procedure for the cold string and its connection to the cryocoolers. Vacuum components for the insulation vacuum of the outer tank, as well as diagnostics such as temperature sensors and magnetic field probes, are not discussed further in this conceptual design study.\par

\subsection{Fundamental Power Coupler}\label{sec:FPC}
The fundamental power coupler serves as the critical link between the RF power source and the SRF cavity, facilitating power transfer from room temperature outside the cryomodule to the cryogenic environment of the cavity. In the maximum beam-loaded case, the FPC must transfer up to 1\,MW of RF power. A common approach to reduce the power load on each individual coupler is to split this power between two FPCs mounted on opposing ports of the cavity.\par 
As an alternative to the conventional twin-coupler approach, this project investigated a beamline coaxial FPC concept. This design was originally developed at KEK in the context of the coaxial beam pipe coupler for the KEKB superconducting crab cavity~\cite{KEK1,KEK2} and subsequently studied at Jefferson Lab in the context of high-gradient RF photocathode electron guns~\cite{RimmerFPC1,RimmerFPC2}. It has also been demonstrated in the context of SRF electron guns at Brookhaven National Laboratory~\cite{BNLGun} and at the Naval Postgraduate School~\cite{NPSGun}. The principal advantages of the beamline coaxial FPC over a conventional side-coupled design are twofold. First, the absence of dedicated coupler ports on the cavity body reduces the geometric complexity of the niobium structure, simplifying both manufacturing and the handling required for Nb$_3$Sn coating and copper plating operations. Second, the inner conductor of the coaxial FPC shields the electron bunches from the warm-to-cold transition bellows at the cryomodule entrance.\par
\begin{figure}[H]
\centering
\includegraphics[width=\linewidth]{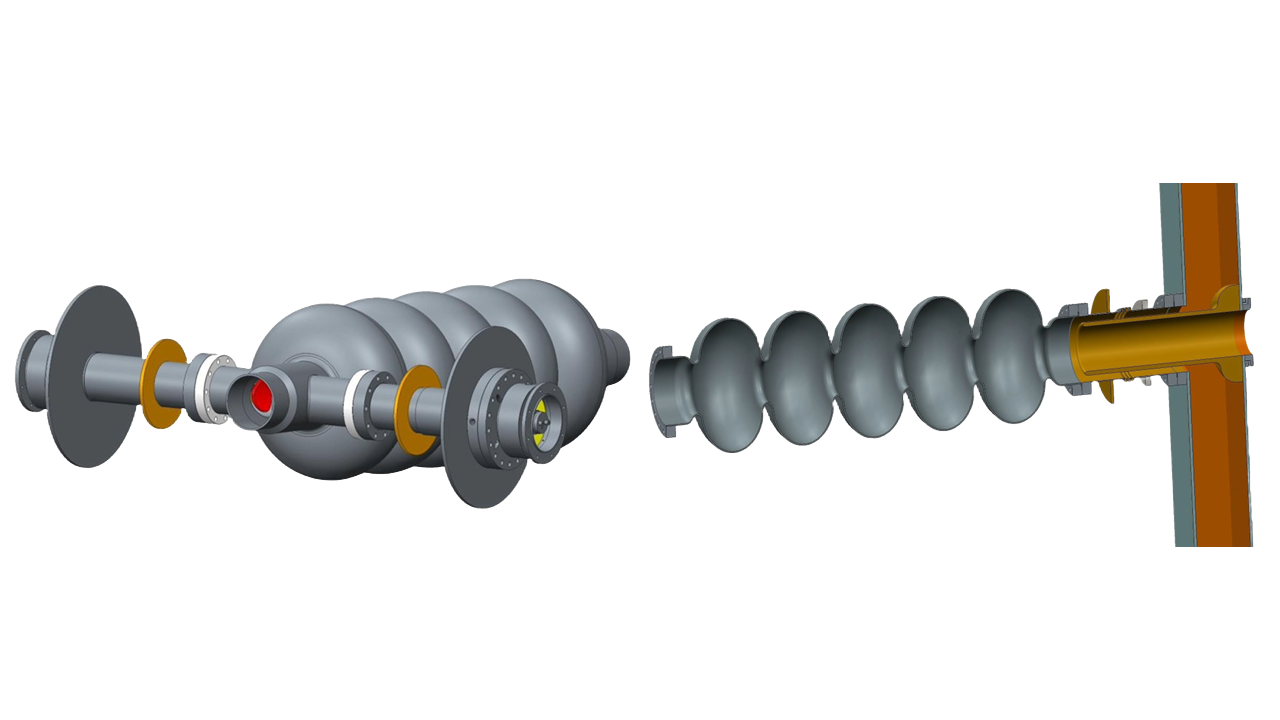}
\caption{Comparison of the two fundamental power coupler concepts studied for the 915\,MHz five-cell cryomodule: The conventional twin coupler-port coaxial design (left) and the beamline coaxial FPC design (right). In both cases, copper RF shields are included in the cold coaxial volume. Figure adapted from~\cite{SRF2023}.}
\label{fig:FPCConcepts}
\end{figure}

 
A thermal study was conducted to compare the heat loads of the classical twin-FPC design with those of the beamline coaxial concept, illustrated in Figure~\ref{fig:FPCConcepts}. In both cases, copper RF shields in the form of tubes lining the coaxial volume were included in the model, and two Sumitomo RDE-418D4 cryocoolers with a nominal cooling capacity of 2\,W at 4\,K were assumed per coupler~\cite{SumitomoRDE418D}. It should be noted that this thermal model is limited to the FPC section and its two dedicated cryocoolers, and does not include the SRF cavity itself or its separate cryocooler array. The beamline coaxial design was found to reduce the heat load to the cryocooler second stages by approximately 7.7\% and to the first stages by approximately 9.7\% relative to the twin-FPC design, yielding total loads of 4.8\,W and 48.8\,W, respectively. The corresponding simulated temperatures at the thermal intercepts are 4.5\,K at the second-stage intercept located at the cavity flange, and 33.9\,K at the first-stage intercept of the thermal shield~\cite{SRF2023}.\par 

\begin{figure}[H]
\centering
\includegraphics[width=.8\linewidth]{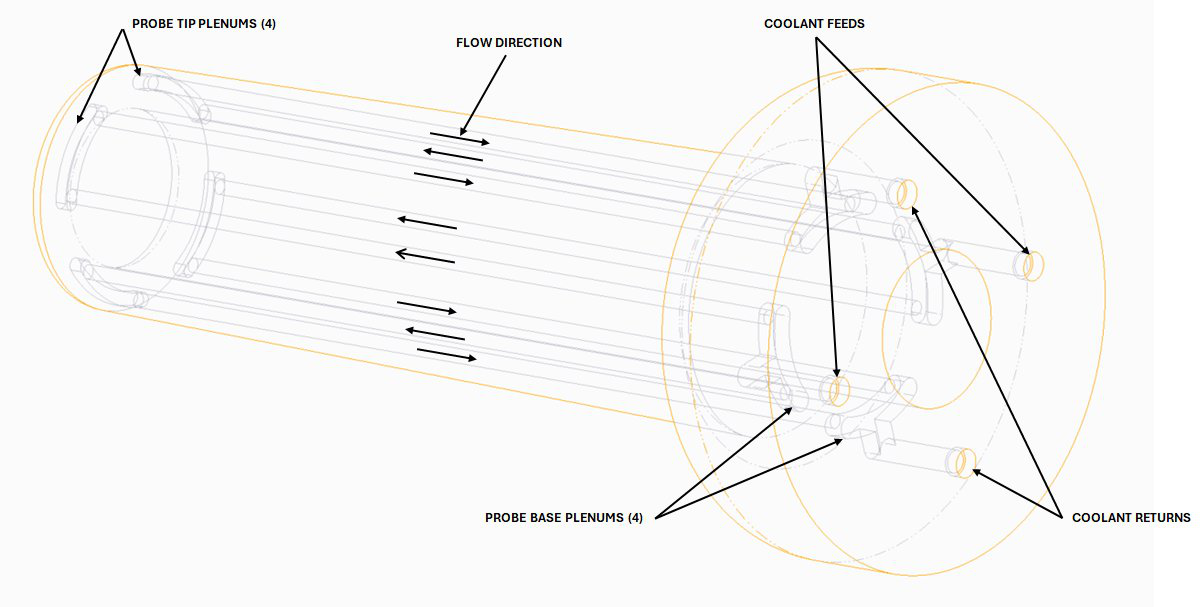}
\caption{Cross-sectional view of the inner conductor of the beamline coaxial FPC, showing the integrated water cooling circuit. Coolant is fed from the base plenum through four parallel channels running the length of the conductor and returns via a second set of channels, with the flow direction alternating between adjacent channels to ensure uniform thermal management along the inner conductor under high-power RF operation.}
\label{fig:FPCWaterCooling}
\end{figure}

Following this comparison, the design was further refined. The outer surface of the inner conductor was realized as a tapered structure in order to suppress multipacting by varying the local impedance along the coaxial transmission line. Water cooling channels were also integrated into the inner conductor body to manage ohmic heating under high-power operation, as shown in Figure~\ref{fig:FPCWaterCooling}.\par 

\begin{figure}[H]
\centering
\includegraphics[width=.8\linewidth]{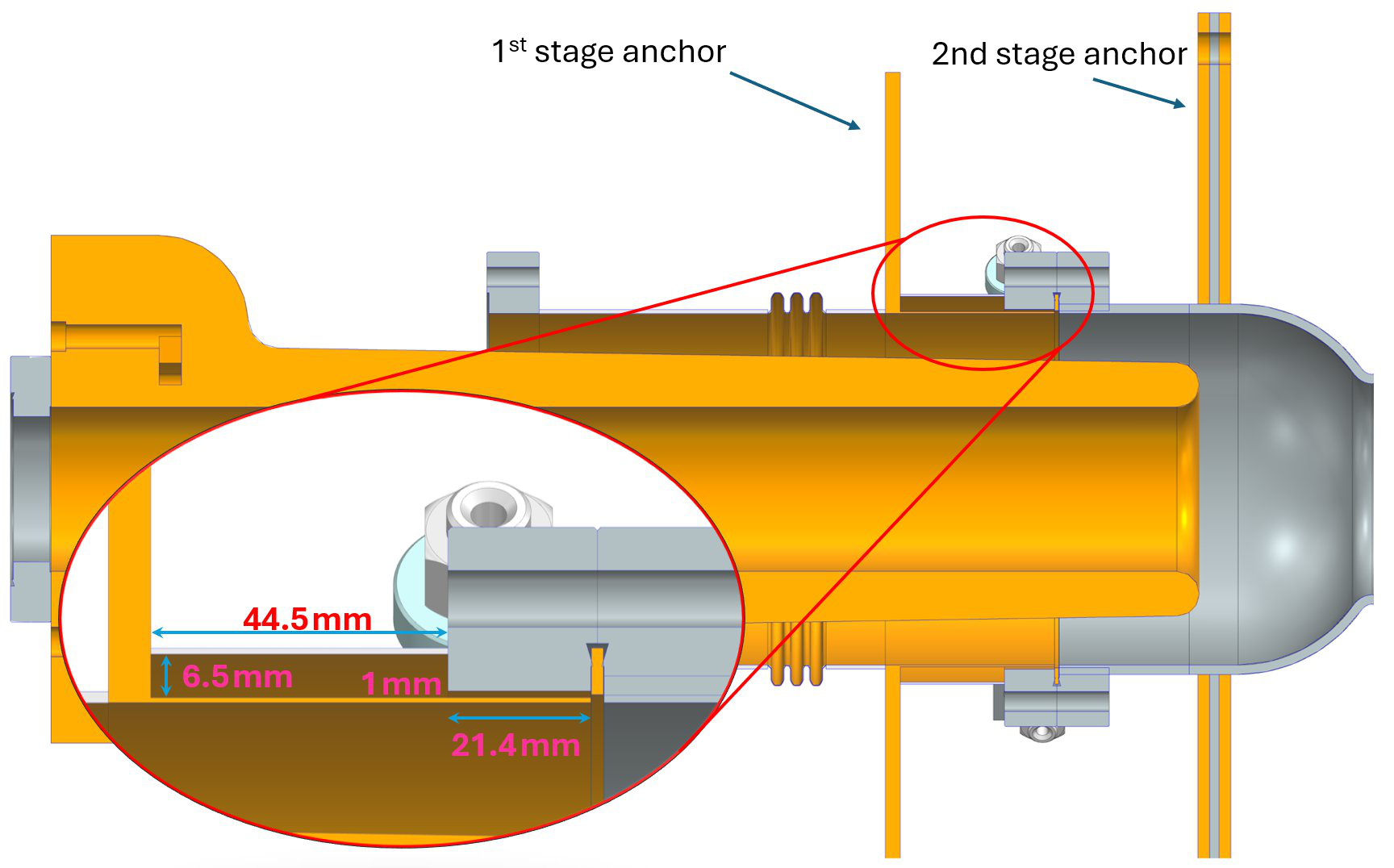}
\caption{Cross-sectional detail of the beamline coaxial FPC. The vertical copper structure visible in the right half of the image represents the first-stage thermal anchor, connecting the outer conductor to the thermal shield of the cryomodule---i.e., the heat intercept link to the first stages of the cryocoolers. The second-stage thermal anchor, providing the thermal link to the second stages of the cryocoolers, is realized by the sandwich 
structure visible at the right end of the image on the cavity beam pipe section. The stainless steel tube between the cavity flange and the first-stage anchor receives 3\,$\mu$m of copper plating, the warm-to-cold transition bellows 15\,$\mu$m, and the section between the bellows and the waveguide transition 25\,$\mu$m. The RF shield inside the cold coaxial volume, shown in detail in the inset, is fabricated from solid copper. There is a gap between this shield and the cavity flange to reduce the heat load on the cavity and the first stages of the corresponding cryocoolers.}
\label{fig:DetailFPC}
\end{figure}

\begin{figure}[H]
\centering
\includegraphics[width=\linewidth]{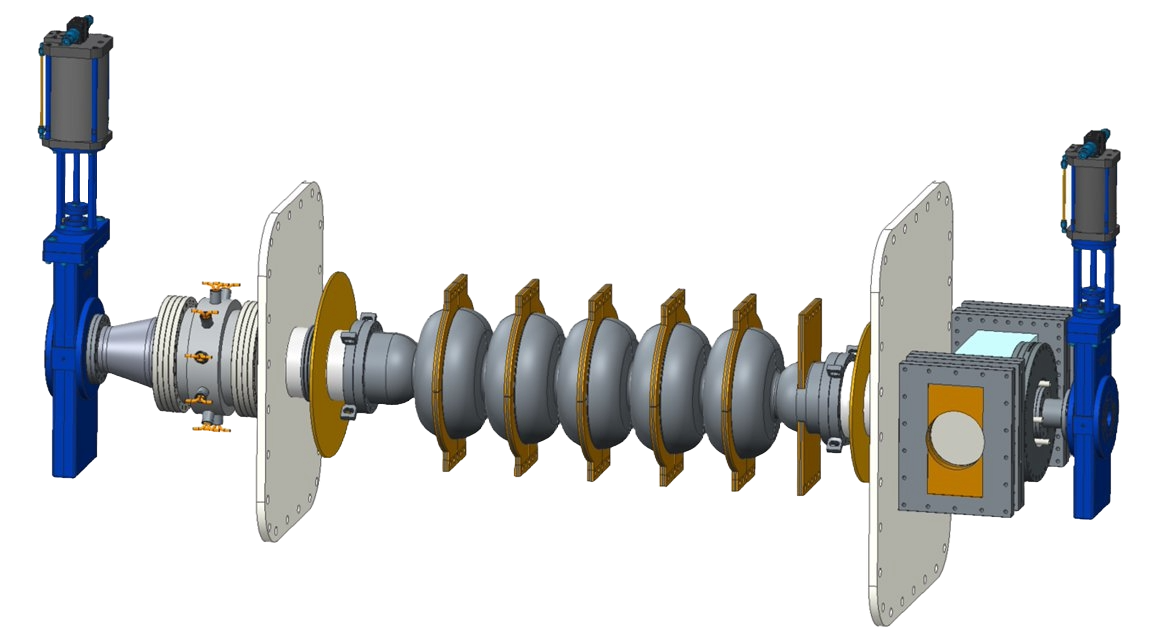}
\caption{Three-dimensional rendering of the full cold-string assembly, showing the 915\,MHz five-cell Nb$_3$Sn cavity with the beamline coaxial FPC and the warm-to-cold transition on the injector side. A placeholder model of an HOM beamline absorber (BLA) is included to the left of the warm-to-cold transition and the grey interface plate that mates to the cryomodule tank. The warm RF windows are integrated into the external waveguide system outside the cryomodule. Gate valves at either end of the string allow independent venting and assembly of the beamline sections.}
\label{fig:ColdString}
\end{figure}

The copper plating thicknesses of the stainless steel surfaces inside the outer conductor---that is, along the beamline---were assigned according to the local RF field environment. The stainless steel tube facing the cavity receives 3\,$\mu$m of copper plating, the bellows themselves 15\,$\mu$m, and the section between the bellows and the waveguide transition 25\,$\mu$m. The RF shield itself is fabricated from solid copper. These details are shown in Figure~\ref{fig:DetailFPC}. The warm RF windows are incorporated into the waveguide system outside the cryomodule. Although their longitudinal position relative to the doorknob transition has not yet been RF-optimized in the current design, it can be adjusted as required. The full cold-string assembly, including the placement of the RF windows, is shown in Figure~\ref{fig:ColdString}.\par 

\begin{figure}[H]
\centering
\includegraphics[width=.5\linewidth]{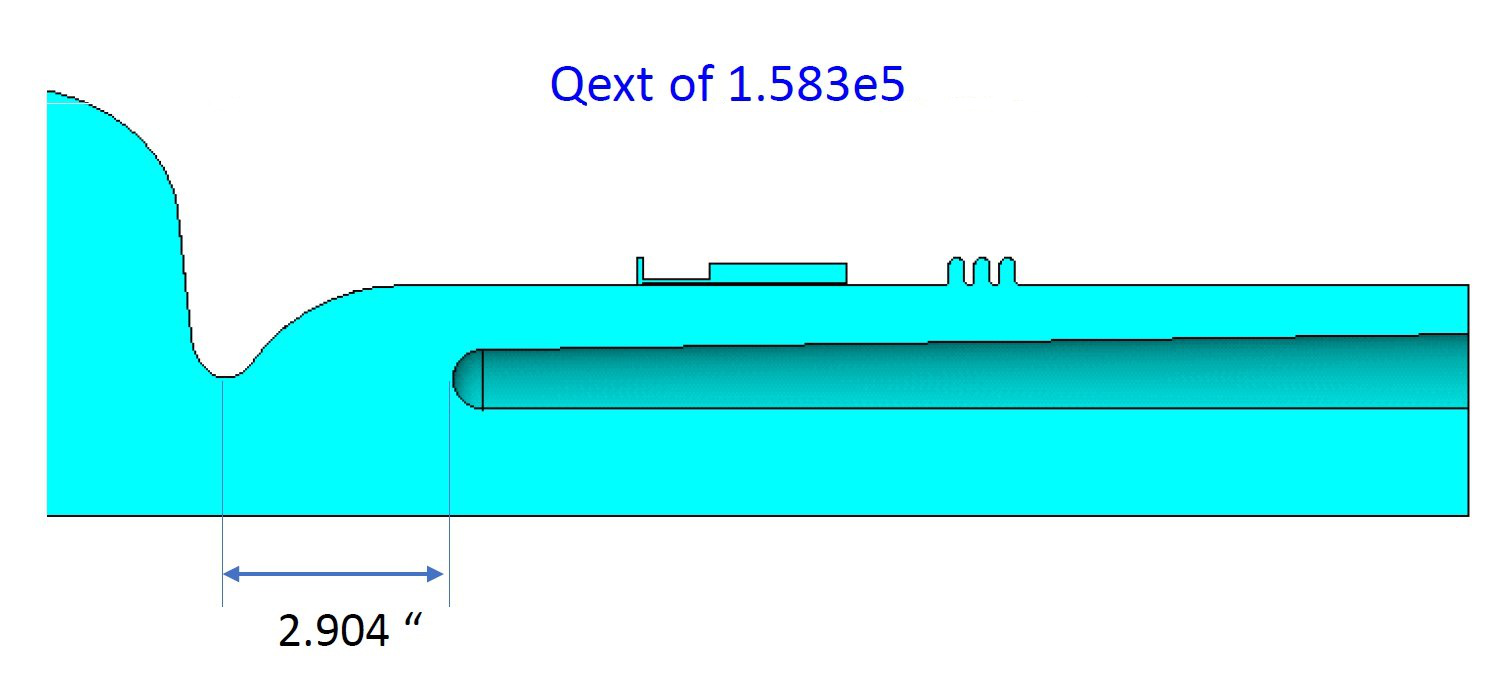}
\caption{CST simulation result for the beamline coaxial FPC geometry: A penetration depth of 2.904\,in, corresponding to 73.8\,mm, yields the design value of $Q_\mathrm{ext} = 1.583 \times 10^5$, corresponding to a loaded bandwidth of $\Delta f \approx 5.78\,\mathrm{kHz}$ at 915\,MHz.}
\label{fig:Q_ext}
\end{figure}

The required external quality factor $Q_\mathrm{ext}$ is determined by the cavity voltage, the cavity geometry, and the design beam current. For a beam loading-dominated system operating well off the generator-matched condition, $Q_\mathrm{ext}$ is given by
\begin{equation}
    Q_\mathrm{ext} = \frac{V}{(R/Q) \cdot I_b},
\end{equation}
\noindent where $V$ is the desired accelerating voltage, $R/Q$ is the cavity geometry factor, and $I_b$ is the average beam current. With $V = 10\,\mathrm{MV}$, $R/Q = 631.4\,\Omega$, and $I_b = 100\,\mathrm{mA}$, the required external $Q$ evaluates to
\begin{equation}
    Q_\mathrm{ext} \approx 1.583 \times 10^5.
\end{equation}
This value is set by the penetration depth of the inner conductor into the cavity beam pipe, as illustrated in Figure~\ref{fig:Q_ext}, and corresponds to a loaded bandwidth of $\Delta f \approx 5.78\,\mathrm{kHz}$---characteristic of this strongly beam-loaded operating regime.\par 

\subsection{SRF Cavity -- RF Design}\label{sec:SRFCavityRF}
The operating frequency of the five-cell SRF cavity was chosen as 915\,MHz. This frequency is motivated by the development of high-power industrial magnetrons at Jefferson Lab as an alternative, high-efficiency RF source for SRF accelerators~\cite{magnetron915-SRF2023,magnetron915-IPAC2024}. Magnetrons are projected to achieve wall-plug efficiencies exceeding 85\%, making them an attractive option for CW operation. In addition, solid-state amplifiers (SSAs) have made significant recent progress at 1.3\,GHz for SRF research machines~\cite{SSA1,SSA2}, and the proximity of 915\,MHz to this frequency supports future compatibility with existing SSA-based RF power technology should that approach be preferred.\par 
The cavity cells are designed for $\beta$\,=\,1, which is made possible by the beam energy delivered by the normal-conducting four-cell booster, as described in the earlier sections on the booster and beam dynamics. This choice keeps the cell geometry simple and uniform across all five cells. No additional ports for HOM dampers are incorporated into the cavity body; instead, HOM suppression relies on propagation of higher-order modes through the large-diameter beampipe, as discussed below. Combined with the beamline FPC design and the straightforward cell shape, this approach is intended to simplify both manufacturing and handling of the cavity.\par 
The number of cells was derived from the target operating gradient and recent experimental results for multi-cell Nb$_3$Sn cavities, which have demonstrated accelerating gradients in the range of 11--15\,MV/m~\cite{Gradient1,Gradient2}. To achieve 10\,MeV operation across the five-cell structure, a design gradient of 12.2\,MV/m is required.\par 
The inner diameter of the beampipe connecting to the cavity was chosen to be 150\,mm. This large aperture serves two purposes: it accommodates the coaxial beamline FPC design, and it ensures that the TE$_{11}$ dipole mode, with a cutoff frequency of approximately 1.17\,GHz, can propagate freely out of the cavity and into a beamline absorber outside the cryomodule.\par
\begin{figure}[H]
\centering
\includegraphics[width=.7\linewidth]{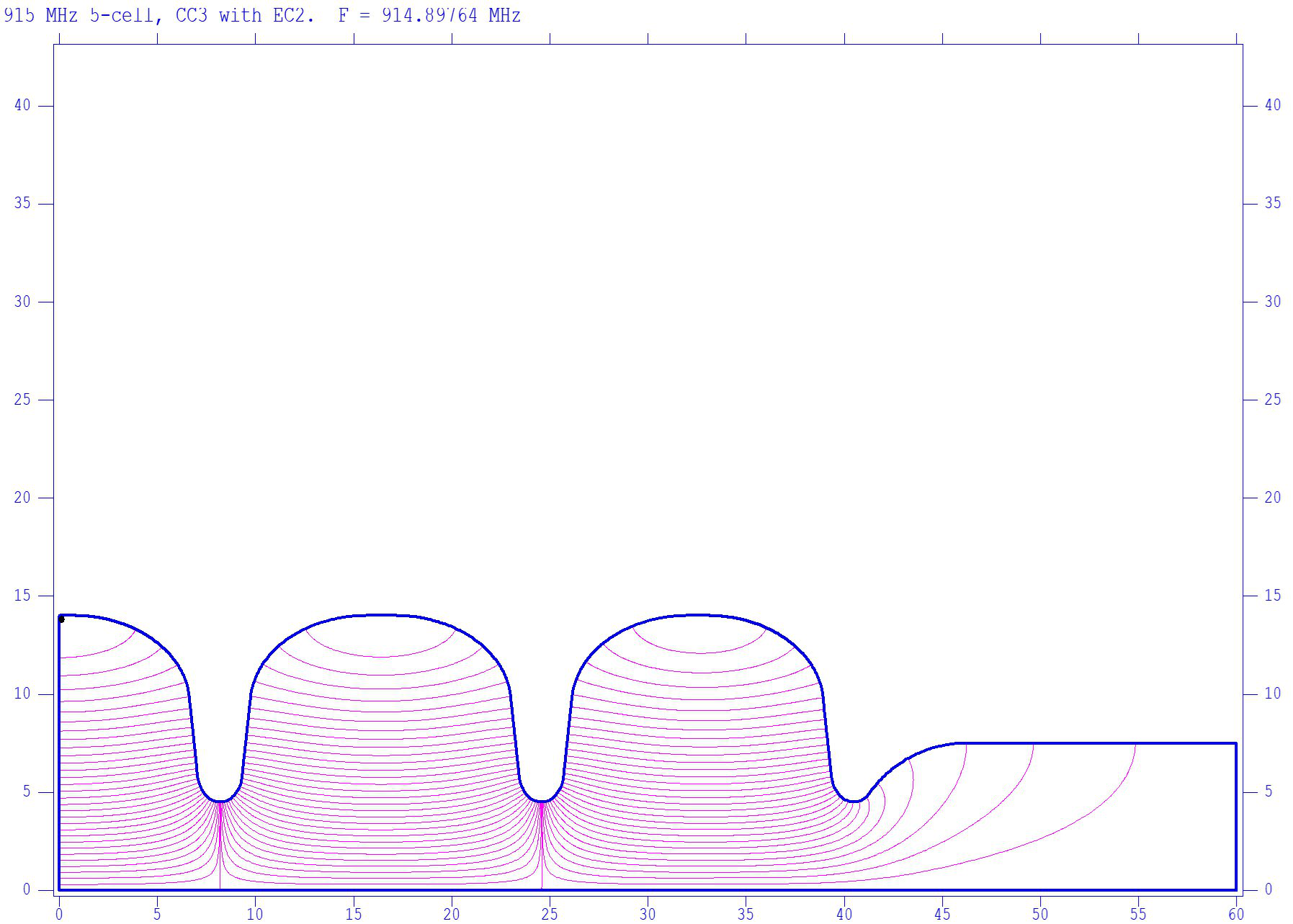}
\caption{SuperFish simulation of the accelerating $\pi$-mode of the 915\,MHz five-cell SRF cavity. The field distribution confirms uniform excitation across all cells, with field concentration at the irises as expected for the TM$_{010}$ $\pi$-mode.}
\label{fig:SF-FiveCell}
\end{figure}

 
The RF design of the cavity was performed using SuperFish~\cite{SuperFish} and BuildCavity~\cite{BuildCavity1,BuildCavity2}. The cell shape was optimized to minimize the ratio of peak surface magnetic field to accelerating gradient, $B_p/E_{acc}$, while maintaining a large iris diameter to promote strong cell-to-cell coupling and HOM propagation. The resulting design parameters are summarized in Table~\ref{tab:CavityParameters}, and the simulated field profile of the accelerating $\pi$-mode obtained from SuperFish is shown in Figure~\ref{fig:SF-FiveCell}.\par 

\begin{table}[H] 
\caption{RF design parameters of the 915\,MHz five-cell SRF cavity obtained from SuperFish simulations. The geometry factor $G$ and shunt impedance $R/Q$ are intrinsic cavity parameters independent of surface resistance. The ratios of peak surface electric and magnetic fields to accelerating gradient, $E_p/E_{acc}$ and $B_p/E_{acc}$, characterize the cavity shape and determine the operational margins with respect to field emission and the superheating critical field of the superconductor, respectively.}
\label{tab:CavityParameters}
\begin{tabularx}{\textwidth}{CC}
\toprule
\textbf{parameter}	& \textbf{value}\\
\midrule
$f$ & 914.9\,MHz\\
$R/Q$ & 631.4\,$\Omega$\\
$G$ & 278.7\,$\Omega$\\
$E_p/E_{acc}$ & 2.243\\
$B_p/E_{acc}$ & 3.783\,$\frac{\textup{mT}}{\textup{MV/m}}$\\
\bottomrule
\end{tabularx}
\end{table}

\begin{figure}[H]
\centering
\includegraphics[width=\linewidth]{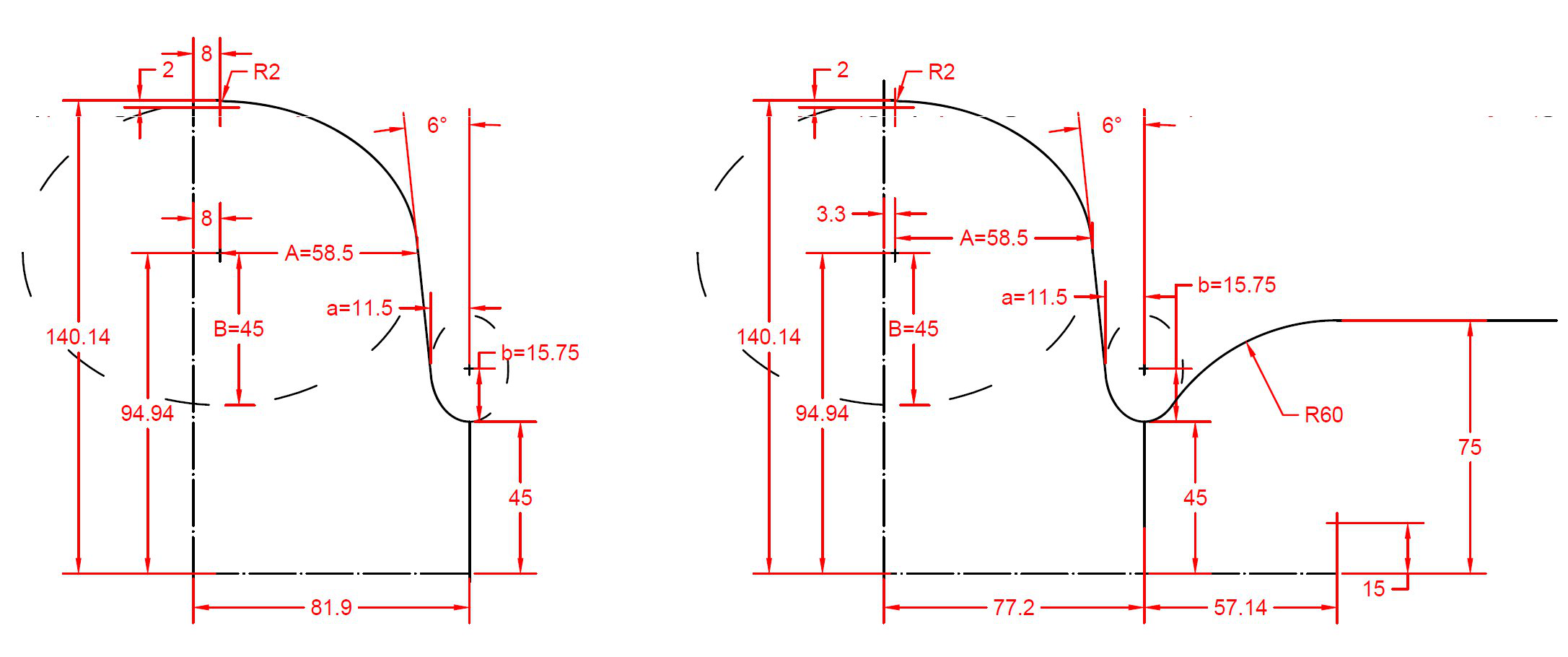}
\caption{Cross-sectional dimensions of the 915\,MHz five-cell cavity half-cells (all dimensions in mm). \textit{Left:} Center half-cell showing the equator region with weld preparation geometry (0.2\,mm undercut, 2\,mm arc radius) and key shape parameters. \textit{Right:} End half-cell showing the transition to the 150\,mm inner diameter beampipe via a 60\,mm blend radius, with a half-cell length of 77.2\,mm and beampipe transition 
section of 57.14\,mm.}
\label{fig:CavityDimensions}
\end{figure}

This cavity design is a revised iteration of the model presented in~\cite{SRF2023}. Several modifications were introduced in the present version. Straight sections were added in the equator region to provide 
attachment points for conduction-cooling rings. A weld preparation profile consisting of a 0.2\,mm undercut and a 2\,mm arc radius was incorporated at the equator, as shown in Figure~\ref{fig:CavityDimensions}. Frequency tuning of the end cells is achieved through a trim of these straight sections, with the end half-cell trimmed by $-$4.7\,mm relative to the center half-cell. The transition from the cavity iris to the beampipe was optimized to suppress multipacting by avoiding local minima in the electric field profile in that region. The nominal wall thickness is 4\,mm, chosen to provide adequate mechanical stiffness for a cavity of this aperture intended for Nb$_3$Sn coating. Additional stiffening rings between cells and at the beampipe transitions may be required; a detailed mechanical analysis based on this cell shape is presented in the study of a two-cell prototype in~\cite{915TwoCell}.

\subsection{SRF Cavity -- Thermal Design}\label{sec:SRFCavityThermal}
The primary objective of the cryogenic design is to sustain the superconducting state of the Nb$_3$Sn-coated cavity at the target accelerating gradient of 12.2\,MV/m. Based on experience gained from the conduction-cooled single-cell prototype \cite{Ciovati2023}, stable operation is expected in the temperature range of 5--7\,K, where the cryocoolers' available cooling power and the cavity's RF heat load come into balance.\par 
The RF power is delivered to the cavity through a beamline coaxial FPC at a total input of approximately 1\,MW, necessitating two dedicated cryocoolers assigned to the FPC thermal intercepts. The cryocooler baseline for this design is the Sumitomo Gifford-McMahon two-stage unit, model RDE-418D4, with a nominal second-stage cooling capacity of 2\,W at 4\,K \cite{SumitomoRDE418D}. Within the cryomodule, the first stages of the cryocoolers serve the thermal shield and the FPC intercept, while the second stages are thermally linked to the cavity equator rings.\par 
To determine the number of cryocoolers required and evaluate design margins, finite element thermal simulations were performed in ANSYS \cite{Ansys}. The local RF surface magnetic field distribution was imported from the corresponding CST Microwave Studio model \cite{CST} and scaled with the accelerating gradient. At each surface element, the surface resistance $R_s$ was evaluated as a function of both the local temperature and the local RF surface magnetic field, so that the field dependence of $R_s$ enters explicitly and not only through the dissipated power density. As the dissipated power in turn determines the temperature, the simulations were solved iteratively until $R_s$ and the temperature field were self-consistent. Three scenarios for the cavity surface resistance were defined based on assumptions for the cooldown temperature gradient, the ambient magnetic field during the superconducting transition, and the intrinsic residual resistance, following the approach established in \cite{SRF2023}. These cases, labeled ``good'', ``medium'', and ``bad'', are summarized in Table~\ref{tab:ThermalCases}.\par 

\begin{table}[H]
\caption{Input parameters for the three surface resistance cases used in the thermal analysis.}
\label{tab:ThermalCases}
\begin{tabularx}{\textwidth}{L|CCCC}
\toprule
& \textbf{Temperature Gradient} & \textbf{Magnetic Field} & \textbf{Intrinsic $R_\mathrm{res}$} & \textbf{Total $R_\mathrm{res}$}\\
& [K/m] & [$\upmu$T] & [n$\Omega$] & [n$\Omega$]\\
\midrule
$R_s$ ``good''   & 0.1 & 0.2 & 2 & 3.5\\
$R_s$ ``medium'' & 1   & 0.5 & 3 & 9.2\\
$R_s$ ``bad''    & 3   & 1   & 5 & 20.8\\
\bottomrule
\end{tabularx}
\end{table}

In parallel with the number of cryocoolers, the simulations explored different strategies for conducting heat from the cavity wall to the cold heads. The original single-cell design relied on full copper cladding of the exterior cavity surface \cite{Ciovati2018}, a scheme that proved effective thermally but introduced several drawbacks when considered for multi-cell structures. The large mass of copper required adds significant weight to the overall assembly, and the mismatch in the coefficient of thermal expansion between copper and niobium causes a mechanical pinch on the cavity during cooldown: as the copper contracts more than the underlying niobium substrate, compressive stress is transferred to the cavity walls, producing a measurable shift in the resonant frequency and inducing strain in the Nb$_3$Sn film. Since the superconducting properties of Nb$_3$Sn are sensitive to strain, this can result in a degradation of the surface resistance and a reduction of the intrinsic quality factor $Q_0$. Both effects were observed during the single-cell prototype campaign \cite{Ciovati2023}. An alternative approach, successfully demonstrated at Fermilab, attaches high-purity aluminum thermal links to welded niobium rings at the cell equators \cite{Ram2020}. The present design seeks to combine the flexibility of copper thermal links with niobium equator rings and localized copper plating restricted to the equator region, building on the concept described in \cite{SRF2023}. This partial plating strategy was shown to alleviate the weight and mechanical pinch concerns of full cladding while preserving adequate thermal contact, as demonstrated through the three-cell prototype program \cite{3cell2026}.\par
\begin{figure}[H]
\centering
\includegraphics[width=.3\linewidth]{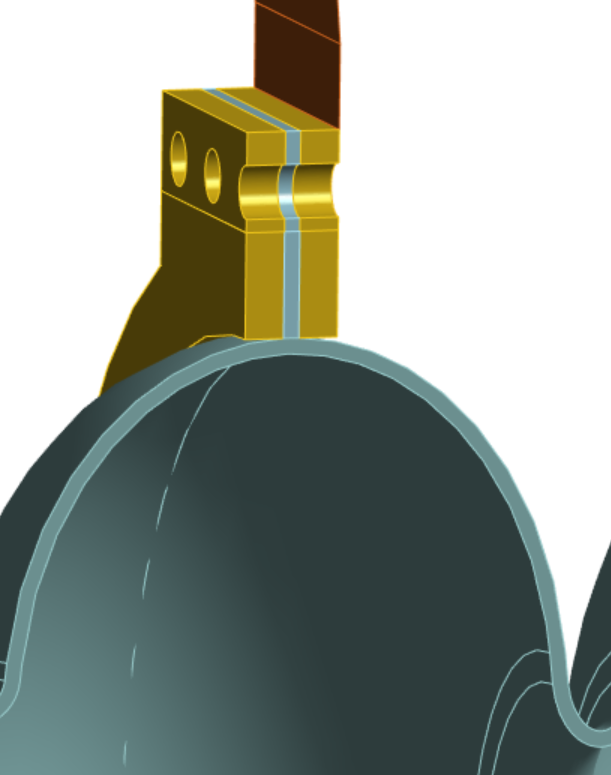}
\caption{Cross-sectional view of the equator ring heat sink in the ANSYS model. The niobium equator ring is sandwiched between copper plating layers of 10\,mm on both sides.}
\label{fig:HeatSinkSandwich}
\end{figure}

\begin{figure}[H]
\centering
\includegraphics[width=\linewidth]{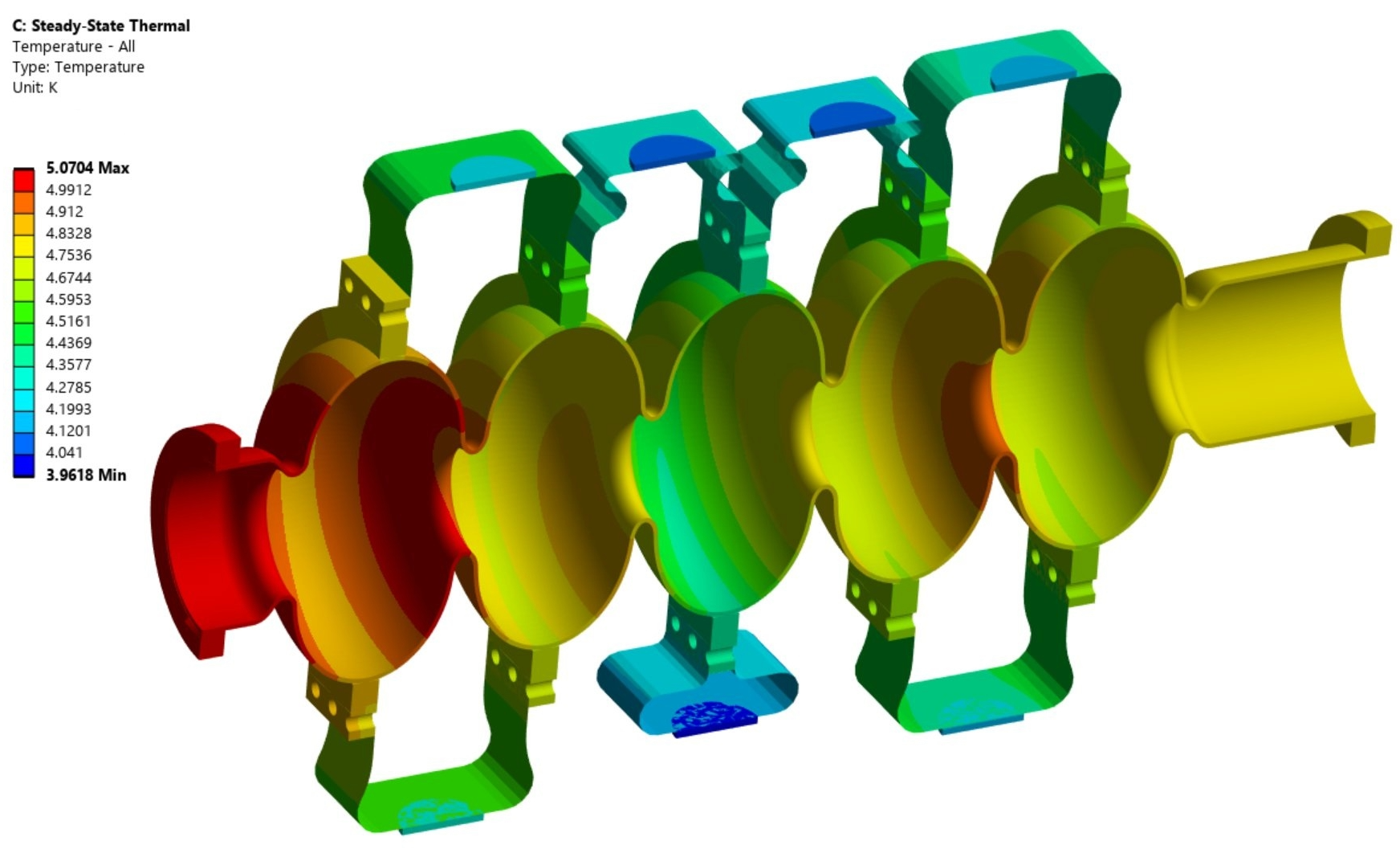}
\caption{Steady-state temperature distribution of the five-cell cavity from the ANSYS thermal simulation, shown as a cutaway view together with the thermal straps, for the ``good'' surface resistance case with 10\,mm of copper plating per side at the maximum accelerating gradient of 15.4\,MV/m. The temperature ranges from 3.96\,K at the strap contact areas to the cryocooler second stages (blue) to a maximum of 5.07\,K at the beampipe end on the left, which is the end opposite the FPC. The FPC side is additionally cooled by the two FPC cryocoolers, which are not included in this model. The average cavity temperature is approximately 4.9\,K. Four thermal straps on the upper side and three on the lower side conduct the heat from the cell equators to the seven cavity cryocoolers.}
\label{fig:ThermalSim}
\end{figure}

 
Following the revised cavity geometry, the thermal analysis converged on a configuration of seven RDE-418D4 cryocoolers for the cavity itself -- four mounted above and three below -- with equator rings comprising a 4\,mm niobium ring matching the cavity wall thickness and copper plating on each side. A cross-sectional view of this heat sink arrangement is shown in Figure~\ref{fig:HeatSinkSandwich}. The heat path from the cavity to the cold heads was modeled using design assumptions for the thermal conductance of each strap, based on earlier measurements~\cite{Ciovati2023}: 17.5\,W/K for the thermal strap itself, 15.8\,W/K for the joint at the cell equator, and approximately 8.8\,W/K for the interface between the strap and the second stage of the cryocooler. The latter is the lowest of the three and, as experience from earlier tests confirms, constitutes the thermal bottleneck of the heat path; the quality of this interface is therefore the most critical factor for the thermal performance of the conduction-cooled cavity. Multiple copper plating thicknesses were studied to evaluate the sensitivity of the thermal performance to this parameter; two representative configurations, with 4\,mm and 10\,mm of copper plating per side, are summarized in Table~\ref{tab:ThermalResults} for all three surface resistance cases defined in Table~\ref{tab:ThermalCases}. For the 10\,mm per side configuration, the ``good'' surface resistance case supports a maximum accelerating gradient of 15.4\,MV/m at an average cavity temperature of approximately 4.9\,K, providing adequate margin above the design target of 12.2\,MV/m. The resulting temperature distribution across the five-cell cavity under these conditions is shown in Figure~\ref{fig:ThermalSim}. In the most conservative scenario, corresponding to the ``bad'' surface resistance case with 10\,mm per side copper plating, the maximum gradient is 12.0\,MV/m, corresponding to a final beam energy of 9.85\,MeV, which is marginally below the 10\,MeV design target. The reduced 4\,mm per side configuration performs comparably across all three surface resistance cases, with maximum gradients 0.4--0.5\,MV/m below the corresponding 10\,mm values, indicating that the additional thermal benefit of the thicker plating is moderate.\par

\begin{table}[H]
\caption{Thermal simulation results for the seven-cryocooler cavity configuration with two copper plating thicknesses per side of the niobium equator ring, evaluated for the three surface resistance cases defined in Table~\ref{tab:ThermalCases}. All cases assume a cavity wall thickness of 4\,mm and a 4\,mm thick niobium equator ring. The maximum accelerating gradient, average cavity temperature, and total RF heat load at the maximum gradient are reported for each case.}
\label{tab:ThermalResults}
\begin{tabularx}{\textwidth}{L|CCC}
\toprule
& \textbf{max. gradient} & \textbf{average temperature} & \textbf{heat load}\\
& [MV/m] & [K] & [W]\\
\midrule
4\,mm Cu per side, ``bad''    & 11.5 & 5.5 & 18.2\\
4\,mm Cu per side, ``med.''   & 13.6 & 5.2 & 15.2\\
4\,mm Cu per side, ``good''   & 15.0 & 4.9 & 13.0\\
\midrule
10\,mm Cu per side, ``bad''   & 12.0 & 5.6 & 20.3\\
10\,mm Cu per side, ``med.''  & 14.0 & 5.2 & 16.1\\
10\,mm Cu per side, ``good''  & 15.4 & 4.9 & 14.5\\
\bottomrule
\end{tabularx}
\end{table}

\subsection{Cryogenics}\label{sec:Cryogenics}
\begin{figure}[H]
\centering
\includegraphics[width=.65\linewidth]{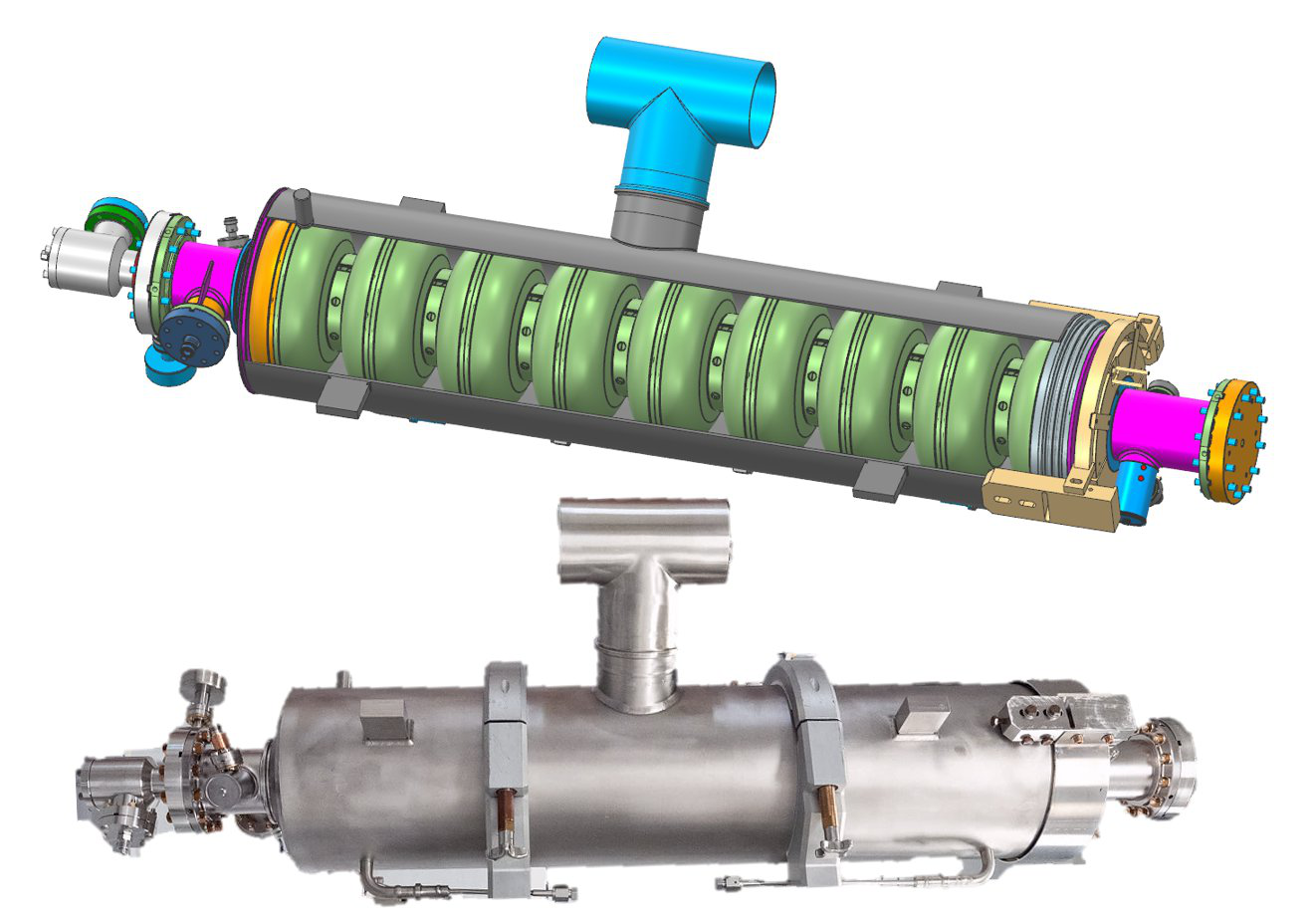}
\caption{CAD model (top) and photograph (bottom) of a multi-cell SRF cavity housed inside its helium vessel, representative of the conventional liquid-helium bath-cooled approach used in research-grade SRF accelerators. All cavity surfaces are submerged in liquid helium.}
\label{fig:TankedCavity}
\end{figure}

Conventional SRF accelerators at research facilities operate medium- to large-scale helium cryoplants, providing liquid helium as the primary cryogen---often at subatmospheric pressure, i.e.\ at 2\,K. In this configuration, all cavities are submerged in liquid helium inside a dedicated helium vessel, as illustrated in Figure~\ref{fig:TankedCavity}. While this approach provides excellent and uniform cooling of all cavity surfaces, it requires a substantial cryogenic infrastructure, including a helium liquefaction or refrigeration plant, liquid nitrogen precooling, and dedicated cryogenic transfer lines.\par 

The concept of a compact SRF accelerator for industrial applications fundamentally changes the cryogenic requirements. Based on the use of Nb$_3$Sn cavities operating at 4\,K, the total heat load of a single-cavity cryomodule is only around 15--25\,W at 4\,K. Commercial cryoplants, however, do not typically address such small capacities. The lower end of standard product ranges is around 100--150\,W at 4\,K. Operating a plant far below its design point results in poor thermodynamic efficiency, while commissioning a custom small-capacity plant represents a significant non-recurring engineering cost and is unsuitable for serial industrial deployment. Although such one-off designs exist for specific research applications, they are not a viable path for the compact industrial accelerator use case considered here. For context, a cryoplant in the 100--150\,W class is estimated to require an electrical input power of approximately 50--100\,kW and carries a capital cost on the order of 5--15\,M\$; however, both figures are difficult to obtain with confidence, as vendors rarely publish detailed specifications or pricing at this capacity range, and actual installed costs vary considerably with site infrastructure and procurement context.\par 
Two-stage 4\,K cryocoolers, by contrast, offer a nominal cooling capacity of 1--5\,W at 4\,K per unit, making them well-matched to the heat load of a compact Nb$_3$Sn cryomodule, \cite{SumitomoRDE418D, Cryomech}. Combining multiple cryocoolers is therefore the more practical approach for compact accelerator applications. Experience with conduction-cooled SRF systems has shown that the operational temperature is typically somewhat higher than the nominal 4\,K, usually in the range of 5-7\,K \cite{Ciovati2023, Ram2020}. At these elevated temperatures, the cooling capacity of two-stage cryocoolers is already higher than their nominal 4\,K specification. While cryocoolers require space for their associated compressor units, the flexibility of the connecting lines allows considerable freedom in compressor placement relative to the cryomodule. In contrast, a cryoplant carries a significant facility footprint and requires dedicated cryogenic transfer lines for helium distribution.\par  
For the nine-cryocooler baseline configuration of the cryomodule described in this work, the two cryocoolers dedicated to the FPC thermal intercepts each carry a second-stage load of 2.4\,W, consistent with the standalone FPC thermal model described in Section~\ref{sec:FPC}. The seven cryocoolers serving the cavity equator rings carry individual second-stage loads in the range of 2.1--2.9\,W, depending on the surface  resistance case, as established by the cavity thermal simulations summarized in Table~\ref{tab:ThermalResults}. All values fall within the operating envelope of the RDE-418D4 cryocooler at the expected operating temperatures between 4 and 6\,K.\par

\subsubsection{GM and PT Cryocoolers}
\begin{figure}[H]
\centering
\includegraphics[width=.6\linewidth]{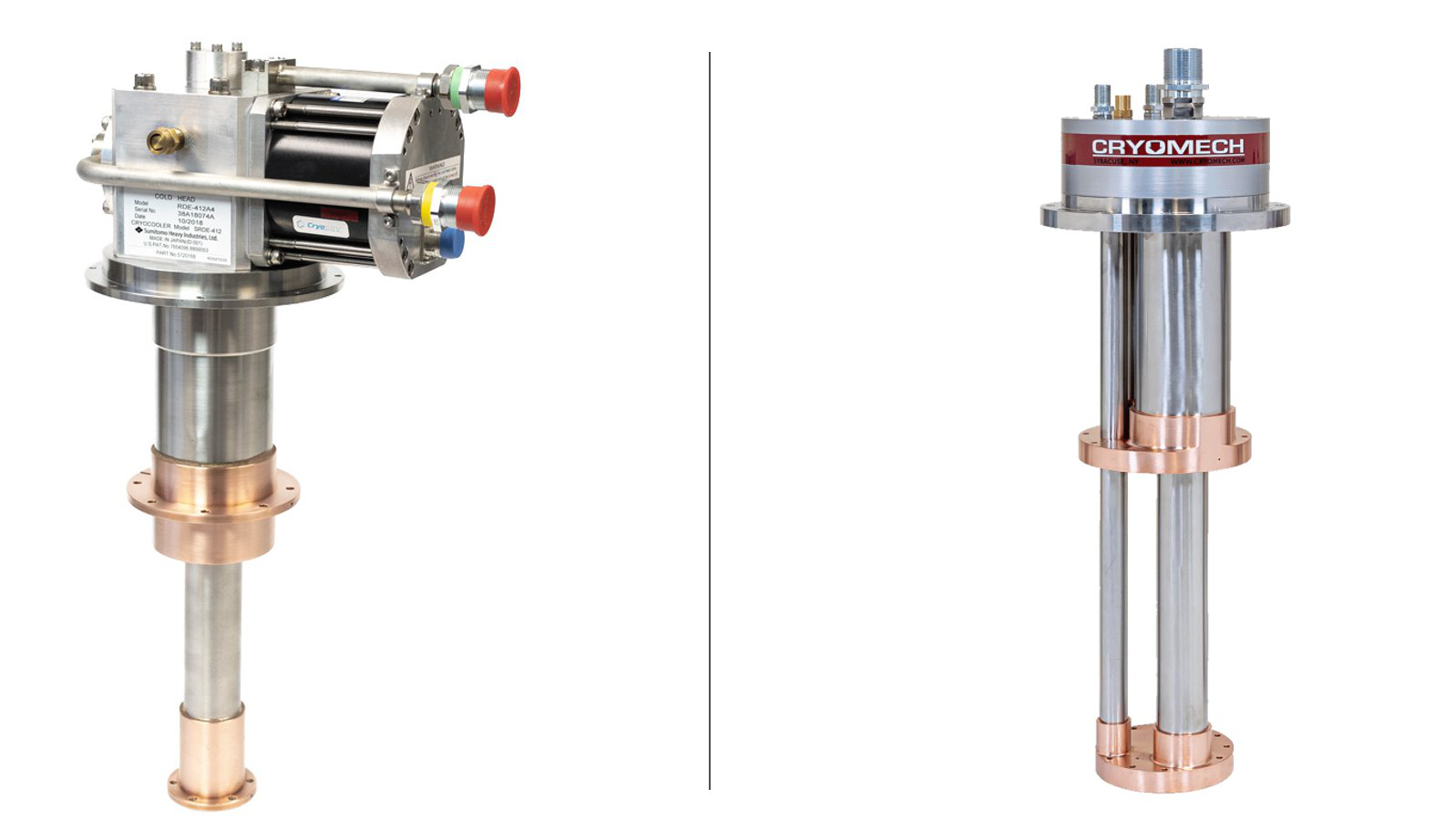}
\caption{Photographs of the Sumitomo RDE-418D4 GM cryocooler (left) and the Cryomech PT450 pulse tube cryocooler (right), representative of the two cooler types used in conduction-cooled Nb$_3$Sn SRF accelerator applications, images courtesy of Sumitomo, \cite{SumitomoRDE418D}, and Cryomech, \cite{Cryomech}.}
\label{fig:Cryocoolers}
\end{figure}

The two dominant manufacturers of two-stage 4\,K cryocoolers for SRF conduction-cooling applications are SHI Cryogenics (Sumitomo Heavy Industries) and Cryomech, now part of Bluefors. Two cooler types have been used in conduction-cooled SRF demonstrations to date: the Gifford--McMahon (GM) cryocooler and the pulse tube (PT) cryocooler. Typical examples of each are the Sumitomo RDE-418D4, a GM cryocooler with a nominal cooling capacity of 2\,W at 4\,K \cite{SumitomoRDE418D}, and the Cryomech PT420, a pulse tube cryocooler with a nominal capacity of 2\,W at 4\,K \cite{Cryomech}. Cryomech has recently released a higher-capacity pulse tube unit, the PT450, with a nominal capacity of 5\,W at 4\,K \cite{Cryomech}. Sumitomo is planning to release a 3--4\,W version of their GM cooler in the near term. A comparison of the two cooler types is given in Table~\ref{tab:Cryocoolers}, while Figure~\ref{fig:Cryocoolers} shows photographs of representative units of each type.\par 

\begin{table}[H]
\caption{Comparison of GM and PT cryocoolers for conduction-cooled SRF applications, based on \cite{SumitomoRDE418D, Cryomech} and cost estimates for 2026. For both capital and operational cost, the complete package of cryocooler and compressor is considered. Capital cost (capex) is given in k\$ per watt of cooling capacity at 4\,K; operational cost (opex) is given in kW of electrical consumption per watt of cooling capacity at 4\,K.}
\label{tab:Cryocoolers}
\begin{tabularx}{\textwidth}{CC}
\toprule
\textbf{PT cooler} & \textbf{GM cooler} \\
\midrule
less vibration, no moving parts in cold head & higher vibration caused by displacer motion \\
less impact on SRF cavity performance & requires flexible links or mechanical decoupling \\
\midrule
minimal maintenance, no moving cold parts & regular cold head maintenance required typically every 10--20\,kh runtime\\
\midrule
higher capex & lower capex \\
$\sim 30$--$45$\,k\$/W & $\sim 20$--$28$\,k\$/W \\
\midrule
higher opex & lower opex \\
$\sim 5.4$\,kW/W & $\sim 3.5$\,kW/W \\
\bottomrule
\end{tabularx}
\end{table}

The GM cryocooler offers lower capital and operational cost and imposes no orientation constraint, making it straightforward to integrate into a compact cryomodule. The displacer-driven mechanical cycle does introduce periodic vibration, which can in principle couple to the SRF cavity; however, flexible thermal links between the cold head and the cavity copper cold mass provide sufficient mechanical decoupling in practice. The PT cryocooler eliminates moving parts in the cold head entirely, resulting in lower vibration and reduced maintenance requirements, at the expense of a higher unit cost and a near-vertical orientation constraint that adds mechanical design complexity.\par 

\subsubsection{GMJT Cryocooler}
Sumitomo has also released a hybrid cryocooler combining a Gifford-McMahon pre-cooler with a Joule-Thomson (JT) expansion stage, designated the RJT-100 \cite{GMJT}. This GM-JT architecture significantly increases the available cooling capacity, reaching 9--10\,W at 4.2\,K, roughly five times that of a standard GM unit. However, the performance characteristics of the GMJT differ fundamentally from those of a conventional two-stage cryocooler. The JT stage operates by condensing helium at 4.2\,K; once the system heat load causes the operating temperature to exceed this point, helium ceases to condense and the effective cooling capacity collapses abruptly. As a consequence, the GMJT does not exhibit the gradual increase in cooling capacity with temperature that is characteristic of standard GM and PT cryocoolers---and on which a conventional capacity map is based---but instead has a hard operational ceiling at 4.2\,K. This makes the GMJT unsuitable for direct use as the primary cooler in a conduction-cooled SRF cryomodule, where the operating temperature is typically above 4.2\,K and subject to variation \cite{KEKGMJT}.\par 
The GMJT cooler is nevertheless being explored by the SRF community for use as a local helium liquefier within a standalone cryomodule, operating at or below 4.2\,K where its performance is stable. An example of such an effort is underway at FRIB \cite{FRIBCM}.\par 

\subsection{Module Design and Assembly Steps}\label{sec:CMAssembly}
The cavity design does not include a frequency tuner. This decision was made to simplify both the cavity design and the cryomodule assembly, to reduce cost, and to avoid the risk of mechanical stress on the brittle Nb$_3$Sn  coating that a tuning mechanism would introduce. The consequence of omitting a tuner is that frequency adjustment must instead be accommodated at the RF source and, correspondingly, in the injector timing; given the frequency 
stability expected from the cavity fabrication and cooldown process, this is not expected to represent a significant operational challenge.\par
\begin{figure}[H]
\centering
\includegraphics[width=\linewidth]{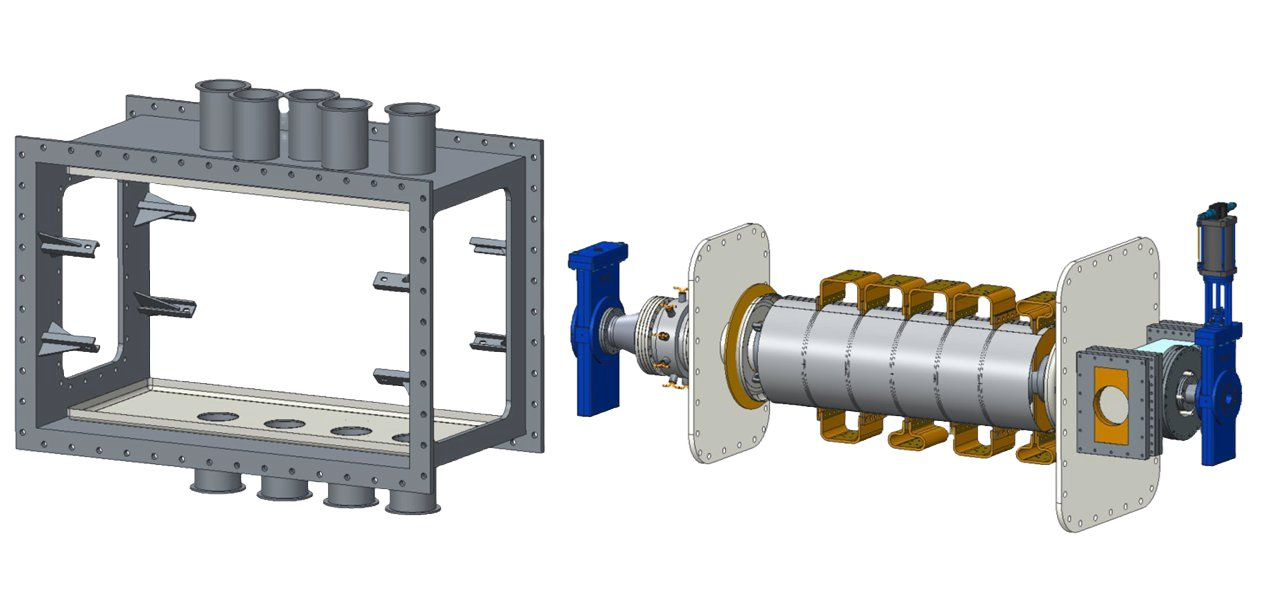}
\caption{Exploded view of the cryomodule tank and cold string prior to insertion. \textit{Left:} Box-style cryomodule tank with large side openings for assembly access and prepared top and bottom ports for cryocooler installation. \textit{Right:} Cold string assembly, built from gate valve to gate valve, comprising the upstream gate valve, the beamline coaxial FPC, the five-cell SRF cavity with inner magnet shield and thermal straps, and the downstream gate valve. The actuator of the downstream gate valve (right) is temporarily removed to allow the string to be inserted into the tank.}
\label{fig:Assembly1}
\end{figure}

 
The cryomodule design is guided by two main objectives: preserving the cleanliness of the cold mass and string assembly throughout fabrication, and streamlining the assembly sequence to minimize the risk of mishandling while 
preparing the process for industrial-scale production. To preserve cleanliness, the cold string --- comprising the SRF cavity, the beamline coaxial FPC, and the associated RF windows on the waveguide, as described in  Section~\ref{sec:FPC} --- has to be assembled entirely within a cleanroom environment. The string is built from gate valve to gate valve, as shown in Figure~\ref{fig:ColdString}, allowing the entire assembly to be hermetically 
sealed before it leaves the cleanroom. The chosen gate valves are VAT all-metal gate valves~\cite{VATValve}. For the downstream valve, the actuator is temporarily removed to allow the string to be inserted into the cryomodule tank, as shown in Figure~\ref{fig:Assembly1}. The cryomodule itself follows a box design with large side openings to provide access for assembly, and smaller prepared openings on the top and bottom faces for fixed cryocooler installation, also visible in Figure~\ref{fig:Assembly1}.\par 

\begin{figure}[H]
\centering
\includegraphics[width=0.6\linewidth]{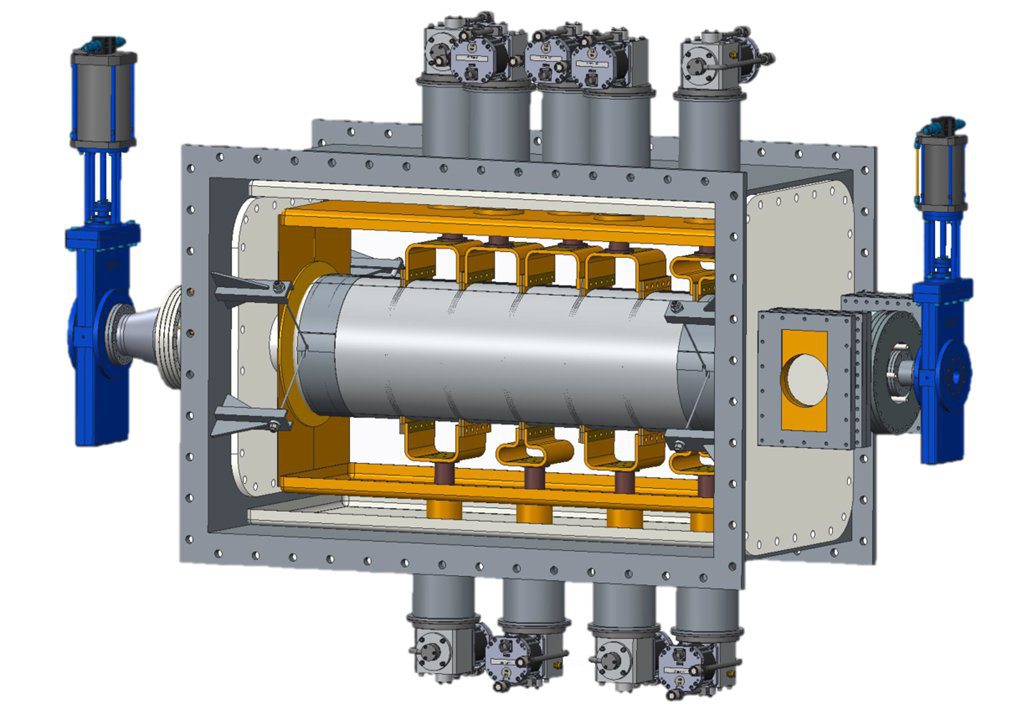}
\caption{Cutaway view of the cryomodule following string insertion and cryocooler installation. The SRF resonator, surrounded by the inner cold magnetic shield, is thermally linked to the second stages of all nine cryocoolers, mounted through the top and bottom ports of the tank.}
\label{fig:Assembly2}
\end{figure}

Prior to insertion into the tank, the inner, cold magnetic shield is installed around the SRF resonator. Because the cavity equator rings, described in Section~\ref{sec:SRFCavityThermal}, protrude through this shield, the corresponding thermal links can be installed either before or after insertion into the tank. Once the string is inserted, these links are connected to the cold heads, i.e. the second stages of the cryocoolers, using the large side openings of the tank. As established in Sections~\ref{sec:FPC} and~\ref{sec:SRFCavityThermal}, two cryocoolers are dedicated to the FPC thermal intercepts and seven to the cavity itself, for a total of nine cryocoolers per cryomodule. Since no tuner is present, no corresponding actuator or drive installation is required at this stage. Figure~\ref{fig:Assembly2} shows the resonator with its inner magnetic shield and parts of the thermal shield mounted to the second stages of all nine cryocoolers.\par 

\begin{figure}[H]
\centering
\includegraphics[width=0.6\linewidth]{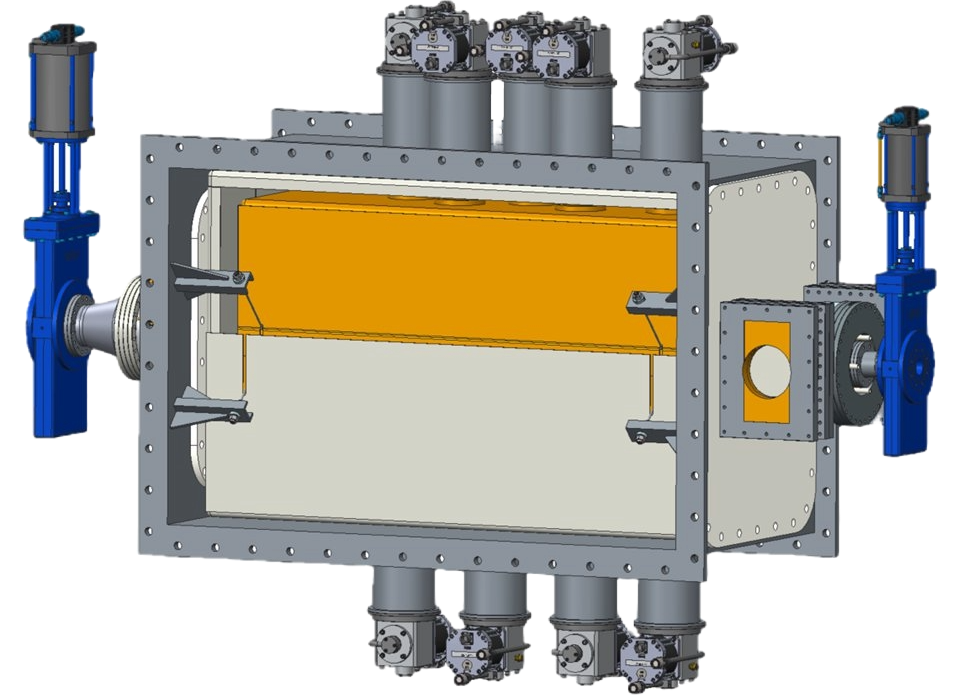}
\caption{Cutaway view of the cryomodule with the thermal shields and outer, warm magnetic shield (partially) closed around the cold mass, following connection of the cryocooler thermal links shown in Figure~\ref{fig:Assembly2}.}
\label{fig:Assembly3}
\end{figure}

Following installation of the thermal links, the thermal shields and the outer, warm magnetic shield are closed around the cold mass, as shown in Figure~\ref{fig:Assembly3}. The cavity assembly is mechanically supported within the tank by nitronic rods, which minimize the static heat load conducted to the cold mass; this static load is estimated to be less than 1\,W.\par 

\begin{figure}[H]
\centering
\includegraphics[width=0.6\linewidth]{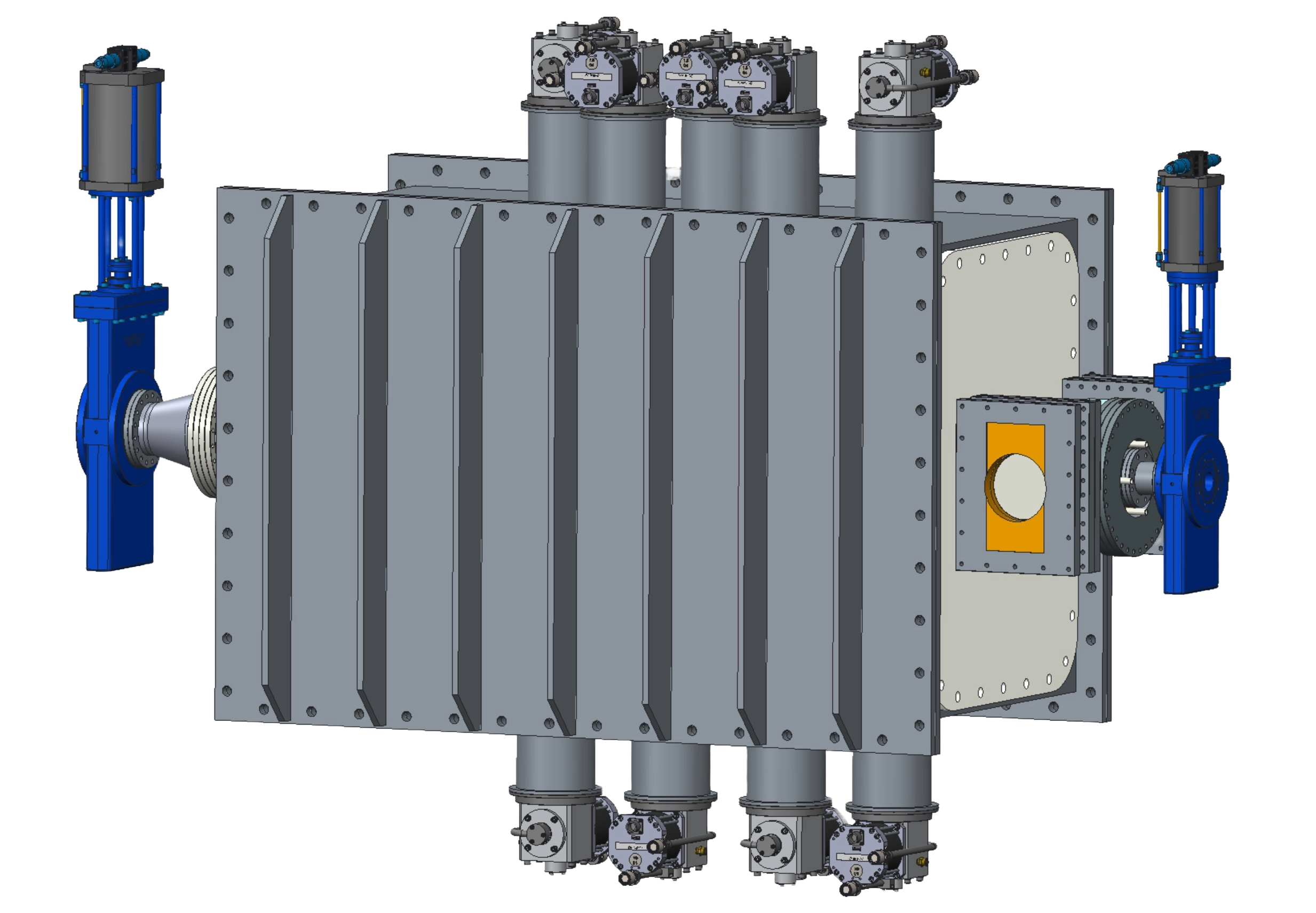}
\caption{Fully assembled cryomodule with the outer tank closed. The nine cryocoolers are mounted through the top and bottom ports, with the FPC waveguide and RF window assembly visible on the right and the downstream gate valve on the left. This orientation corresponds to a beam direction from right to left in the actual accelerator as shown in Figure~\ref{fig:3dModelCrossSection}.}
\label{fig:Assembly4}
\end{figure}

The rod-based support also allows the string to be mounted without imposing additional mechanical weight on the cryocoolers, an approach that has been demonstrated in the conduction-cooled test setups reported in~\cite{Ciovati2023,3cell2026}. Once all shields are closed and the support rods are tightened, the outer tank is closed to complete the cryomodule assembly, shown in its final configuration in Figure~\ref{fig:Assembly4}.\par 

It should be noted that the present cryomodule design is conceptual in nature and does not yet include all interfaces required for a fully functional assembly. In particular, a dedicated pumping port on the vacuum vessel for the insulation vacuum and feedthroughs or interface flanges for internal metrology, comprising temperature sensors and RF probes, will need to be incorporated in a subsequent detailed engineering design.\par

\section{HOM Analysis}\label{sec:HOMAnalysis}
An industrial, conduction-cooled SRF accelerator benefits from minimizing cold interfaces and beamline hardware. The five-cell RF design, see Section~\ref{sec:SRFCavityRF}, consequently has no dedicated HOM coupler on its Nb$_3$Sn-coated body. The FPC design, see Section~\ref{sec:FPC}, and the beamline provide electromagnetic escape paths, raising the design question of whether additional HOM damping is required at the 100\,mA operating current. This question was addressed by matched longitudinal wakefield simulations at the design bunch length, loaded monopole and dipole eigenmode calculations, beam-harmonic screening, and a bunch-train kick study. A simplified 3\,in beamline absorber (BLA), located downstream of the cryomodule outside the cold cavity region as indicated in Figure~\ref{fig:LayoutOverview}, was used to assess supplementary damping.\par

\subsection{Model and Analysis Procedure}\label{sec:HOMMethods}
The CST electromagnetic model includes the five-cell cavity, the FPC with its two symmetric waveguide feeds, and extended beampipes~\cite{CST}. Eigenmode calculations used open boundary conditions without waveguide ports, with the calculated loaded quality factors accounting for the external loading represented by the modeled FPC and beamline. The wakefield simulations included waveguide ports at the FPC feeds and beampipe exits to record outgoing modal signals. At the beampipe exits, the waveguide ports were defined on the same planes as the open-boundary settings. The no-BLA and BLA configurations use the same cavity and coupler geometry. The nominal beampipe inner diameter of 150\,mm has circular-waveguide cutoff frequencies of 1.17\,GHz (TE$_{11}$) and 1.53\,GHz (TM$_{01}$). The reduced-radius transition with $a \simeq 48$\,mm increases these cutoffs to approximately 1.84\,GHz and 2.40\,GHz, respectively. This transition is retained in the modeled geometry because it determines which fields can propagate toward an external absorber.\par 
The longitudinal wake calculations use the design Gaussian bunch length $\sigma_z~=~7.7$\,mm established in the beam dynamics study, see Figure~\ref{fig:BunchLength} in Section~\ref{sec:BeamDynamics}, a bunch charge of $q_b~=~109.3$\,pC, and a repetition frequency of $f_b~=~915$\,MHz, corresponding to $I_b~\simeq~100$\,mA. Both geometries were simulated over a wake length of 500\,m with a nominal mesh-frequency target of 5\,GHz.  The longitudinal loss factor was calculated using the standard wake-potential definition~\cite{Palumbo1995}, integrating the exported finite-bunch wake against the normalized charge distribution $\lambda_{\sigma_z}(s)$,
\begin{equation}
 k_{\parallel} = -\int W_{\parallel,\sigma_z}(s)\,\lambda_{\sigma_z}(s)\,ds.
 \label{eq:HOMWakeLoss}
\end{equation}
The FFTs of these wake potentials are displayed as $Z_{\parallel,\sigma_z}^{\mathrm{wake\,FFT}}$; their amplitude and resonance resolution are governed by the retained bunch form factor and the finite simulated wake length~\cite{Palumbo1995}. Separate eigenmode calculations provide the resonant frequencies, the longitudinal and transverse $(R/Q)$, and the loaded quality factors for 18 monopoles and 42 dipoles without the BLA, and for 19 monopoles and 40 dipoles with it. The available eigenmode lists extend to approximately 1.96\,GHz.\par 

\subsection{Longitudinal Excitation}\label{sec:HOMLongitudinal}
\begin{figure}[H]
\centering
\includegraphics[width=0.9\linewidth]{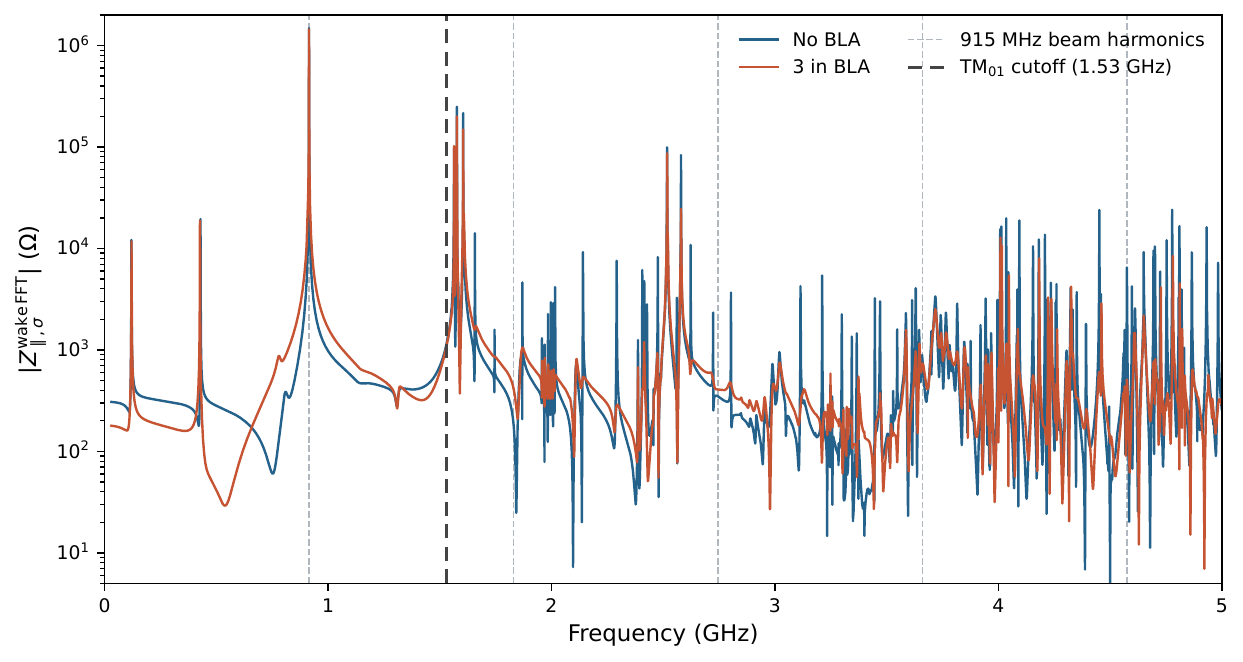}
\caption{Finite-bunch longitudinal wake FFTs for $\sigma_z~=~7.7$\,mm, with the existing FPC and open beamline (no BLA) and with a 3\,in BLA. Vertical reference lines show the 915\,MHz beam harmonics and the nominal 1.53\,GHz TM$_{01}$ cutoff of the 150\,mm beampipe. The displayed frequency range corresponds to the nominal 5\,GHz mesh-design target; the spectra retain the bunch form factor.}
\label{fig:HOMLongitudinalSpectrum7p7}
\end{figure}

The matched wakefield spectra in Figure~\ref{fig:HOMLongitudinalSpectrum7p7} show the accelerating mode and several higher-frequency resonances, including features that change with the absorber. The integrated loss factors are 2.386\,V/pC without the BLA and 2.239\,V/pC with it. Reweighting the accelerating $\pi$ mode with the 7.7\,mm Gaussian bunch factor yields $k_{\pi}~\simeq~0.889$\,V/pC in both configurations. The remaining longitudinal excitation is therefore 1.497\,V/pC and 1.350\,V/pC, respectively, compare Table~\ref{tab:HOMLossFactors}. The resolved monopole modes below the nominal TM$_{01}$ beampipe cutoff, excluding the $\pi$ mode, contribute 0.00836\,V/pC and 0.00835\,V/pC. Their small single-bunch coupling focuses attention on the higher-frequency spectrum and its available damping paths.\par 

\begin{table}[H]
\caption{Longitudinal wake excitation at the 7.7\,mm design bunch length. The equivalent isolated-bunch excitation power $P_{\mathrm{eq}} = k_{\parallel} q_b^2 f_b$ is computed for $q_b~=~109.3$\,pC and $f_b~=~915$\,MHz. The $\pi$-mode contribution is obtained from the eigenmode $(R/Q)$, and the residual is its difference from the integrated wake. The below-cutoff row is included within the residual.}
\label{tab:HOMLossFactors}
\begin{tabularx}{\textwidth}{@{}>{\raggedright\arraybackslash}p{0.38\textwidth}cccc@{}}
\toprule
\textbf{Contribution} & \multicolumn{2}{c}{\textbf{No BLA}} 
                      & \multicolumn{2}{c}{\textbf{3\,in BLA}}\\
\cmidrule(lr){2-3}\cmidrule(lr){4-5}
 & $k_{\parallel}$ [V/pC] & $P_{\mathrm{eq}}$ [W] & $k_{\parallel}$ [V/pC] & $P_{\mathrm{eq}}$ [W]\\
\midrule
Total longitudinal wake & 2.386 & 26.09 & 2.239 & 24.47\\
Accelerating $\pi$ mode & 0.889 & 9.72 & 0.889 & 9.72\\
Residual after $\pi$-mode subtraction & 1.497 & 16.37 & 1.350 & 14.75\\
Resolved monopole HOMs below TM$_{01}$ cutoff & 0.00836 & 0.091 & 0.00835 & 0.091\\
\bottomrule
\end{tabularx}
\end{table}

The accelerating $\pi$-mode contribution in Table~\ref{tab:HOMLossFactors} ($P_{\mathrm{eq},\pi} \simeq 9.72$\,W) represents the equivalent single-bunch excitation rate of the fundamental resonance. During CW operation, the cavity field is maintained at the prescribed accelerating voltage by the RF system, with the low-level RF controls compensating for beam loading through adjustments to the generator drive. The corresponding fundamental-mode wall dissipation is already included in the thermal analysis through $P_{\mathrm{wall}} = V_{\mathrm{acc}}^2 / [(R/Q)_{\pi} Q_0]$, see Section~\ref{sec:SRFCavityThermal}. Consequently, the $\pi$-mode excitation rate does not constitute an additional contribution to the cryogenic heat load. The HOM contributions are evaluated separately according to their excitation, damping, and power-deposition paths.\par 

\subsection{Loaded Modes and Beam-Harmonic Screening}\label{sec:HOMHarmonicScreen}

For each resolved monopole $n$, the impedance at $h f_b$ was evaluated using the standard loaded-resonator model ~\cite{Palumbo1995} and the linac $(R/Q)$ convention~\cite{Wilson1991}:
\begin{equation}
 \operatorname{Re} Z_{\parallel,n}(f) =
 \frac{(R/Q)_{\parallel,n}\,Q_{L,n}/2}
 {1 + Q_{L,n}^{2}\big(f/f_n - f_n/f\big)^2}.
 \label{eq:HOMLongResonator}
\end{equation}

For a Gaussian bunch, the nominal power coupled to the resolved monopole HOM spectrum follows from the standard beam-harmonic formulation~\cite{Palumbo1995}:
\begin{equation}
 P_{\mathrm{HOM}}^{\mathrm{harm}} = 2 I_b^2
 \sum_{n\in\mathrm{HOM}}\sum_{h\geq1}
 \left|\widetilde{\lambda}_{\sigma_z}(h f_b)\right|^2
 \operatorname{Re} Z_{\parallel,n}(h f_b),
 \label{eq:HOMHarmonicPower}
\end{equation}

The factor of two accounts for the positive- and
negative-frequency components of the real beam current, where the accelerating $\pi$ mode is excluded. Summing the available eigenmodes gives $P_{\mathrm{HOM}}^{\mathrm{harm}}~\simeq~0.018$\,W without the BLA and 0.071\,W with it, at the nominal calculated mode frequencies. These results show weak harmonic driving of the \textit{resolved} monopole spectrum. The BLA lowers $Q_L$ for several modes; for example, the mode near 1.605\,GHz changes from about $2.6\times10^5$ to $1.4\times10^4$. The associated broader line can couple more strongly to a nearby harmonic despite a smaller on-resonance impedance. The nominal harmonic response is therefore assessed from both resonance strength and detuning.\par 

Using the corresponding dipole-resonator impedance model~\cite{Palumbo1995,Ciovati2018}, the peak transverse impedance in each plane, $j=x,y$, is
\begin{equation}
 Z_{\perp j,n}^{\mathrm{pk}} =
 \frac{1}{2}\left(\frac{R}{Q}\right)_{\perp j,n}
 Q_{L,n}\frac{2\pi f_n}{c},
 \qquad
 Z_{\perp j,n}(f) =
 \frac{Z_{\perp j,n}^{\mathrm{pk}}\,(f_n/f)}
 {1 + i Q_{L,n}\big(f/f_n - f_n/f\big)}.
 \label{eq:HOMTransverseResonator}
\end{equation}

Here $(R/Q)_{\perp j,n}$ uses the linac normalization in $\Omega/\mathrm{m}^{2}$; the factor of $1/2$ converts to the circuit convention used in transverse-impedance screening~\cite{Wilson1991,Ciovati2018}.

For preliminary single-pass beam break-up (BBU) screening, the dipole peak impedances were compared against a conservative project-specific reference, following the beam-energy, current, and cavity-length scaling of regenerative BBU estimates~\cite{Ciovati2018}:
\begin{equation}
Z_{\perp,\mathrm{ref}} =
\frac{\pi V_b}{8 I_b L_{\mathrm{cav}}}
= 2.88\,\mathrm{M}\Omega/\mathrm{m},
\label{eq:HOMBBUThreshold}
\end{equation}
where $V_b=600$\,kV, $I_b=100$\,mA, and
$L_{\mathrm{cav}}=0.819$\,m. This value is used as an engineering criterion rather than a predicted instability threshold.

\begin{figure}[H]
\centering
\includegraphics[width=0.8\linewidth]{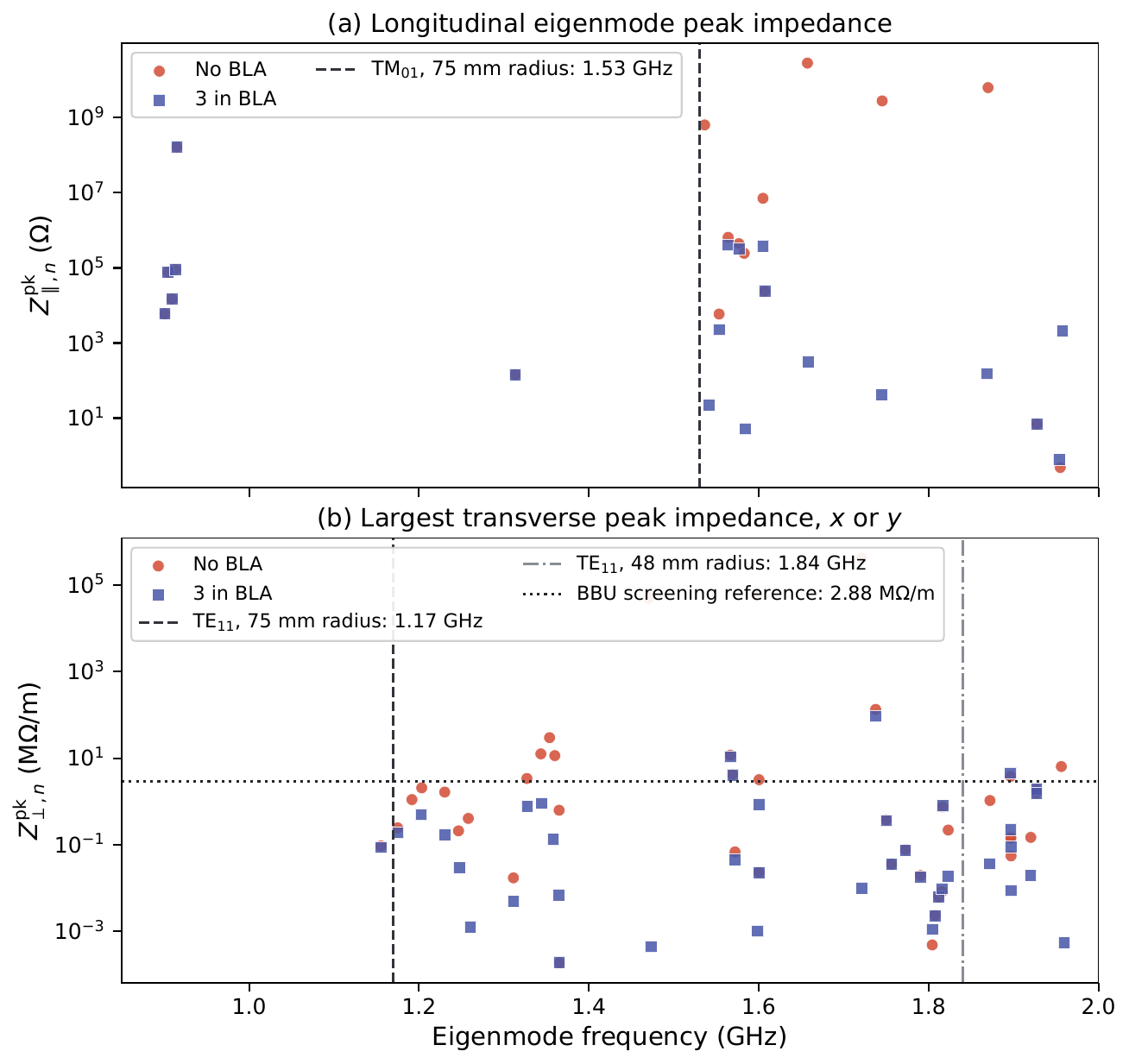}
\caption{Peak impedances of the resolved eigenmodes for the two beamline configurations. (a)~Longitudinal monopole peak impedances and the nominal TM$_{01}$ cutoff of the 75\,mm-radius beampipe. (b)~Larger of the $x$- and $y$-polarized dipole peak impedances, the TE$_{11}$ cutoffs of the 75\,mm and 48\,mm radii, and the adopted 2.88\,M$\Omega$/m single-pass BBU screening reference. These frequencies describe the respective circular-waveguide sections; transmission through the complete beamline and modal damping are represented by the simulated geometry and the loaded $Q_L$. The TM$_{01}$ cutoff of the 48\,mm radius (about 2.40\,GHz) is beyond the displayed resolved spectrum.}
\label{fig:HOMModalPeaks7p7}
\end{figure}

The peak impedances and geometric cutoff frequencies are compared in Figure~\ref{fig:HOMModalPeaks7p7}. Of the 42 resolved no-BLA dipoles, 13 exceed the reference threshold at their resonant frequencies; four of the 40 BLA dipoles do so. Every exceedance lies above the 1.17\,GHz TE$_{11}$ cutoff of the wider beampipe, although 11 no-BLA and three BLA modes remain below the approximately 1.84\,GHz cutoff of the reduced-radius transition. Their external damping therefore depends on the complete FPC and transition geometry. The no-BLA mode near 1.721\,GHz provides an extreme example: its calculated $Q_L~\simeq~1.0\times10^{10}$ produces a large resonant peak, whereas adding the BLA reduces $Q_L$ to about $2.35\times10^2$. This demonstrates effective damping of selected modes by the absorber.\par 

\begin{figure}[H]
\centering
\includegraphics[width=0.8\linewidth]{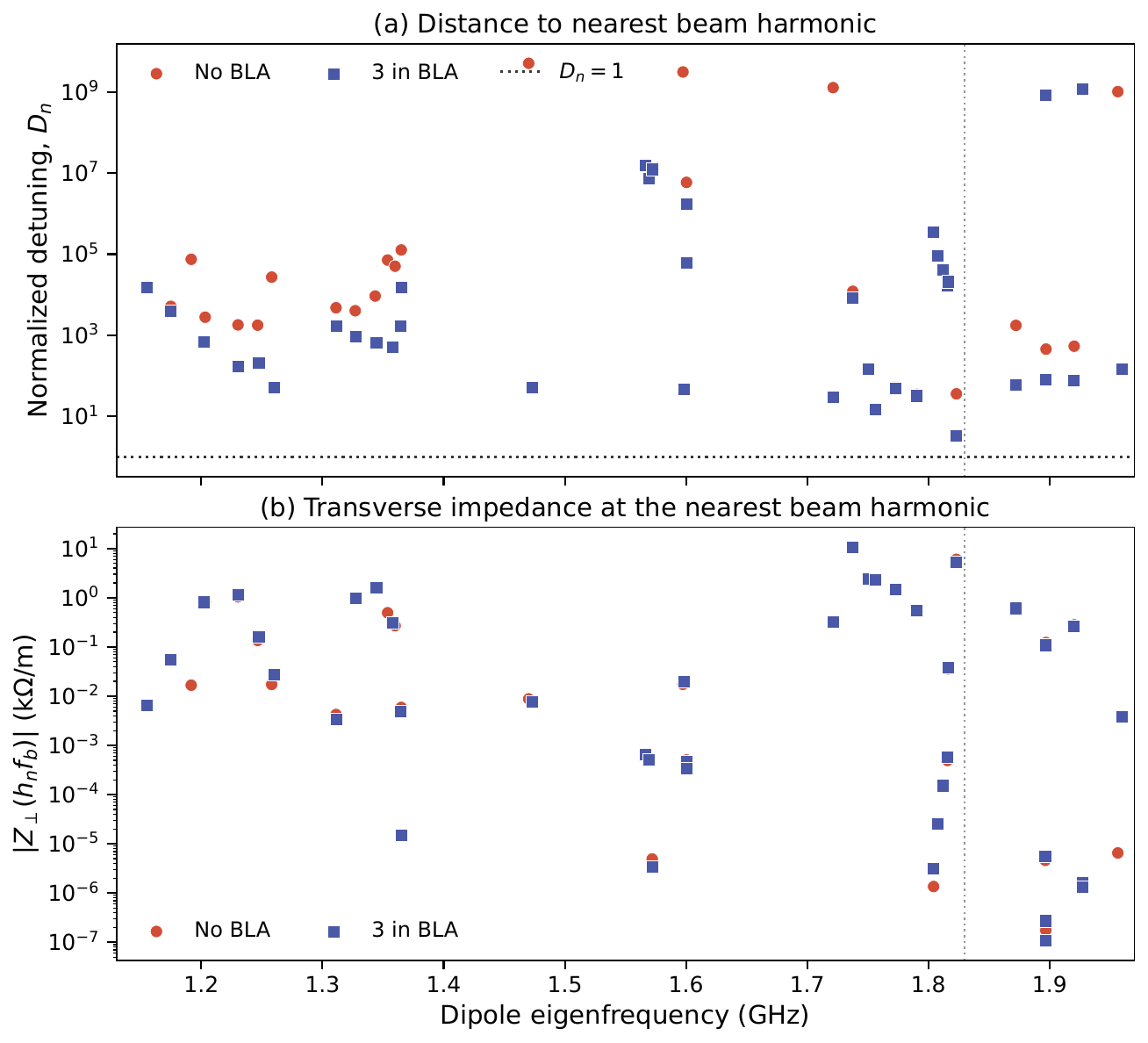}
\caption{Resolved dipole screening at the 915\,MHz bunch repetition frequency. (a)~Normalized distance $D_n$ from the nearest beam harmonic, with $D_n~=~1$ marking one loaded half-power width. (b)~Transverse impedance magnitudes sampled at that harmonic, evaluated with Equation~\eqref{eq:HOMTransverseResonator}, with $|Z_\perp(h_n f_b)| = \max_j |Z_{\perp j,n}(h_n f_b)|$ for $j = x,y$. The vertical line indicates $2 f_b~=~1.830$\,GHz. Both eigenmode lists end near 1.96\,GHz.}
\label{fig:HOMTransverseHarmonic7p7}
\end{figure}

The nearest harmonic $h_n f_b$ of each dipole is characterized using the normalized detuning
\begin{equation}
 D_n = \frac{|f_n - h_n f_b|}{f_n/(2 Q_{L,n})}.
 \label{eq:HOMNormalizedDetuning}
\end{equation}
The denominator is the loaded half-power width in the narrow-band approximation, so that $D_n~=~1$ represents the half-power point. Figure~\ref{fig:HOMTransverseHarmonic7p7} shows $D_n$ together with the larger of the two transverse impedance components evaluated at each mode's nearest harmonic. The smallest calculated $D_n$ is 15.3 without the BLA and 3.39 with it. The largest nominal harmonic-sampled transverse impedance magnitude is approximately 0.0107\,M$\Omega$/m in either configuration. The dipole near 1.823\,GHz illustrates the different effects of damping: the BLA reduces its $Q_L$ from about 4796 to 422, increasing the linewidth and changing its harmonic detuning from $D_n~\simeq~36$ to 3.4.\par 

The harmonic-sampled impedances in Figure~\ref{fig:HOMTransverseHarmonic7p7} show substantially weaker excitation at the nominal mode frequencies than the resonant peak values. The reference threshold flags large resonant impedances, whereas the harmonic calculation identifies how the periodic operating beam samples those resonances. The finite linewidth and the sensitivity to eigenfrequency shifts must therefore be retained in the assessment of the high-$Q_L$ modes.\par
\begin{figure}[H]
\centering
\includegraphics[width=0.9\linewidth]{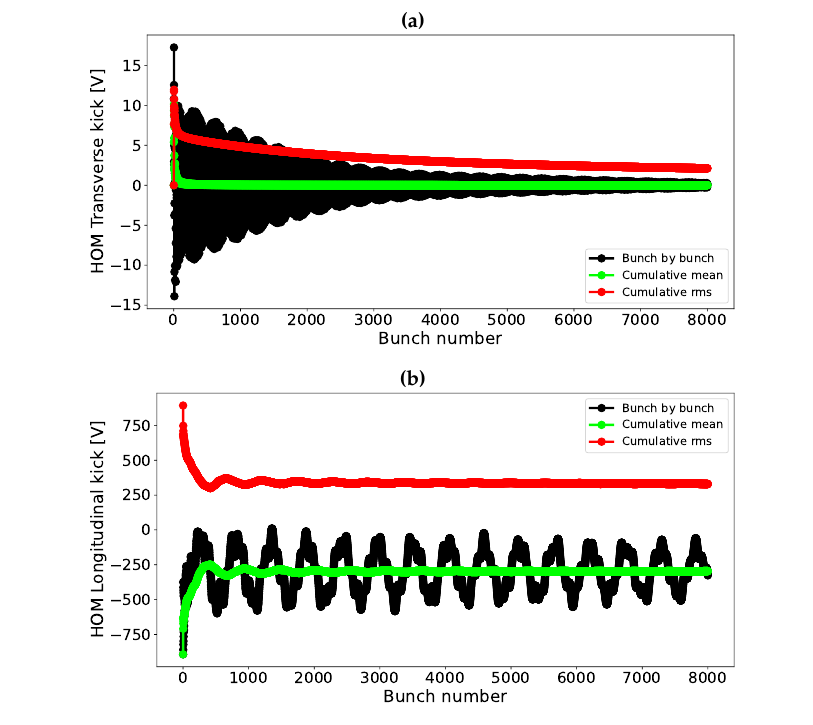}
\caption{Calculated bunch-by-bunch transverse (top) and longitudinal (bottom) HOM kick histories for the 915\,MHz filled-bucket train of 8000 bunches, showing the per-bunch kick (black), cumulative mean (green), and cumulative rms (red).}
\label{fig:HOMLegacyBunchTrain}
\end{figure}

 
The bunch-by-bunch kick calculation uses the same eigenmode spectrum and transverse coupling parameters as the present analysis, with bunch charge, spacing, and transverse offsets of up to 1\,mm. The calculation employs a modal point-bunch response in which the bunch rms length does not enter explicitly. Over the 8000-bunch train (8.74\,$\mu$s), the transverse response was oscillatory and showed no growing cumulative kick; the corresponding longitudinal kick remained bounded within the investigated interval, compare Figure~\ref{fig:HOMLegacyBunchTrain}. This provides a complementary time-domain screen based on the same electromagnetic model.\par 

\subsection{Beam-Induced Power Distribution}\label{sec:HOMPowerPartition}
A separate 500\,m wakefield run with the 3\,in BLA was used to examine the transport of beam-induced RF power and the dissipation on metal surfaces. The run used the 7.7\,mm bunch with ten mesh lines per bunch length, whereas the BLA/no-BLA loss-factor comparison in Table~\ref{tab:HOMLossFactors} retains the matched eight-line simulations. The CST metal-loss monitor was normalized to the bunch repetition period ($1/f_b = 1.0929$\,ns), and the outgoing waveguide port signals were integrated using the power-wave normalization of the solver. Open boundary settings at the beampipe exits and waveguide ports allow the outgoing modal signals to be extracted. Ports~1 and 2 correspond to the symmetric FPC feeds, Port~3 to the large beampipe downstream of the BLA, and Port~4 to the small beampipe downstream of the FPC.\par
\begin{figure}[H]
\centering
\includegraphics[width=0.8\linewidth]{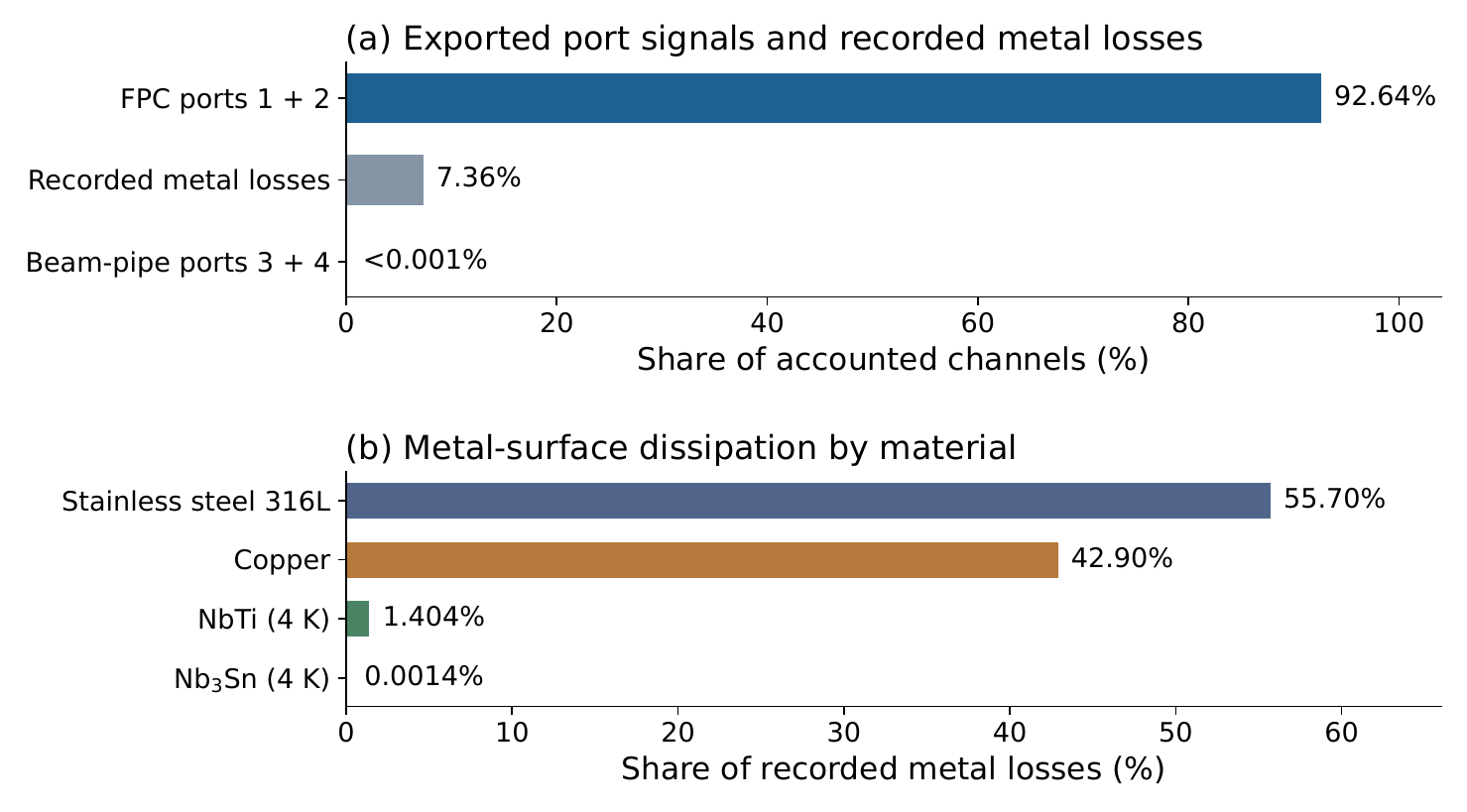}
\caption{Power-distribution diagnostic for the BLA configuration at the 7.7\,mm bunch length. (a)~Fractions of the sum of exported outgoing port-mode power and recorded metal-surface dissipation. (b)~Fractions of recorded metal-surface dissipation by material. The denominators differ between the panels.}
\label{fig:HOMPowerPartition}
\end{figure}

 
Of the total of exported port-mode power and recorded metal-surface losses, 92.64\,\% is carried by the two FPC feeds and 7.36\,\% is dissipated on metal surfaces, see Figure~\ref{fig:HOMPowerPartition}. Stainless steel and copper account for 55.70\,\% and 42.90\,\% of the recorded metal losses, respectively, or 98.59\,\% combined, while the NbTi and Nb$_3$Sn shares are 1.404\,\% and 0.00144\,\%. The calculated Nb$_3$Sn surface loss is therefore small within the recorded metal-loss budget.\par 
The port export contains ten modes per FPC feed and one mode per beampipe exit. The reported shares therefore characterize the recorded channels of the BLA configuration only: the absorption in the BLA volume and the residual field energy are not included, and the beam-excited port signals have not been separated into fundamental and HOM contributions. The results identify the FPC feeds as the dominant recorded RF extraction path and show limited metal-surface dissipation on Nb$_3$Sn. A cryogenic heat-load estimate additionally requires the omitted power channels and the thermal pathways to the cold stages.\par 

\subsection{Design Implications and Limits of the Screening}\label{sec:HOMImplications}
The nominal beam-harmonic analysis gives small transverse impedances at the beam harmonics, and the modal bunch-train calculation shows no growing cumulative kicks over 8000 bunches. Several high-$Q_L$ dipoles nevertheless exceed the adopted peak-impedance BBU screening reference. Their frequencies lie above the TE$_{11}$ cutoff of the 150\,mm beampipe, allowing propagation along that section; the subsequent aperture reduction, located in the warm stainless-steel beamline, can restrict the transmission of some modes. The loaded quality factors account for the external loading represented in the electromagnetic model. The power diagnostic in Section~\ref{sec:HOMPowerPartition} supports the modeled FPC extraction path in the BLA configuration; it does not establish the power distribution of the no-BLA baseline.\par 
The remaining design checks concern the frequency coverage of the 7.7\,mm wake and the eigenmode list (nominally 5\,GHz and approximately 1.96\,GHz, respectively), the sensitivity of high-$Q_L$ resonances to fabrication and tuning shifts relative to the 915\,MHz beam harmonics, and the complete cryogenic power balance. The BLA/no-BLA broadband loss-factor difference is sensitive to the frequency-window treatment and is therefore not used as a quantitative damping margin. The point-bunch kick calculation samples a finite train, while the power-distribution diagnostic requires additional modal and material accounting and an assessment of the thermal intercepts to establish the cold-stage loading.\par 
The nominal harmonic and finite-train results support retaining the compact no-BLA baseline at this design stage, with provision for external damping if frequency-tolerance, broadband-convergence, or thermal assessments identify a limiting mode.\par

\section{Beamline}\label{sec:Beamline}
\subsection{Diagnostics and Beam Control}\label{sec:Diagnostics}
The accelerator beamline is kept straight from the electron source through the cryomodule to the scanning magnet segment of the beam delivery system, the latter being described in Section~\ref{sec:BDS}. The principal beam control challenge lies in the low-energy region upstream of the cryomodule, where space charge forces cause rapid growth of the transverse beam size. As shown in Figure~\ref{fig:TransverseSize} and described in Section~\ref{sec:BeamDynamics}, this is addressed by two solenoids: the first, centered approximately 18.5\,cm from the cathode surface, focuses the beam exiting the gun into the booster, and the second, placed right after the booster, centered approximately 90.0\,cm from the cathode, refocuses the beam at the cryomodule entrance.\par
\begin{figure}[H]
\centering
\includegraphics[width=\linewidth]{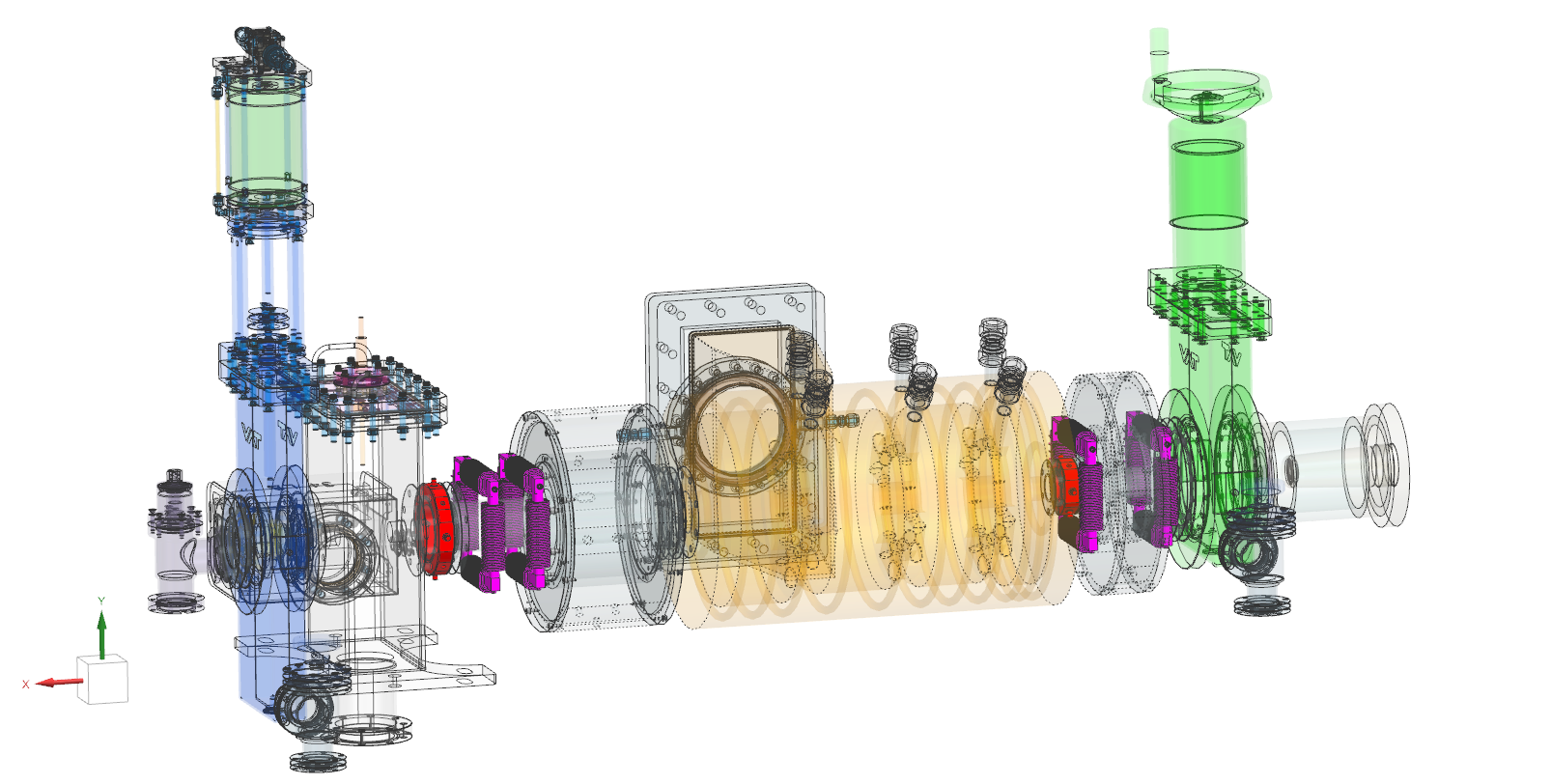}
\caption{Exploded CAD view of the injector beamline section upstream of the cryomodule, showing the diagnostic and beam control components. BPMs (red) are integrated into standard beamline flanges upstream and downstream of the booster. Steerer pairs (magenta) are positioned at two locations to provide transverse beam correction in both planes.}
\label{fig:SteererBPMs}
\end{figure}

 
The other main challenge is transverse alignment of the beam between the injector, booster, and cryomodule. Steerer pairs and beam position monitors (BPMs) are therefore installed upstream and downstream of the booster, as illustrated in Figure~\ref{fig:SteererBPMs}. Individual steerers allow only angular deflection of the beam. Operating them in pairs enables a parallel transverse shift, providing full control of the beam trajectory at each diagnostic station. The technical realization envisions frame-mounted coil assemblies capable of controlling the beam in both transverse planes simultaneously, inspired by the Low Remnant Small Steering Magnet design by RadiaBeam~\cite{RBSteerer}.\par

Beam position is verified by BPMs at three locations along the beamline: two positioned upstream of the cryomodule, immediately downstream of the second steerer pair, and one downstream of the cryomodule to confirm the beam position prior to the scanning magnets of the beam delivery system, as shown in Figure~\ref{fig:LayoutOverview}. The envisioned technical realization uses a button-type design integrated directly into standard beamline flanges, a compact approach that minimizes the longitudinal footprint along the beamline. Button BPM designs of this type have been developed and successfully deployed at several light source facilities, including NSLS-II~\cite{NSLSIIBPMs}, PLS-II~\cite{PLSIIBPMs}, and SOLEIL~II~\cite{SOLEILIIBPMs}.\par

\subsection{Vacuum System}\label{sec:Vacuum}
The beamline vacuum system is subdivided into five independently pumpable segments, corresponding to the functional regions of the accelerator: the injector, the booster, the cryomodule, a short connecting segment between the cryomodule and the beam delivery system, and the beam delivery system itself.
This segmentation is motivated by both the assembly sequence and the differing vacuum requirements of each region.\par
\begin{figure}[H]
\centering
\includegraphics[width=\linewidth]{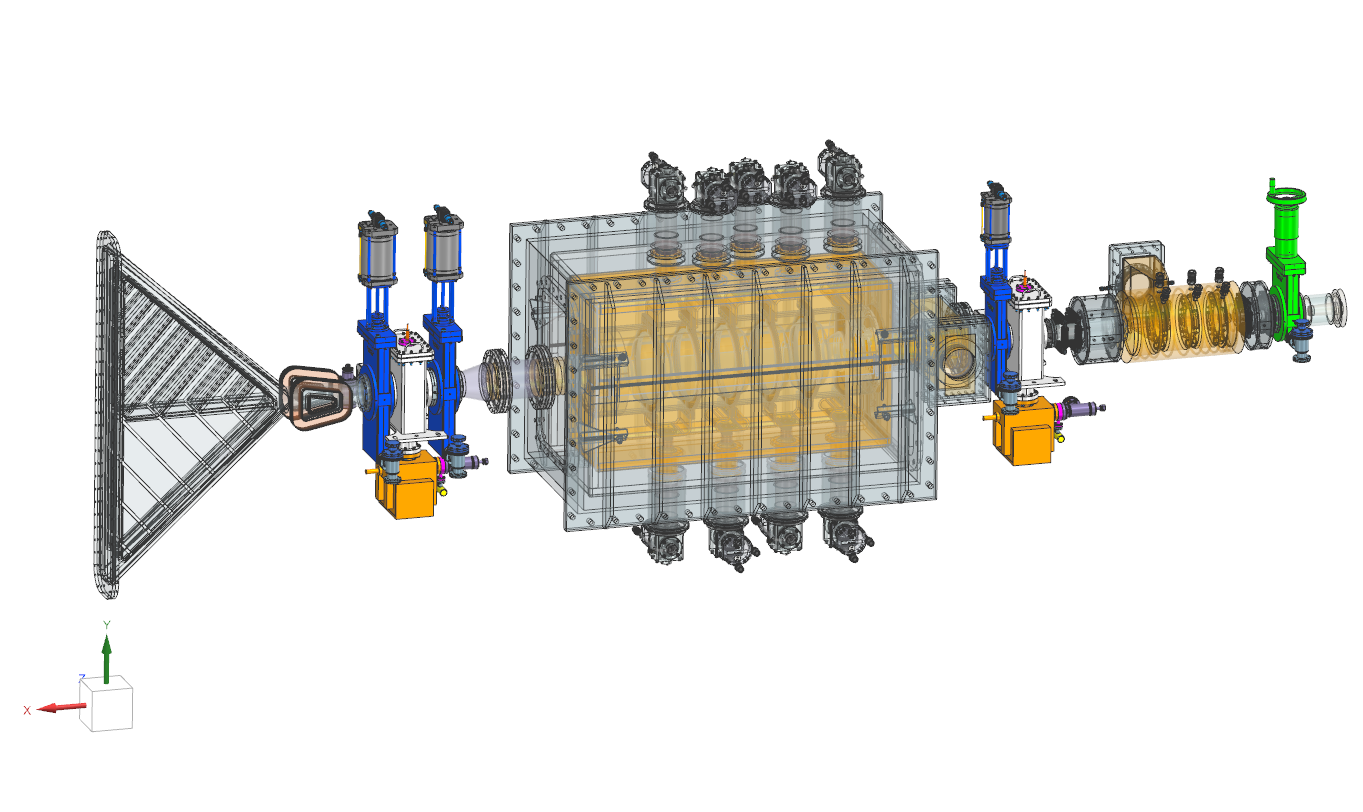}
\caption{CAD model of the the beamline, highlighting the vacuum system components. Gate valves (blue and green) are each equipped with a right-angle pump port valve for independent evacuation of the adjacent vacuum segment. Differential pumping stations (white and orange) are installed upstream and downstream of the cryomodule to isolate its vacuum from the warm beamline sections and offer an additional valved port for supplementary pumping capacity.}
\label{fig:VacComponents}
\end{figure}

 
Isolation between segments is provided by all-metal gate valves from VAT~\cite{VATValve}, sized to match the beampipe diameter of each section. These valves offer several configuration options relevant to the present design. The detachable actuator option is used for the valve integrated into the cold string, allowing removal of the actuator during insertion of the string into the cryomodule tank, as described in Section~\ref{sec:CMAssembly}. All gate valves are equipped with an additional pump port fitted with a right-angle valve, as shown in Figure~\ref{fig:VacComponents}. This port allows the vacuum  system on one side of a closed gate valve to be evacuated independently, without requiring the valve to be opened and without disturbing the adjacent segment. The orientation of each valve installation determines which side of the valve the pump port serves in closed state. Once the valve is open, both sides of the valve can be pumped through the same port. During initial assembly, pump-down is performed through the open gate valves to exploit the higher conductance of the full beampipe bore.\par 

Each vacuum segment can be evacuated through its dedicated port on the adjacent gate valve, with the exception of the booster connection segment and the connecting segment between the cryomodule and the beam delivery system, which contain differential pumping (DP) systems incorporating an ion getter pump and an additional port for connection to a pump stand. The primary function of the upstream DP system is to establish a vacuum barrier between the injector and booster sections, both of which experience elevated outgassing during operation due to resistive heating, and the vacuum of the SRF cavity. The downstream DP system addresses the principal risk at the cryomodule exit: rupture of the beam exit window, which could result in a rapid pressure rise and potential contamination of the SRF cavity. In larger research accelerator installations, fast-closing valves are commonly employed to protect SRF cryomodules from such events. However, the response time of available fast valves requires an additional beamline length in the order of 10\,m and more between the exit window and the cryomodule to allow timely closure and blockage of contamination, which directly contradicts the intention to design a compact system. The downstream DP system therefore provides a passive level of protection to mitigate such contamination, complemented by the robust mechanical design of the beam exit interface described in Section~\ref{sec:BDS}.\par
A complete conductance analysis of the beamline and a detailed evaluation of the required pumping capacity for each segment are outside the scope of the present conceptual design study and will be required before proceeding to a final engineering design and manufacturing specification.\par

\section{Beam Delivery System}\label{sec:BDS}
Two beam delivery system concepts were developed for the 10\,MeV, 100\,mA accelerator described in this work: a water treatment reactor for direct electron beam irradiation of aqueous fluids, and an X-ray converter for applications requiring more penetrating radiation for sterilization. Both concepts are described in the following subsections. The beamline components were designed in a modular fashion such that they can be scaled or adapted to either use-case without changes to the upstream accelerator layout described in Section~\ref{sec:Layout}.\par 

\subsection{Water Treatment Reactor}
Electron beam treatment of contaminated water is one of the primary application drivers for the compact, conduction-cooled SRF accelerator concept presented in this work, as outlined in the Introduction. The system described in this subsection involves deflection of the electron beam onto a rectangular, thin titanium window and into a water-filled reactor, where the beam is fully ranged out and its energy is deposited as heat and radiolytic dose~\cite{Iran_Water_Reactor}. The focus here is on the beam delivery aspects of such water treatment systems, with particular attention to scalability from kW-class pilots to MW-class industrial units.\par 

\subsubsection{Design Objectives and Dose Requirements}
Two dose regimes motivate the design space. For conventional water treatment applications, doses on the order of 10\,kGy are often sufficient, as demonstrated by early large-scale electron beam water treatment 
facilities~\cite{Miami_EBRF}. For more recalcitrant contaminants such as PFAS and PFOS, recent work indicates that effective destruction requires total doses of the order of hundreds of kGy~\cite{Fermi_PFAS} or even MGy~\cite{PFAS2}, motivating the high average beam power capability of the present design. In both cases, the beam delivery system must provide a well-defined dosing region encompassing the full electron range, sufficient residence time to accumulate the target dose, adequate mixing to ensure dose uniformity across the reactor cross-section, and thermal and mechanical robustness of the beam window and pressure boundary.\par 
For the 10\,MeV beam energy established in Section~\ref{sec:BeamDynamics}, the continuous slowing down approximation (CSDA) range in water is approximately 5\,cm. The characteristic reactor depth in the beam direction is therefore set to this value. Water is a favorable target medium: the radiative yield at 10\,MeV is low, approximately 5\%, so the majority of the beam power is converted into collisional energy deposition that drives radiolysis rather than into Bremsstrahlung radiation. This combination of shallow range and high radiolytic efficiency strongly constrains the geometry and hydraulics of the water treatment beam delivery system.\par 

\subsubsection{Reactor Geometry and Hydraulics}
\begin{figure}[H]
\centering
\includegraphics[width=0.8\linewidth]{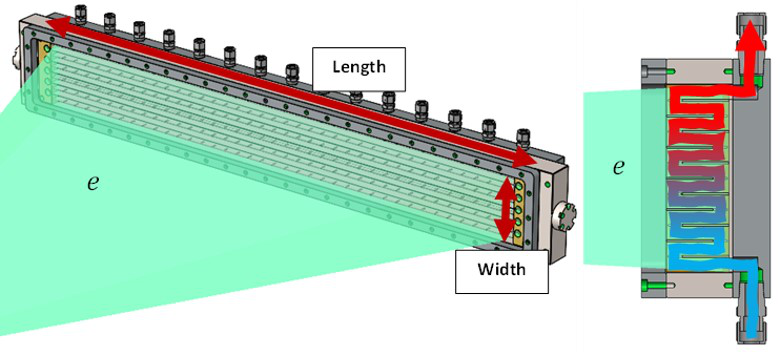}
\caption{CAD model of the water treatment reactor in perspective view (left) and cross-sectional end view (right), showing the representative geometry of 15\,cm width, 5\,cm depth in the beam direction, and 0.75--1.5\,m length along the flow direction. The electron beam ($e$) enters through the titanium window along the length of the reactor. Multiple turbulator plates spanning the cross-section along the flow direction enhance mixing and homogenize the electron beam dose throughout the reactor depth. The cross-sectional view illustrates the serpentine flow path established by the turbulator stages.}
\label{fig:reactor}
\end{figure}

A representative reactor cross-section is 15\,cm wide and 5\,cm deep in the beam direction, with a length along the flow direction of 0.75--1.5\,m. The 5\,cm depth matches the CSDA range of the 10\,MeV beam in water, ensuring that the beam is fully stopped within the water volume. The 15\,cm width is compatible with practical titanium foil window designs; vacuum windows spanning more than approximately 15\,cm become increasingly challenging to support against atmospheric pressure differential with acceptable mechanical safety margins. Water flows along the long dimension of the reactor, entering at one end and exiting at the other, cooling the titanium window directly as it passes through the irradiated volume, as illustrated in Figure~\ref{fig:reactor}.\par 

The average dose rate is determined by the beam power, the effective interaction volume, and the flow rate. For PFAS and PFOS applications, a representative design point is a total dose of 200\,kGy~\cite{Fermi_PFAS}, corresponding to a residence time of approximately 166\,s at an average dose rate of 1.2\,kGy/s. For more conventional contaminants, the same reactor envelope can be operated at lower residence times and reduced total dose, for example 10\,kGy, by adjusting the beam power and flow rate accordingly.\par 
Uniform dose delivery requires that the water be well mixed across the 15\,cm\,$\times$\,5\,cm cross-section as it traverses the irradiated region. Fully developed turbulent flow is desirable to achieve this objective, requiring Reynolds numbers greater than $10^4$. This is achieved in practice through turbulation devices --- small orifices or baffles spanning the flow channel --- that periodically disrupt the boundary layer and promote transverse mixing. Design studies using a dedicated reactor performance code showed that the absorbed dose increases approximately linearly with the number of turbulator stages at fixed flow velocity and beam power, and that six or more stages are sufficient to homogenize the dose across the cross-section over reactor lengths of 0.75--1.5\,m, even when the mean flow is only weakly turbulent. The spacing between turbulator plates relative to the channel depth, referred to here as the pitching ratio, serves as the primary design parameter for balancing pressure drop, mixing efficiency, and manufacturability. For a 20\,kW beam delivering a total dose of 200\,kGy, a 15\,cm\,$\times$\,5\,cm\,$\times$\,1\,m reactor with six turbulator stages satisfies both dose uniformity and thermal constraints across a broad range of feasible operating points.\par 

\subsubsection{Scaling from kW to MW}
A key feature of the reactor concept is that a single mechanical envelope can be reconfigured to span a wide range of beam powers and dose requirements. Three parameters are available for this purpose, and they act differently: the number of turbulator stages, the reactor length, and the water flow rate. The reactor width and depth are held fixed at 15\,cm and 5\,cm, since they are set by the electron range and the window design, respectively.\par 
The number of turbulator stages determines the total dose. At fixed flow velocity and dose rate, the absorbed dose scales approximately linearly with the number of stages, so for a given beam power additional stages increase the total dose without changing the local hydraulic conditions. The reactor length, in contrast, determines how much beam power and water flow a reactor can accommodate for a given turbulation pattern and dose rate. Both scale approximately linearly with length, so that, for example, a 150\,cm long reactor supports about 50\,\% more beam power and flow than a 100\,cm reactor at the same per-stage conditions. Lengthening the reactor is therefore only one way to raise the processed beam power. Within a fixed envelope, the same increase is obtained by adjusting the flow rate together with the stage count.\par 
A 1\,m long reactor of the given cross-section can therefore serve as a modular building block: without enlarging the reactor, adding or removing turbulator stages and adjusting the flow rate adapts the design from kW-class operation at 20\,kW and 200\,kGy total dose for pilot-scale PFAS destruction, up to MW-class operation at 1\,MW and 200\,kGy for industrial-scale remediation. From a productization standpoint, this modularity is advantageous: high-cost components such as the vacuum horn and titanium window can benefit from a centralized supply chain, while the internal flow hardware is adjusted to match the specific application requirements.\par

\subsubsection{Two-Phase Reactor Concept}
PFAS and related fluorinated surfactants exhibit a strong affinity for air--water interfaces and tend to accumulate at these boundaries rather than homogenizing in the bulk liquid. This behavior can be  exploited by introducing a controlled micro-bubble swarm into the reactor, concentrating PFAS at the bubble interfaces and thereby increasing the local contaminant density in the irradiated volume. A vertical reactor configuration, with the long dimension aligned with gravity, is particularly suited to this approach as it allows bubbles to rise naturally through the full reactor height under buoyancy.\par
\begin{figure}[H]
\centering
\includegraphics[width=0.7\linewidth]{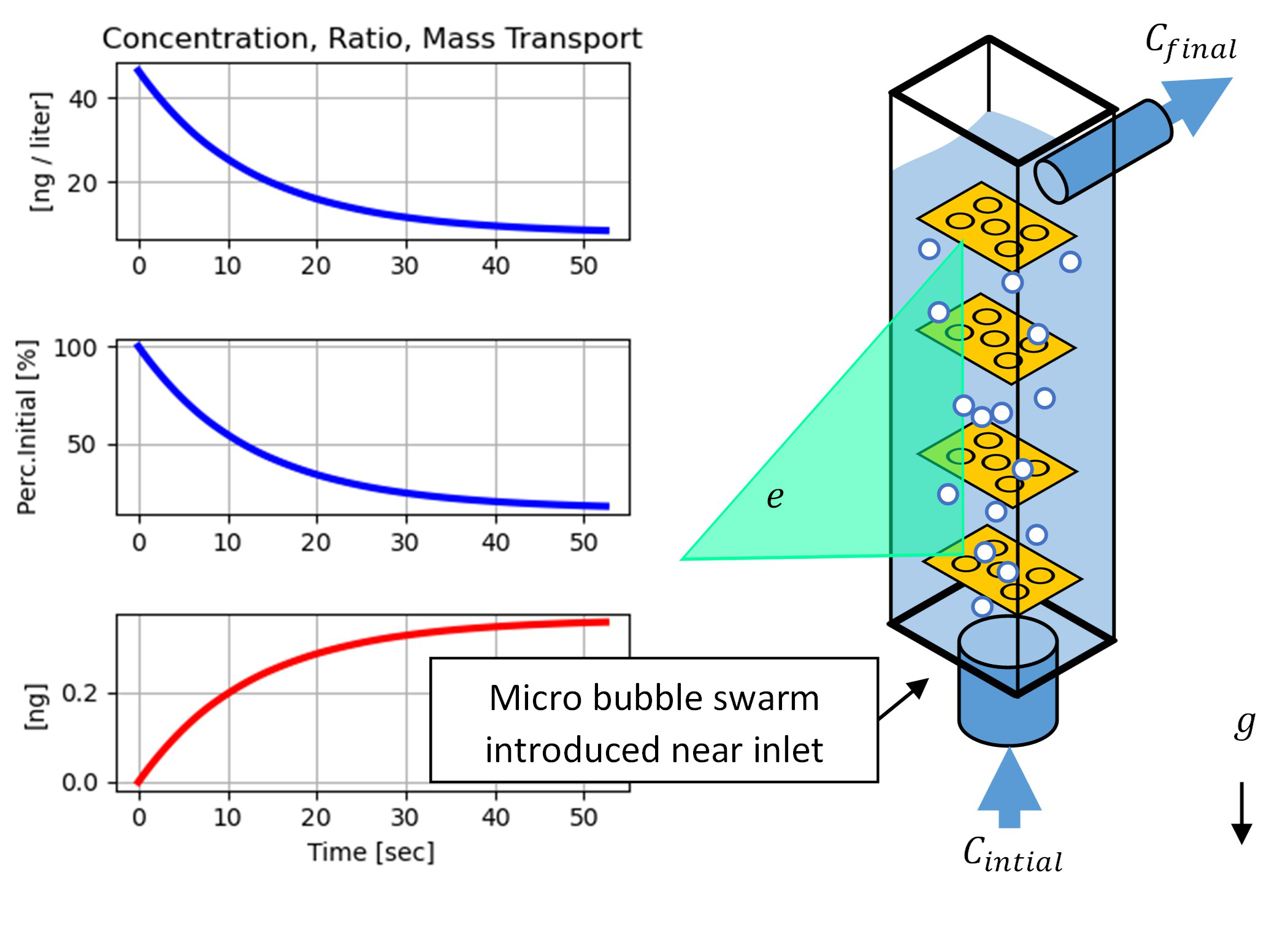}
\caption{Notional two-phase reactor concept for PFAS/PFOS water treatment. The vertical reactor volume of 125\,cm\,$\times$\,15\,cm\,$\times$\,5\,cm operates with micro-bubble injection at the inlet ($C_\mathrm{initial}$, bottom), with treated water exiting at the top ($C_\mathrm{final}$). The electron beam ($e$) irradiates the rising bubble column through the reactor wall. Horizontal turbulator plates (gold) promote mixing and distribute the beam dose across the cross-section. The three plots show, as a function of bubble rise time: the bulk PFAS concentration in the water (top, ng/L), the fraction of PFAS remaining in the bulk relative to the initial concentration (middle, \%), and the cumulative PFAS mass transferred to the bubble interfaces (bottom, ng). The model predicts significant interfacial concentration of PFAS over the approximately 50\,s bubble transit time.}
\label{fig:two-phase}
\end{figure}

 
A notional two-phase reactor volume of 125\,cm\,$\times$\,15\,cm\,$\times$\,5\,cm was analyzed with fine bubble injection via air sparging at the inlet, as illustrated in Figure~\ref{fig:two-phase}. An ordinary differential equation model of PFAS mass transport was used to estimate the accumulation of PFAS at bubble interfaces as the bubbles rise through the column~\cite{Alam2024BubbleSize}. The model predicts a characteristic bubble rise time of approximately 50\,s for the chosen geometry and bubble size, with significant transfer of PFAS mass from the bulk water to the bubble interfaces over the reactor height, as shown in the concentration, ratio, and mass transport curves in Figure~\ref{fig:two-phase}.\par 

At present, the model tracks PFAS transport to the bubble interfaces but does not yet incorporate the radiolytic destruction of PFAS at those interfaces. Nevertheless, the analysis suggests that a vertical, two-phase reactor configuration could both homogenize the PFAS concentration distribution and concentrate PFAS at locations of elevated electron beam dose, potentially improving overall destruction efficiency relative to a single-phase design. Further work is required to couple the mass transport model to electron beam induced destruction kinetics and to quantify the scaling of treated flow rate with beam power in the two-phase regime.\par 

\subsection{X-Ray Source}
Compact, conduction-cooled SRF accelerators are also well suited to drive high-power X-ray sources for industrial irradiation of medical devices, food, and other products. In this modality, the electron beam is converted to Bremsstrahlung radiation in a high-Z target, and the resulting photon field irradiates products translated through the beam on a conveyor. The following subsections describe the converter physics, the multilayer converter stack architecture, and the beam delivery system developed for a 300\,kW, 7.5\,MeV operating point.\par 

\subsubsection{X-Ray Conversion Physics and Design Constraints}
For commercial irradiation, X-ray generation is typically limited to electron energies below 7.5\,MeV for gold or tantalum targets, and below 5\,MeV for other materials, to avoid photoneutron production and activation of the target and surrounding structures~\cite{CFR179}. Direct electron beam irradiation, by contrast, may be used up to the full 10\,MeV beam energy established in Section~\ref{sec:BeamDynamics}. High-Z materials such as tantalum are preferred for Bremsstrahlung targets due to their high radiative yield and acceptable thermo-mechanical properties under high beam power loading. At 7.5\,MeV, the optimal tantalum thickness is approximately 1.2\,mm~\cite{XRAY_Mtls}, corresponding to about 40\% of the CSDA range~\cite{ESTAR}, which maximizes useful X-ray output while limiting self-absorption within the target. For a 7.5\,MeV beam incident on a tantalum slab of this thickness, approximately 30\% of the beam power is converted to heat within the tantalum, while approximately 16\% is converted to Bremsstrahlung photons that escape the target and reach the conveyor, neglecting downstream attenuation. The remaining beam energy exits the tantalum as a degraded electron beam with an average energy of approximately 4\,MeV and is subsequently absorbed in a downstream water cooling channel and structural beam stop~\cite{IBA_XRAY}.\par 

\subsubsection{Converter Stack Architecture}
The X-ray converter is a multilayer structure in the beam direction, consisting of a vacuum interface window, a high-Z Bremsstrahlung target, a coolant channel, and a structural beam stop. A scenario in which the tantalum target also serves as the vacuum interface window was evaluated, as this would reduce the number of elements in the stack and eliminate ozone production upstream of the target. However, a linear elastic stress analysis showed that vacuum pressure alone --- a differential of 1\,atm across a 1.2\,mm thick, 1\,m\,$\times$\,10\,cm tantalum window --- produces stresses of approximately 120\,MPa, a substantial fraction of the material yield strength. When beam-induced thermal stresses are included, the maximum allowable beam power to avoid plastic deformation and vacuum leakage is estimated at approximately 60\,kW. Increasing the tantalum thickness would improve mechanical strength but degrade X-ray conversion efficiency and increase electron heating in the target. This configuration is therefore not suitable for the MW-class operating regime targeted by the present design.\par

\subsubsection{Three-Layer Converter}
To decouple the vacuum boundary from the high-Z target, a three-layer configuration incorporating a forced air cooling gap was adopted. In this design, the vacuum interface consists of a 100\,$\mu$m thick Grade~5 titanium foil~\cite{Vac_window}, followed by a narrow forced air cooling gap, then the 1.2\,mm tantalum Bremsstrahlung target, the water cooling channel, and a titanium structural beam stop of approximately 4.7\,cm thickness. The titanium foil is mechanically superior to tantalum as a vacuum barrier and well established in accelerator vacuum window applications. The air gap serves two functions: it provides convective cooling of the titanium foil under beam loading, and it confines ozone produced in the converter region, preventing it from migrating into the accelerator vacuum or the product irradiation zone.\par 
For high-throughput industrial irradiation at the power levels delivered by the present accelerator, extending the X-ray converter length to approximately 3\,m is motivated by both thermal and dose-rate considerations. A longer converter allows the electron beam to be rastered over a proportionally larger area, reducing the time-averaged surface power density on both the titanium vacuum window and the tantalum target while maintaining or increasing the total beam power. This directly relaxes the thermal and mechanical constraints on both elements, enabling operation at several hundred kilowatts to the megawatt level without exceeding material limits. A 3\,m converter length is also well matched to pallet-scale product geometries, providing an irradiation field that can encompass full pallets or multiple product lanes and thereby improving utilization of the X-ray field.\par
\begin{figure}[H]
\centering
\includegraphics[width=0.8\linewidth]{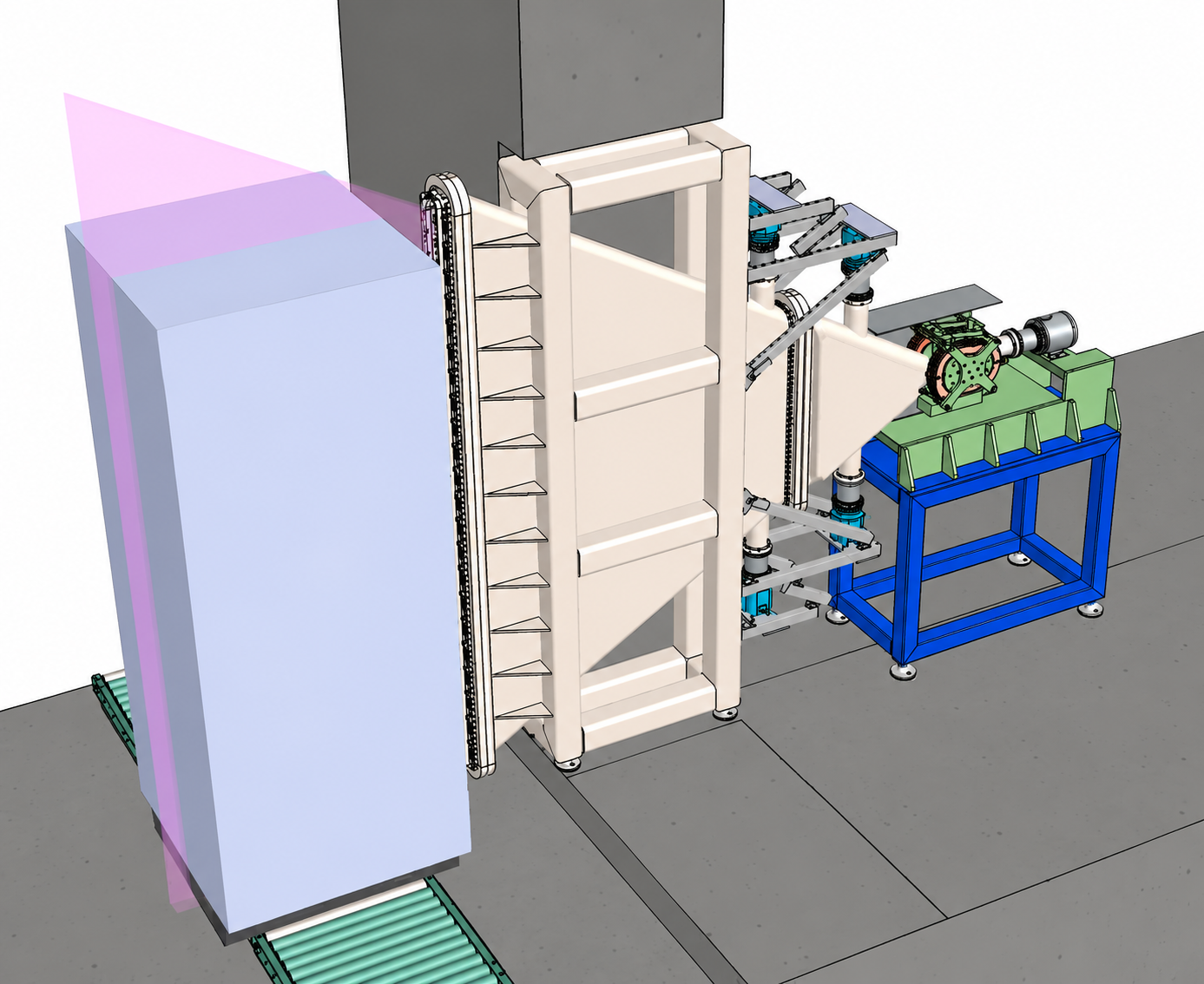}
\caption{CAD model of the 3\,m X-ray beam delivery system for a 300\,kW, 7.5\,MeV operating point. The beam direction is from right to left, starting with the deflection dipole magnet assembly (right), which deflects the electron beam by up to 30$^\circ$ through a penetration in the concrete shielding wall (center) and directs it onto the vertical three-layer converter stack. The modular vacuum horn, fast-acting gate valves, and vacuum pumps are mounted on a common support frame adjacent to the shielding wall. The resulting X-ray fan beam (pink) irradiates a product pallet positioned on a conveyor on the far side of the shielding wall (left).}
\label{fig:xrayBDS}
\end{figure}

 
The full beam delivery system developed for a 300\,kW, 7.5\,MeV operating point is illustrated in Figure~\ref{fig:xrayBDS}. The electron beam exits the accelerator and is deflected by up to 30$^\circ$ through a penetration in the concrete shielding wall by a dipole magnet assembly, directing it onto the vertical three-layer converter stack. The converter stack and associated vacuum components --- including a modular vacuum horn, fast-acting gate valves, and vacuum pumps --- are mounted on a common support frame adjacent to the shielding wall. The resulting X-ray fan beam irradiates products, such as pallets of medical devices, positioned on a conveyor on the far side of the shielding wall.\par 

\subsubsection{Beam Scanning Magnets}
\begin{figure}[H]
\centering
\includegraphics[width=0.8\linewidth]{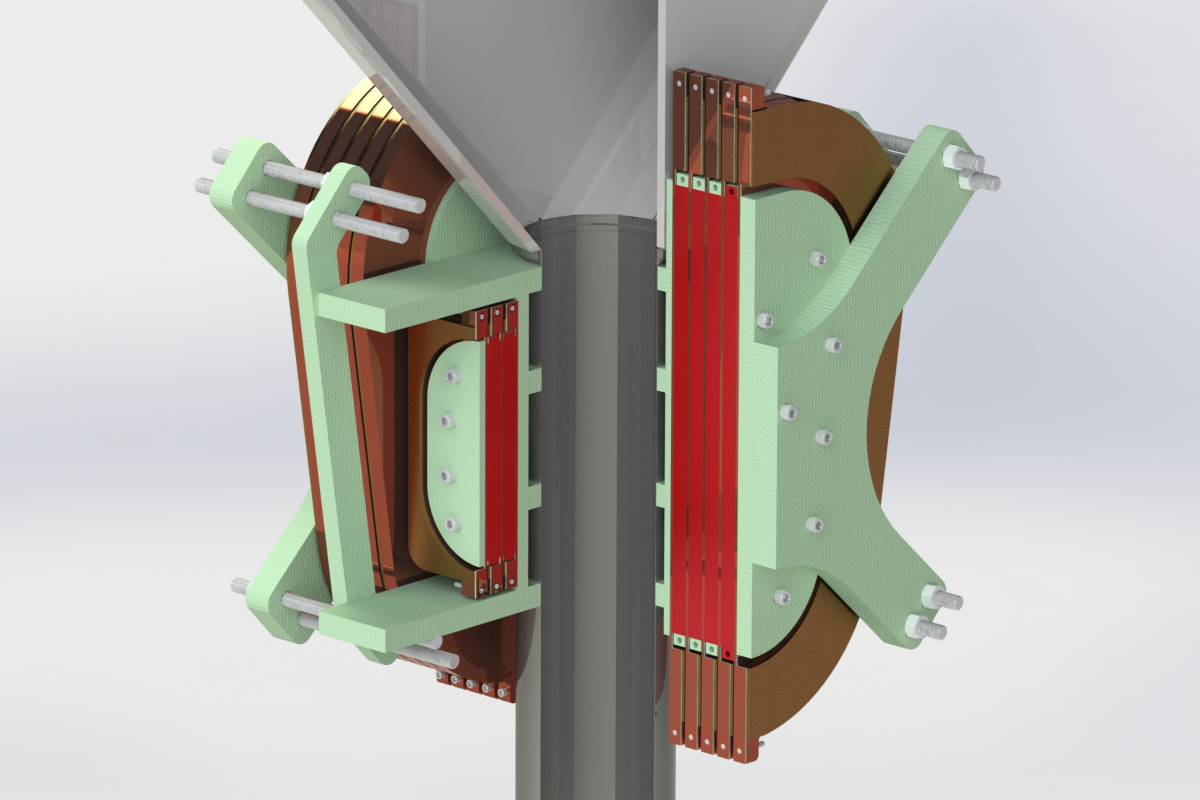}
\caption{Cutaway CAD model of the scanning magnet system for the 300\,kW, 7.5\,MeV X-ray operating point, showing the major- and minor-dimension dipole coil pairs, their support structures, and bus connections mounted around the vacuum scan horn. The major-dimension pair provides up to 30$^\circ$ of deflection and the minor-dimension pair approximately 1$^\circ$, together producing controlled two-dimensional rastering of the beam over the 300\,cm\,$\times$\,10\,cm extraction window. Owing to its modular design, the magnet system can be upgraded to scan a 10\,MeV beam for direct electron beam irradiation.}
\label{fig:scanMagnets}
\end{figure}

To distribute the electron beam over the full length of the converter, the beam delivery system employs a scan horn driven by two sets of scanning dipoles. The horn is approximately 322\,cm high and 271\,cm long and terminates in the 300\,cm\,$\times$\,10\,cm titanium extraction window that forms the vacuum interface of the three-layer converter. The beam is rastered across this window using separate dipole pairs for the major and minor window dimensions, as shown in Figure~\ref{fig:scanMagnets}. The major-dimension dipoles deflect the beam by up to 30$^\circ$ toward the horn edge, while the minor-dimension dipoles provide approximately 1$^\circ$ of orthogonal deflection, spreading the beam across the 10\,cm window width. Together, the two axes of motion reduce the time-averaged power density on both the titanium window and the tantalum target, as motivated in the preceding subsection.\par
Each dipole pair is modular and scalable, with dedicated power supplies, mechanical supports, and magnetic housings, and the system includes a feedback mechanism to ensure controlled and safe two-dimensional rastering. Because of this modular design, the concept developed here for the 7.5\,MeV X-ray operating point can be upgraded to handle a 10\,MeV beam, making it an underlying design concept that is also applicable to direct electron beam irradiation at the full beam energy established in Section~\ref{sec:BeamDynamics}. Because the time-varying fields can induce eddy-current heating in the horn structure, the electromagnetic design is coupled to the horn engineering: beam-trajectory acceptance and magnet operating conditions are evaluated together with the horn geometry and thermal limits. The resulting configuration is a physics-level conceptual design demonstrating that the beam can be manipulated as required for the proposed irradiation applications.\par

\section{System Cost Analysis}\label{sec:CostAnalysis}
The cost of an industrial accelerator system for irradiation purposes is most usefully analyzed by distinguishing between capital investment cost (capex) and operational expenditure (opex). Shielding is a representative example of a predominantly capex item: beyond minimal maintenance, it contributes almost exclusively to the initial investment and varies considerably with site-specific installation conditions; it is therefore excluded from the estimates presented here. The principal operational advantage of the SRF technology described in this work is, beyond enabling high average beam powers in the first place, its high power conversion efficiency relative to normal-conducting accelerator technology, which translates directly into reduced operational cost. The use of Nb$_3$Sn cavities operating at 4\,K, described in Section~\ref{sec:SRFCavityThermal}, opens the path to compact, standalone conduction-cooled cryomodules without the infrastructure of a conventional helium cryoplant, as discussed in Section~\ref{sec:Cryogenics}. The capital cost of an SRF cryomodule is, however, higher than that of a comparable normal-conducting structure due to the more complex cryomodule design and cryogenic system. This makes SRF technology economically attractive primarily at average beam powers significantly beyond 100\,kW, where the reduced operational cost offsets the higher initial investment over the system lifetime. As the conversion efficiency from RF power to beam power of the SRF system itself approaches 99\,\%, the dominant contribution to total system efficiency is mainly determined by the choice of the RF source, as discussed in Section~\ref{sec:RFSources}.\par

\subsection{Capital Investment Cost}\label{sec:Capex}
A capital cost estimate for a first demonstrator of the 10\,MeV, 1\,MW machine described in this work is given in Table~\ref{tab:Capex}, expressed in 2026 US dollars. The estimates are based on budgetary offer estimates, cost projections from prototype production, and costs of recent purchases of similar or identical components at Jefferson Lab. An X-ray converter, as described in Section~\ref{sec:BDS}, has been excluded as an optional element that depends on the application scenario. Assembly and installation costs are not included, following the approach of comparable design studies~\cite{Dhuley2022}, as these depend strongly on the entity executing the assembly and on site-specific requirements. Subsequent installations would benefit from recurring production savings and are expected to carry a reduced total cost relative to the first-of-a-kind estimate presented here.\par

\begin{table}[H]
\caption{Capital cost estimate for a first demonstrator of the 10\,MeV, 1\,MW conduction-cooled SRF accelerator, broken down by functional group and individual component, expressed in 2026 US dollars. Per-unit costs are given for components procured in multiples while quantities are given in parentheses. Shielding, X-ray converter, and assembly and installation costs are excluded. A 30\,\% contingency is applied to the subtotal, consistent with typical practice for a first-of-a-kind system of this complexity.}
\label{tab:Capex}
\begin{tabularx}{\textwidth}{L|LR}
\toprule
\textbf{Group} & \textbf{Element} & \textbf{Cost Estimate in k\$}\\
\midrule
Injector & \textit{total} & \textbf{667}\\
\midrule
 & gun & 80\\
 & DC power supply & 50\\
 & RF amplifier & 12\\
 & booster & 485\\
 & chiller booster & 40\\
\midrule
Cryomodule & \textit{total} & \textbf{685}\\
\midrule
 & tank & 120\\
 & cavity & 350\\
 & FPC & 100\\
 & shields & 80\\
 & sensors & 25\\
 & water cooling FPC & 10\\
\midrule
Cryosystem & \textit{total} & \textbf{570}\\
\midrule
 & CCR \& compressor ($\times$ 9) & 50\\
 & water chiller & 120\\
\midrule
RF Power & \textit{total} & \textbf{3640}\\
\midrule
 & 100\,kW magnetron ($\times$ 11) & 150\\
 & power supply ($\times$ 11) & 150\\
 & water cooling & 300\\
 & RF waveguides & 40\\
\midrule
Beam Delivery System & \textit{total} & \textbf{300}\\
\midrule
 & window & 80\\
 & horn & 120\\
 & magnets & 100\\
\midrule
Vacuum \& Diagnostics & \textit{total} & \textbf{675}\\
\midrule
 & pumps & 120\\
 & piping \& gauges & 40\\
 & solenoids & 120\\
 & steerer & 45\\
 & BPMs & 40\\
 & gate valves & 150\\
 & DPS & 80\\
 & control system & 80\\
\midrule
& \textit{total w/o contingency} & \textit{6537}\\
& \textit{30\% contingency} &  \textit{1961}\\
\midrule
\textbf{total} & & \textbf{8498}\\
\bottomrule
\end{tabularx}
\end{table}

\begin{figure}[H]
\centering
\includegraphics[width=.7\linewidth]{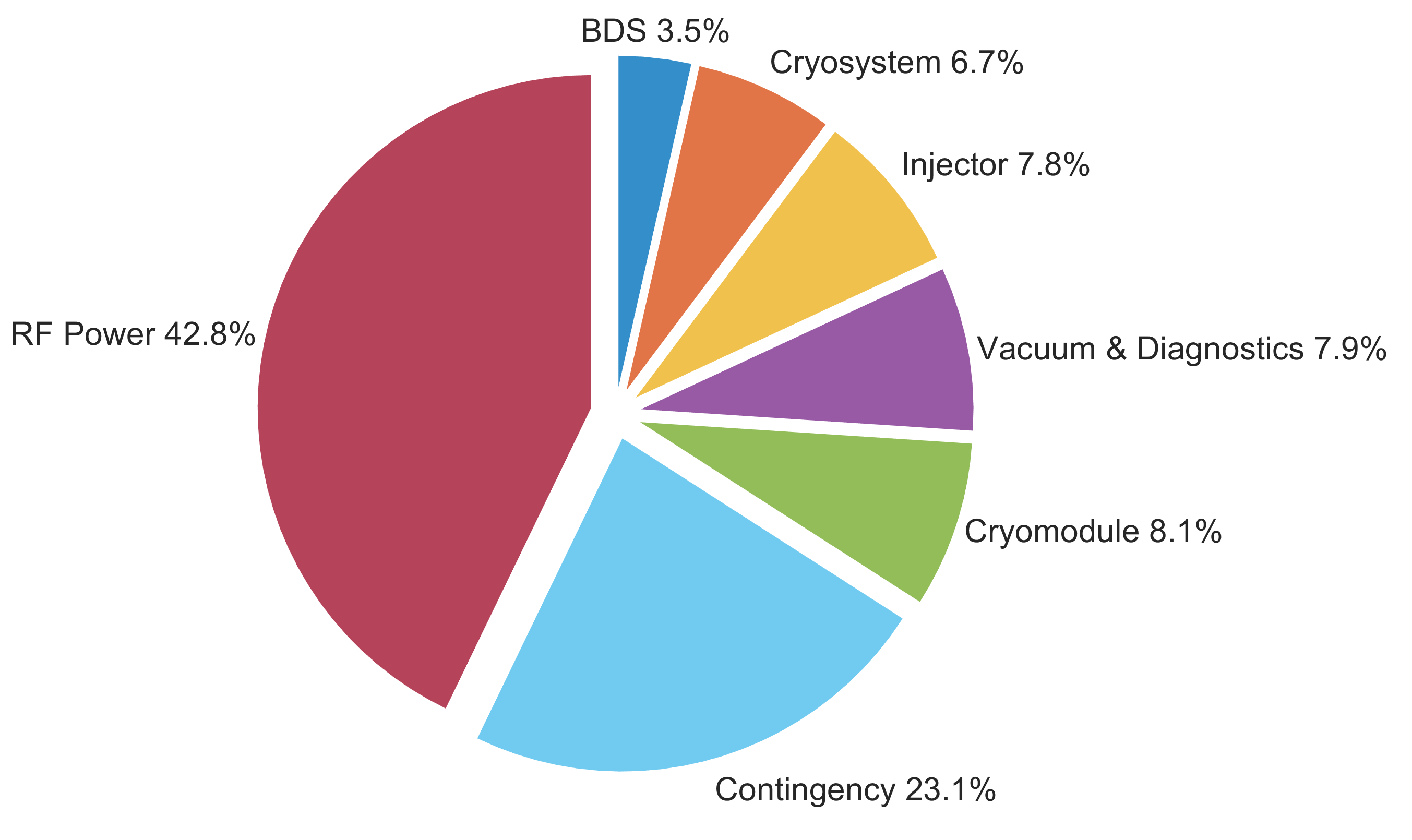}
\caption{Cost distribution of the 10\,MeV, 1\,MW conduction-cooled SRF accelerator by functional group, including 30\,\% contingency, compare Table~\ref{tab:Capex}. RF power represents the largest single share, reflecting the cost of eleven 100\,kW, 915\,MHz magnetrons and their associated power supplies and cooling infrastructure.}
\label{fig:CostOverview}
\end{figure}

The RF power system is the dominant cost item, accounting for approximately 55\,\% of the total invest cost before contingency. The RF source assumed for this estimate consists of eleven 100\,kW, 915\,MHz magnetrons --- one supplying the booster and ten supplying the cryomodule~\cite{100kWMagnetron} --- together with their associated high-voltage power supplies and water cooling infrastructure. A 30\,\% contingency, typical for a first-of-a-kind project of this nature, is applied to the subtotal, yielding a total capital cost estimate of approximately 8.5\,M\$. The cost distribution across functional groups, including contingency, is illustrated in Figure~\ref{fig:CostOverview}.\par 

\subsubsection{RF Source Technologies}\label{sec:RFSources}
Four RF source technologies are relevant for consideration at 915\,MHz and the power levels required for the present design: klystrons, multiple-beam inductive output tubes (MB-IOTs), solid-state amplifiers (SSAs), and magnetrons. A comparison of these technologies for SRF accelerator applications was previously presented in the context of earlier compact accelerator design studies~\cite{Ciovati2018, Dhuley2022}; the following summarizes the current state of each and the considerations specific to the present design.\par

Klystrons are the most mature and widely deployed RF source technology in SRF research accelerators, with a well-established supply chain and extensive operational experience in CW applications. However, they require high operating voltages and carry a capital cost of approximately 4--5\,\$/W, with conversion efficiencies in the range of 65--80\,\%~\cite{Klystrons1, Klystrons2}. For an industrial deployment where cost and simplicity of operation are primary drivers, these characteristics make klystrons a less attractive option.\par 

MB-IOTs have been studied and developed at 704\,MHz for the European Spallation Source~\cite{ESSMBIOT}, and offer conversion efficiencies of approximately 75\,\% at a capital cost of approximately 2--4\,\$/W. However, CW operational experience with MB-IOTs remains limited, and the associated market and supply chain are correspondingly small, representing a procurement and support risk for an industrial deployment.\par 

SSAs are gaining increasing importance in SRF accelerator applications, with notable deployments at LCLS-II~\cite{LCLSIIRF} and the Electron-Ion Collider~\cite{EICRF}. Their modular architecture and high inherent reliability make them well suited in principle to industrial applications, and the chosen operating frequency of 915\,MHz is close to the 1.3\,GHz designs already in use for SRF research machines~\cite{SSA1,SSA2}, supporting future compatibility. Current conversion efficiencies for SSAs at this power level are in the range of 60--65\,\%~\cite{SSAIPAC}, and capital costs are relatively high at approximately 3--5\,\$/W, though ongoing development continues to improve both figures.\par 

Magnetrons offer the most favorable combination of cost and efficiency for the present application. They benefit from a large established industrial market at 915\,MHz, primarily driven by food processing and industrial heating applications, resulting in a capital cost of only approximately 1--2\,\$/W~\cite{magnetron915-SRF2023} and conversion efficiencies in the range of 80--90\,\%~\cite{100kWMagnetron}. The individual magnetron cathode has a finite operating lifetime and can be treated as a consumable component included in routine maintenance, and ongoing work at Jefferson Lab is directed at further improving magnetron lifetime and control for SRF accelerator applications~\cite{magnetron915-SRF2023, magnetron915-IPAC2024}. These characteristics make magnetrons the preferred RF source for the present design, both for minimizing capital cost and for optimizing operational efficiency.\par

\subsection{Operational Cost}\label{sec:Opex}
The operational cost of the system is dominated by electrical power consumption. Staffing costs are not included in this estimate; ongoing developments in automated and remotely operated control systems, such as the JLab SMOCS framework~\cite{SMOCs,SOCT}, offer a path toward largely automated operation, and integration into existing treatment facilities may allow a share of the operational load to be absorbed by site personnel. All closed-loop subsystems --- cryogenics, vacuum, and cooling water circuits --- require only wall-plug electrical power and ambient air exposure for their heat exchangers, with no consumable inputs beyond routine maintenance. Site-specific operational requirements such as target or product handling, conveyor systems, and ozone management are likewise excluded.\par
The electrical power consumption of the individual system components is summarized in Table~\ref{tab:PowerConsumption}. The injector consumes approximately 10\,kW for the RF amplifier and gun power supply, assuming approximately 40\,\% overall efficiency for the 3.5\,kW beam power delivered at 35\,keV and 100\,mA; an additional 20\,kW is assumed as a conservative estimate for cooling water circulation for the about 30\,kW dissipated in the booster structure, as established in Table~\ref{tab:ThermalLoads}. The cryomodule and cryosystem account for 138\,kW, comprising the nine Sumitomo RDE-418D4 GM cryocoolers and their helium compressors, a shared water chiller for the cryocooler cooling circuits, and the water cooling supply for the beamline coaxial FPC inner conductor described in Section~\ref{sec:FPC}.\par

\begin{table}[H]
\caption{Electrical power consumption estimates by functional group for the 10\,MeV, 1\,MW conduction-cooled SRF accelerator. Individual line items are given with their per-unit consumption while quantities are given in parentheses for components present in multiples. RF power dominates the total consumption at 1455\,kW, corresponding to 86.5\,\% of the system total. Staffing, site-specific ancillary loads, and optional elements such as an X-ray converter are excluded.}
\label{tab:PowerConsumption}
\begin{tabularx}{\textwidth}{LR}
\toprule
\textbf{Element} & \textbf{Electrical Power Consumption in kW}\\
\midrule
\textbf{Injector} & \textbf{30}\\
\quad RF amplifier \& power supply & 10\\
\quad water cooling booster structure & 20\\
\midrule
\textbf{Cryomodule \& Cryosystem} & \textbf{138} \\
\quad CCR \& compressor ($\times$ 9) & 7\\
\quad water chiller for coolers & 30\\
\quad FPC water cooling & 45\\
\midrule
\textbf{RF Power} & \textbf{1455}\\
\quad magnetrons ($\times$ 11) & 125 \\
\quad water cooling for magnetrons & 80\\ 
\midrule
\textbf{Vacuum, Diag. \& Beam Delivery System} & \textbf{60}\\
\quad beam exit window cooling & 10\\
\quad vacuum pumps \& diagnostics & 50\\
\midrule
\textbf{total} & \textbf{1683}\\
\bottomrule
\end{tabularx}
\end{table}

The RF power system accounts for 1455\,kW, representing over 86\,\% of the total electrical consumption. Each of the eleven 100\,kW magnetrons is assumed to draw approximately 125\,kW of wall-plug power, reflecting an 80\,\% magnetron conversion efficiency and a 92\,\% efficiency for the switching high-voltage power supply, for a combined total power draw of 1375\,kW. An additional 80\,kW is required for water cooling of the magnetrons and their power supplies. The total RF power of 1.1\,MW covers the requirements of both the booster and the cryomodule including waveguide and combining losses. The remaining 60\,kW is distributed across the beam exit window cooling, vacuum pumps, diagnostic elements, deflecting magnets, and the control system itself.\par 
The total electrical power consumption of the system is estimated at approximately 1.68\,MW. This represents a reduction of approximately 600\,kW relative to earlier design studies at comparable beam power~\cite{Ciovati2018, Dhuley2022}, attributable primarily to the adoption of high-efficiency magnetrons as the RF source in place of lower-efficiency alternatives. At an industrial electrical power rate of 0.09\,\$/kWh for 2026~\cite{EIAPowerPrice}, this corresponds to an operational power cost of approximately 151\,\$/h. Adding an annual maintenance allowance of approximately 2\,\% of the total capital cost of 8.5\,M\$, or 170\,k\$/y, the total annual operational expenditure at a hypothetical 100\,\% uptime of 8760\,h/y is approximately 1.50\,M\$/y. At a more realistic uptime of 80--90\,\%, the annual opex falls in the range of 1.23--1.36\,M\$/y.\par
\begin{figure}[H]
\centering
\includegraphics[width=\linewidth]{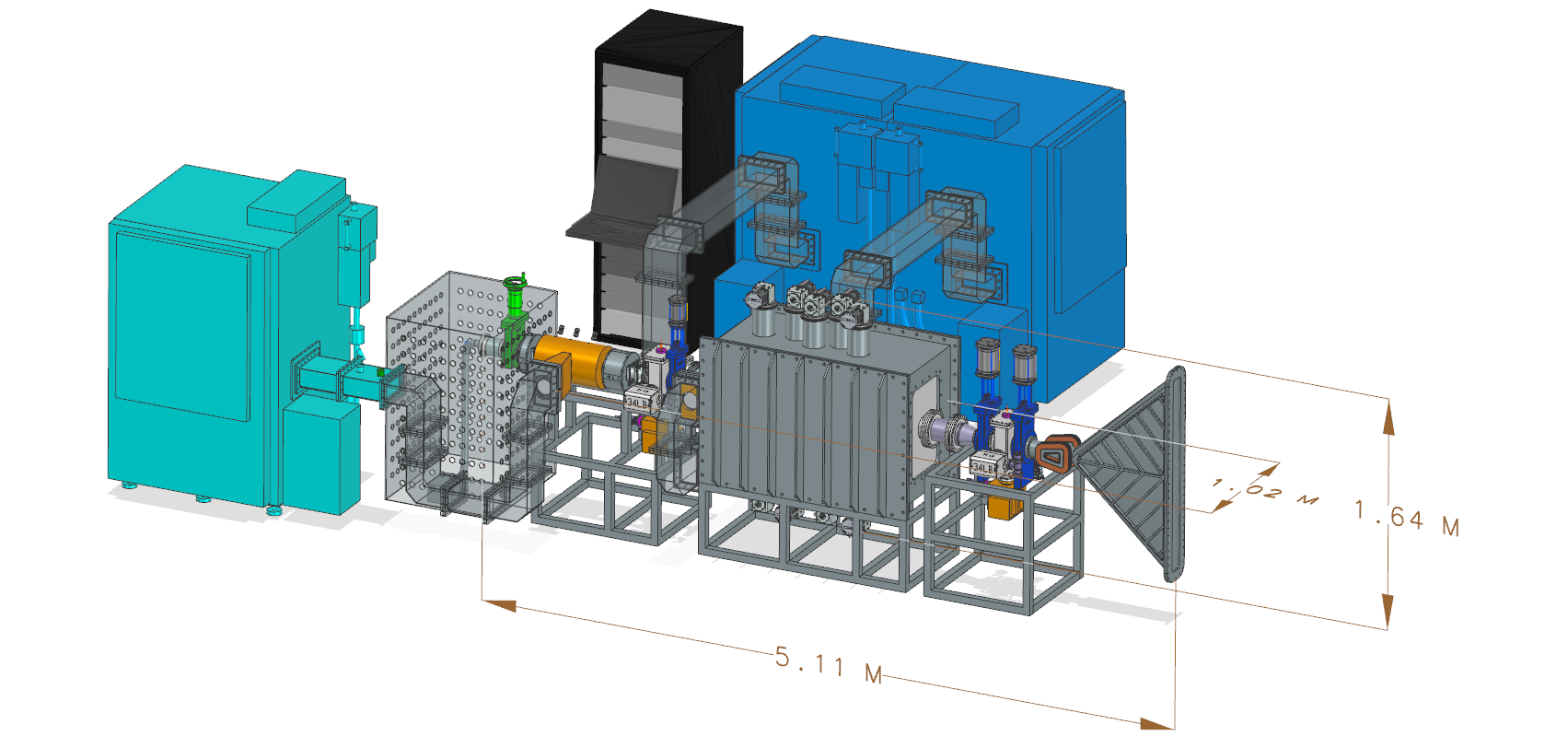}
\caption{Three-dimensional CAD model illustrating the overall footprint of the 10\,MeV, 1\,MW conduction-cooled SRF accelerator. The beamline spans approximately 5.11\,m from the gridded thermionic gun (left, in cage) to the scan horn of the beam delivery system (right), with a transverse envelope of 1.02\,m depth and 1.64\,m height for the machine itself. The FPC waveguide feed and a subset of the magnetron complement are shown above the cryomodule (center); the full complement of eleven magnetrons required for 1\,MW operation as well as water chillers and helium compressors are not shown.}
\label{fig:Footprint10MeVMachine}
\end{figure}

 
The overall physical footprint of the accelerator is illustrated in Figure~\ref{fig:Footprint10MeVMachine}. The beamline from gun to scan horn spans a little over 5\,m in length, with a transverse envelope of 1.02\,m depth and 1.64\,m height for the accelerator proper. This figure represents the accelerator itself; only a fraction of the magnetron complement required for 1\,MW operation is shown. Water chillers and helium compressors, which require additional floor space, can be housed in a separate supply room outside the radiation protection enclosure.\par 

\section{Discussion}
The present work describes a conceptual design for a compact, conduction-cooled SRF accelerator capable of delivering 10\,MeV electrons at average beam powers up to 1\,MW, building on and extending earlier design studies reported in~\cite{Ciovati2018,Dhuley2022}. The principal advances relative to those studies are the adoption of a five-cell Nb$_3$Sn-coated SRF cavity as the main accelerating structure, the beamline coaxial FPC as an alternative to conventional side-coupled couplers, and the focus on high-efficiency 915\,MHz magnetrons as the RF source.\par 
Together, these choices yield a total wall-plug power consumption of approximately 1.68\,MW, a reduction of roughly 600\,kW relative to earlier estimates at comparable beam power, and an annual operational expenditure in the range of 1.23--1.36\,M\$/y at realistic uptimes of 80--90\,\%, which includes 2\,\% of the capex as an annual maintenance allowance but excludes staffing and site-specific costs. This estimate is derived from a bottom-up, component-level power and cost accounting, as detailed in Section~\ref{sec:Opex}, rather than from a top-down scaling argument, and can therefore be directly traced to individual subsystem contributions and updated as component specifications evolve. The result is consistent with the DOE Accelerator Stewardship target of less than 1.5\,M\$/y for a greater than 1\,MW electron beam system, which explicitly includes all labor, supplies, repairs, and electricity costs~\cite{DOEFOA}. The remaining margin between the present estimate and the 1.5\,M\$/y ceiling therefore provides meaningful headroom to accommodate staffing and other site-specific operational costs within the target, depending on the degree of automation and the level of integration with existing facility infrastructure.\par
The RF source remains the single most important determinant of both capital cost and operational efficiency for this class of machine. Magnetrons at 915\,MHz offer the most favorable combination of cost (1--2\,\$/W), efficiency (80--90\,\%), and industrial supply chain maturity of any currently available option, and the ongoing magnetron research program at Jefferson Lab~\cite{magnetron915-SRF2023, magnetron915-IPAC2024} is essential for demonstrating the reliability and lifetime required for sustained industrial operation. Should SSA technology continue its recent trajectory of efficiency improvement and cost reduction, it represents a compelling alternative given its inherent modularity and the absence of consumable components; however, at current efficiencies of 60--65\,\% and capital costs of 3--5\,\$/W, SSAs would substantially increase both the operational power consumption and the capital investment relative to the magnetron-based baseline presented here.\par
The application space for a machine of this class is broad, and many relevant use cases operate at average beam powers well below the 1\,MW design point. Conventional water treatment, polymer processing, medical device sterilization, and food irradiation can all be addressed at power levels of 100--300\,kW, while high-dose applications such as PFAS and PFOS remediation motivate the upper end of the power range. The modular water treatment reactor design described in Section~\ref{sec:BDS} is specifically intended to exploit this range, allowing a single mechanical envelope to serve pilot-scale operations at tens of kilowatts and industrial-scale deployments at the megawatt level by adjusting internal flow hardware and turbulator staging. Since power levels of 100--300\,kW already suffice for most X-ray applications, such as medical device sterilization and food irradiation, the X-ray converter concept described in the same section was studied only for a 300\,kW operating point rather than for the full 1\,MW beam power.\par
In the context of the broader industrial irradiation market, the only other commercially mature technology capable of delivering average beam powers significantly above 100\,kW for electron beam irradiation is the Rhodotron system offered by IBA~\cite{Rhodotron}. The Rhodotron has a well-established commercial track record and is the dominant solution in the high-power industrial irradiation sector today. Relative to the SRF approach described here, the Rhodotron is a more mature technology from a commercialization standpoint, with an established supply chain, service infrastructure, and operational user base. However, it represents a single proprietary source technology with limited scope for independent development or cost reduction. The SRF accelerator concept presented here offers a structurally simpler beam dynamics layout --- a straight beamline from gun to target with a single accelerating structure --- and, in principle, a more scalable and open technology platform. As the industrial market for high-power electron beam irradiation continues to grow, driven by both the expansion of established applications and the emergence of new ones such as PFAS remediation, an SRF-based alternative represents a promising complement to existing solutions and a potential route to increased supply-chain diversity and competition.\par
Realizing this potential requires a hardware demonstrator. The conceptual design presented here, supported by the single-cell and three-cell prototype results reported in~\cite{Ciovati2023,3cell2026} and by the independent conduction-cooled Nb$_3$Sn cavity demonstrations at Fermilab~\cite{Ram2020,Ram2022}, establishes the technical foundation for such a system, but several open items must be addressed before a full-scale machine can be built and operated with confidence. On the SRF side, these include demonstration of adequate Nb$_3$Sn gradient and Q$_0$ performance in a multi-cell cavity under realistic conduction-cooling conditions, validation of the equator-ring thermal contact strategy at the five-cell scale, and confirmation of frequency stability adequate for operation without a tuner. Furthermore the HOM analysis identified in Section~\ref{sec:HOMAnalysis} requires a coupled RF and thermal follow-up before the no-BLA baseline can be considered thermally qualified. On the RF source side, magnetron lifetime and phase-control performance under CW high-power conditions need to be demonstrated at the system level. On the beam delivery side, the water treatment reactor hydraulics and dose-uniformity predictions require experimental validation. Taken together, these items define a clear and tractable development roadmap toward a first industrial demonstration of conduction-cooled SRF technology at the megawatt scale.\par

\vspace{6pt} 
\authorcontributions{Data Curation, G. Cheng, A. Castilla, F. Hannon, D. Packard, and T.J. Schultheiss; Funding Acquisition, J. Vennekate; Investigation, G. Ciovati, F. Hannon, D. Packard, J.W. Rathke, R. Rimmer, J. Vennekate, and D. Vollmer; Methodology, J. Armstrong, P. Beharrell, K. Harding, J. Henry, D. Packard, A. Palmer, J.W. Rathke, and D. Vollmer; Project Administration, D. Packard and J. Vennekate; Supervision, G. Ciovati and R. Rimmer; Visualization, J. Armstrong, A. Castilla, F. Hannon, J.W. Rathke, D. Packard, J. Vennekate, and D. Vollmer; Writing---Original Draft Preparation, A. Castilla, F. Hannon, D. Packard, and J. Vennekate; Writing---Review and Editing, G. Ciovati and J. Vennekate. All authors have read and agreed to the published version of the manuscript.}

\funding{Funding for this research has been provided by the DOE ARDAP Accelerator Stewardship program as well as an ACCELERATE grant under the Office of Nuclear Physics (NP), within the Office of Science. This manuscript has been authored by SURATech, LLC under Contract No. 89243126CSC000213 with the U.S. Department of Energy. Furthermore, part of the contribution from Jefferson Lab is based upon work supported by the U.S. Department of Energy, Office of Science, Office of Nuclear Physics under this contract.}

\dataavailability{The data supporting this study’s findings are available from the corresponding author upon reasonable request.}

\acknowledgments{The authors thank RI Research Instruments GmbH for the collaboration on the design and simulation study as well as budgetary cost estimates for the normal conducting booster. During the preparation of this manuscript, the authors used Anthropic Claude Sonnet 4.6~\cite{Claude} for the purpose of aiding in revising and clarifying the manuscript text. The authors have reviewed and edited the output and take full responsibility for the content of this publication.}

\conflictsofinterest{Authors J. Henry and J. Armstrong started an employment with xLight Inc., Palo Alto, CA, USA after concluding their work on this project. P. Beharrell, D. Packard, A. Palmer, and D. Vollmer were employed by General Atomics, San Diego, CA, USA, while  F. Hannon was employed by Phase Space Tech, Lund, Sweden, J. W. Rathke was employed by the company JW Rathke Engineering Service, Centerport, NY, USA, and T. J. Schultheiss by the TJS Technologies LLC, Commack, NY, USA. The funders had no role in the design; in the collection, analyses, or interpretation of data; in the writing of the manuscript; or in the decision to publish the results.}

\reftitle{References}





\PublishersNote{}
\end{document}